\documentclass[twocolumn,amsmath,amssymb,aps,pra]{revtex4}
\usepackage{amsmath,amsthm,amssymb}
\usepackage{latexsym}
\usepackage{amscd,graphicx}
\usepackage{bm}
\usepackage{mathrsfs}
\usepackage[titletoc]{appendix}
\usepackage{epsfig}
\usepackage{epstopdf}
\usepackage[normalem]{ulem}
\usepackage[dvipsnames]{xcolor}
\usepackage[colorlinks=true,linkcolor=blue,citecolor=blue]{hyperref}

\usepackage{pdfpages}
\usepackage{subfigure}
\usepackage{tabularx}

\renewcommand{\eqref}[1]{Eq.~({\color{red}\textup{\ref{#1}}})}
\newcommand{\sref}[1]{Sec.~{\hypersetup{linkcolor=blue}\ref{#1}}}

\newcommand{\figrefshort}[1]{Fig.~{\color{red}\ref{#1}}}

\newcommand{\erg}{\mathcal{W}}
\newcommand{\tr}{\mathrm{Tr}}
\newcommand{\dd}{\mathrm{d}}

\allowdisplaybreaks

\makeatletter
\def\set@firstnote#1{%
 \@ifnum{\firstnote@num=#1\relax}{}{%
  \class@warn@end{Endnote numbers changed: rerun LaTeX}%
 }%
 \immediate\write\@mainaux{%
   \global\mathchardef\string\firstnote@num#1\relax
 }%
}%
\makeatother

\begin{document}
	\title{Quantum Batteries: From Energy Charging to Work Extraction}
	
\author{Zi-Jie Wang}
\thanks{These authors contributed equally to this work.}
\affiliation{Department of Physics, Wenzhou University, Zhejiang 325035, China}

\author{Sheng-Bo Zheng}
\thanks{These authors contributed equally to this work.}
\affiliation{Department of Physics, Wenzhou University, Zhejiang 325035, China}

\author{Han Zhang}
\thanks{These authors contributed equally to this work.}
\affiliation{Department of Physics, Wenzhou University, Zhejiang 325035, China}
	
	\author{Jiaojiao Chen}
	\altaffiliation{jjchenphys@wzu.edu.cn}
	\affiliation{Department of Physics, Wenzhou University, Zhejiang 325035, China}
	
	\author{Wei Xiong}
	\altaffiliation{xiongweiphys@wzu.edu.cn}
	\affiliation{Department of Physics, Wenzhou University, Zhejiang 325035, China}
	
\begin{abstract}
	Quantum batteries have attracted growing interest as mesoscopic energy-storage systems that provide a setting for exploring the role of quantum effects in energy transfer, storage, and work extraction. Yet comparisons across studies remain difficult because definitions of extractable work, benchmarks for quantum advantage, resource normalisations, and experimental readout schemes vary substantially. In this Review, we focus on finite-dimensional quantum batteries with fixed bare Hamiltonians and on experiments reporting energy-related observables. We organise the discussion around the flow of energy through a quantum battery, from energy injection and charging to storage, work extraction, and experimental readout. We first establish the thermodynamic and dynamical framework underlying energy storage and extractable work, and examine the figures of merit used to characterise charging performance, including their definitions, normalisations, and resource costs. We then survey the principal charging architectures, from direct driving and charger-mediated interactions to environment-assisted and remote charging, with particular attention to mechanisms for directional energy transfer and protection against energy loss. We review experimental platforms and measurement strategies, discuss connections to quantum information science, and assess proposed applications in quantum technologies. To enable meaningful comparisons across different models and experiments, we introduce a five-entry ledger that specifies the quantity being optimised, the classical benchmark and whether it is independently optimised, the coupling normalisation and control resources held fixed, the costs included in the efficiency denominator, and the observable measured together with the storage interval before readout. This framework provides a basis for examining ongoing debates over collective charging speed-up, the physical origin of quantum advantage, the accounting of control and environmental resources, and the distinction between energy retention and extractable work. We also distinguish formal connections between quantum batteries and quantum information science from applications demonstrated at the device level. Despite substantial theoretical and experimental progress, the realisation of a complete charge–store–discharge–reset cycle that delivers useful work to a specified load remains an important outstanding challenge.
\end{abstract}
	
	\maketitle
	
\section{Introduction}\label{sec:intro}

Interest in quantum batteries (QBs) has grown substantially over the past decade, driven by the prospect of exploiting quantum effects to enhance energy storage and transfer, as well as by fundamental questions in quantum thermodynamics. A broad range of physical platforms has been proposed for their implementation, including ensembles of two-level emitters coupled to a common cavity mode \cite{Ferraro2018,zhang2024a,konar2022,rojo-francas2024}, organic microcavities operating in the strong-coupling regime \cite{quach2022,quach2020,ferraro2020}, superconducting circuits driven by shaped microwave pulses \cite{hu2022,dou2023,elghaayda2025}, and photonic simulators encoding battery states in optical degrees of freedom \cite{yang2024c,hadipour2024}. These platforms differ in their physical implementations and experimental capabilities, but share a common challenge: distinguishing the energy supplied by an external drive, the energy transferred through a charger, and the energy ultimately stored in the battery. Establishing this distinction is essential for characterising battery operation, calibrating experimental measurements, and assessing the performance of different charging protocols.

At the conceptual level, a QB can be described as a finite-dimensional quantum system characterised by a fixed bare Hamiltonian $H_B$ \cite{Alicki2013,campaioli2024,Perarnau2015,alimuddin2020}. Its stored energy is determined by its internal energy relative to a prescribed reference, whereas the work extractable from a given state depends on its non-passivity and on the operations allowed during discharge. This distinction is fundamental: a state may possess energy above the ground-state energy while yielding no extractable work under the allowed operations. Passivity therefore provides the thermodynamic basis for distinguishing energy stored in a battery from work that can actually be extracted. The theoretical development of QBs initially focused on this distinction and, in particular, on the role of collective operations in work extraction. Alicki and Fannes investigated whether global operations on an ensemble of identical batteries could enhance the extractable work beyond what is accessible through local operations. They showed that collective unitary operations can extract more work and approach the thermodynamic free-energy bound \cite{Alicki2013,manzano2018}. Related studies clarified the role of quantum coherence and ergotropy in this bound \cite{castellano2025,cakmak2020,anon2020e}, and extended the analysis to coherent systems and finite-size regimes \cite{lobejko2021,safranek2023}. In the same year, Hovhannisyan et al. demonstrated that optimal work extraction does not necessarily require the generation of entanglement \cite{Hovhannisyan2013,lorch2018}, although it may involve more elaborate operations or longer extraction times. The interplay between entanglement, coherence, and the charging process has since been examined in random and open batteries \cite{caravelli2020,kamin2020a}. Together, these studies established that the operational value of stored energy depends not only on the battery state but also on the transformations permitted during work extraction \cite{goold2018}.

Subsequent research shifted attention towards charging power and the possibility of exploiting collective quantum dynamics to accelerate energy transfer. Binder et al. introduced a framework for evaluating average charging power and derived bounds based on quantum speed limits, distinguishing collective charging from parallel charging of individual units \cite{Binder2015}. Campaioli et al. further connected potential charging advantages to global entangling operations, which can shorten the evolution path between initial and target states \cite{Campaioli2017,campaioli2018,rossini2020,gyhm2024}. Ferraro et al. demonstrated superlinear scaling of charging power in the Dicke model, in which multiple two-level emitters interact with a common cavity mode \cite{Ferraro2018,peng2021,yang2025b}. Le et al. subsequently proposed spin-chain batteries in which interactions between battery units provide an additional charging channel \cite{Le2018,rossini2019,downing2024,gao2022,moraes2021,mohan2021,hogan2024}. Exactly solvable many-body protocols, such as the Rosen-Zener model, further clarified the charging dynamics of interacting systems \cite{guo2024}. Related many-body energy-conversion devices, including quantum engines and thermal machines, have likewise been explored within this framework \cite{monsel2020,mukherjee2021}. The collective-versus-parallel comparison introduced by Binder et al. became a widely adopted benchmark for assessing charging advantages. However, the resulting scaling exponent depends on how coupling strengths and driving resources are normalised and therefore cannot, by itself, establish the physical origin of an enhancement.

Although closed-system unitary charging provides a convenient starting point, realistic batteries inevitably interact with their environments. Open-system formulations consequently became a prominent direction of research from 2019 onward. Barra showed that a thermal dissipative environment can drive a battery towards a steady state with population inversion, demonstrating that dissipation can facilitate charging rather than merely cause energy loss \cite{barra2019,caravelli2021,mayo2022,chen2022,yao2021,behzadi2022,yu2023}. Subsequent work extended dissipative charging to finite-temperature reservoirs and non-Markovian thermal baths \cite{yao2025,zhao2025}, to multiple batteries charged through dissipation and pumping \cite{dias2026}, and to reservoirs whose dynamics are blockaded to optimise performance \cite{cavaliere2025}. The role of the environment has also been probed through collision models \cite{li2025b}, ultrastrong-coupling dissipation \cite{liu2026}, common dephasing \cite{hu2025b}, reservoir engineering for superoptimal charging \cite{ahmadi2025}, entropic-uncertainty signatures of environment-mediated charging \cite{song2022}, local Pauli-noise effects on capacity \cite{bai2024}, and non-Markovian bath modulation \cite{li2025c}. Farina et al. quantified the fraction of energy supplied by a charger that can be converted into extractable work in the battery \cite{farina2019,Andolina2018,andolina2019a}. Quach and Munro proposed using dark states to stabilise open quantum batteries \cite{quach2020a}, while Santos et al. investigated adiabatic and switchable charging protocols \cite{santos2019,santos2020,mitchison2021,santos2023,landi2021,delmonte2021}. These studies broadened the scope of QB research from coherent energy transfer in isolated systems to the interplay between charging, storage, and environmental effects, highlighting the distinction between engineered environmental interactions, which can assist charging or stabilise stored energy, and parasitic dissipation, which generally degrades battery performance.

More recent work has focused on engineering the physical mechanisms and control resources that govern battery operation. These proposals can be organised into four broad charging pathways according to how energy enters the battery and how its return or loss is controlled. In directly driven batteries, an external field acts on the battery itself, with protocols ranging from transverse-field amplitude and phase control \cite{evangelakos2025,evangelakos2025a}, Gaussian or delta-pulse driving \cite{downing2024a,ukhtary2025}, Landau-Zener driving \cite{siddique2025}, and atomic-battery charging enhancement \cite{hu2025a} to frequency detuning and velocity adjustment \cite{xie2025,mojaveri2023}. In charger-mediated and many-body architectures, energy is transferred through coherent interactions with an auxiliary system or among interacting battery units \cite{andolina2021,ma2024}. In environment-mediated and remote schemes, reservoirs, structured environments, or ancillas supply or relay energy \cite{song2024a,hu2025,tabesh2020}. Finally, directional and protection-based designs seek to suppress energy backflow or protect stored energy against environmental perturbations \cite{catalano2024}. These pathways encompass a diverse range of proposals, including nonreciprocal coupling \cite{ahmadi2024,sun2025,guo2025}, topological and non-Hermitian constructions \cite{lu2025,konar2024,zhao2022}, catalyst-assisted charging \cite{rodriguez2023a}, indefinite causal order \cite{zhu2023}, and measurement-based protocols \cite{gherardini2020}. In parallel, optimal control, reinforcement learning, and artificial-intelligence search have been employed to identify charging protocols beyond conventional analytical driving schemes \cite{erdman2024,rodriguez2024,rodriguez2023}, while variational algorithms have been developed to estimate the ergotropy of charged many-body batteries \cite{hoang2024}. Experimental demonstrations have also progressed across organic microcavities, superconducting circuits, nuclear-spin systems, and photonic simulators, with increasing attention to measurable energy-related observables \cite{quach2022,hu2022,joshi2022,yang2024c,zhu2023}.

The growing diversity of charging architectures has expanded the range of physical mechanisms available for energy injection, transfer, and storage, but has also made the comparison of their performance increasingly challenging. Different architectures involve different energy sources, coupling configurations, control operations, and system boundaries. Consequently, quantities that appear similar at the level of reported figures of merit may represent different physical processes or resource requirements. This difficulty is reflected in the diversity of performance measures adopted across the literature. Definitions of extractable work vary \cite{Alicki2013,campaioli2024,juliafarre2020,garciapintos2020}, classical benchmarks for quantum advantage are applied inconsistently \cite{Binder2015,Campaioli2017}, and experiments probe different observables \cite{quach2020,gemme2022}. Even reported enhancements in charging speed can refer to fundamentally different quantities, including scaling exponents \cite{Ferraro2018,gyhm2022}, field amplitudes \cite{zhang2023,gyhm2024}, or performance gains obtained by excluding control energy from the accounting \cite{barra2022,santos2022,ahmadi2023}. Further enhancements arise from distinct mechanisms, such as superradiant heat currents and anharmonic bosonic interactions \cite{andolina2024,andolina2025}, dissipative collective power enhancement \cite{pokhrel2025}, interaction and boundary-condition effects \cite{zheng2025}, and classical-driving assistance \cite{wang2025d}. These distinctions are not merely matters of convention: they determine which physical resources are being compared and which costs are included in the assessment of performance. For example, two studies may report the same scaling exponent despite involving different physical mechanisms, or obtain different exponents for the same protocol depending on whether the coupling strength per unit or the total driving-field amplitude is held fixed \cite{zhang2023,gyhm2024}. Likewise, an increase in stored energy does not necessarily imply a corresponding increase in extractable work, and a collective charging speed-up does not, by itself, establish a quantum advantage. Meaningful comparisons therefore require explicit specifications of the operational quantity being optimised, the benchmark against which it is assessed, the resources held fixed, and the observables used to substantiate the claimed enhancement.

These difficulties point to a broader methodological issue in the field: the absence of a systematic connection between the physical operation of a QB and the quantities used to evaluate its performance. A comparison requires more than placing two reported figures of merit side by side. It must establish whether the same physical quantity is being optimised, whether the same operational restrictions apply, whether the energy and control resources are accounted for consistently, and whether the measured observables provide equivalent information about the battery state. These requirements are particularly important because theoretical proposals still substantially outnumber experimental demonstrations, and the reported figures of merit remain far from uniform. Stored energy, ergotropy, average charging power, and the ratio of collective to parallel charging power are optimised under different coupling normalisations, operational constraints, and classical benchmarks. Several reviews have addressed complementary aspects of the field, including its conceptual foundations \cite{campaioli2024}, materials and device perspectives \cite{quach2023,camposeo2025}, broader opportunities and challenges \cite{ferraro2026}, classifications based on theoretical frameworks and model classes \cite{wang2026}, and energy-storage applications \cite{khadim2026}. In parallel, original studies have examined accelerated battery models \cite{metwally2025} and coupled time-crystal platforms with applications to energy storage \cite{paulino2025}. These reviews provide important accounts of the thermodynamic principles, physical platforms, and charging mechanisms underlying QBs. However, a framework that systematically connects operational definitions, resource constraints, performance metrics, and experimental readout conventions to the quantities reported in individual studies remains necessary. In particular, the relationship between what a protocol physically does, what resources it consumes, what quantity is optimised, and what an experiment actually measures needs to be made explicit.

This Review addresses this methodological gap by adopting an energy-flow perspective to examine QB operation, from energy injection through charging and storage to work extraction and experimental readout. Rather than classifying proposals solely by their physical platforms or charging mechanisms, we focus on the conventions that connect the underlying physical processes to the reported performance. A central element of this approach is the five-entry ledger introduced in \sref{sec:metrics}. It records (i) the quantity being optimised, (ii) the classical baseline, (iii) the coupling normalisation and treatment of control energy, (iv) the costs included in the efficiency denominator, and (v) the observable actually measured. Together, these entries provide a common basis for examining claims of performance enhancement while retaining the physical and operational assumptions underlying each result. Within this framework, we analyse the operational definitions of extractable work, performance metrics and their normalisation conventions, the four charging pathways \cite{mousavitaha2025,sun2025a}, experimental platforms and measurement schemes, and outstanding conceptual and practical challenges. Particular attention is given to the physical origin of collective charging speed-ups, appropriate classical benchmarks for quantum advantage, the accounting of control energy, and the role of environmental memory in energy storage.

An important distinction throughout this Review is that between collective speed-up and quantum advantage. A collective speed-up arises from coherent coupling among multiple units and need not have a genuinely quantum origin. By contrast, a claim of quantum advantage requires identifying the relevant quantum resources and establishing their role relative to an appropriate classical benchmark \cite{ghosh2022,hadipour2025}. Conflating these two notions can lead to different interpretations of charging enhancements, particularly when the comparison convention or resource constraints are changed. We therefore distinguish them throughout our discussion and examine the physical assumptions required to substantiate each claim.

Our scope is restricted to finite-dimensional batteries with fixed bare Hamiltonians and experimental studies reporting energy-related observables. We focus on cavity and waveguide quantum electrodynamics, organic microcavities, superconducting circuits, and photonic simulators, while also considering nuclear-spin and digital-simulation experiments where they provide relevant insights into energy readout. Materials chemistry and macroscopic electrochemical energy storage lie outside the scope of this Review. The discussion proceeds from the mathematical and operational foundations to performance metrics, charging architectures, and experimental verification, followed by connections to quantum information science, potential applications, and outstanding controversies. In \sref{sec:framework}, we assemble the definitions, theorems, and bounds that underpin the subsequent discussion. Section \sref{sec:metrics} develops the performance metrics and their normalisation conventions, including the five-entry ledger, while \sref{sec:types} surveys the classes of QBs and the four charging pathways. Section \sref{sec:experiment} reviews experimental platforms and measurement schemes. We then turn to quantum information science in \sref{sec:qis} and applications in \sref{sec:uses}, before examining outstanding controversies in \sref{sec:controversies}. Finally, we assess the current limitations of the field, including the small system sizes demonstrated to date, storage times constrained by decoherence, and the absence of a fully demonstrated charge--store--discharge--reset cycle that delivers work to a specified load, before outlining promising directions for future research.


\section{Thermodynamic foundations and dynamical framework}
\label{sec:framework}

This section establishes the thermodynamic and dynamical framework used
throughout the review. We begin by distinguishing the energy stored in a
battery from the work that can be extracted from it, and introduce
passivity and ergotropy as the corresponding state-based concepts. We
then examine how the accessible work depends on the allowed operations,
particularly in composite batteries, before extending the discussion to
open-system dynamics and the associated energy balance. The section
concludes by identifying the boundaries of this framework, including
the treatment of control costs, strong coupling, and experimental
readout.

We consider a finite-dimensional battery with a time-independent bare
Hamiltonian
\begin{equation}
	H_B=\sum_{j=1}^{d}\varepsilon_j
	|e_j\rangle\langle e_j|,
	\qquad
	\varepsilon_1\leq\varepsilon_2\leq\cdots\leq\varepsilon_d,
	\label{eq:Hspec}
\end{equation}
where an additive shift of the energy spectrum has no physical
consequence. The battery state is written as
\begin{equation}
	\rho=\sum_{j=1}^{d}r_j|r_j\rangle\langle r_j|,
	\qquad
	r_1\geq r_2\geq\cdots\geq r_d.
\end{equation}
A charging protocol of duration $\tau$ transforms an initial state
$\rho(0)$ into $\rho(\tau)$. For a fixed battery Hamiltonian, we
distinguish the stored energy,
\begin{equation}
	E_{\mathrm{stored}}(\rho)
	=\tr(\rho H_B)-\varepsilon_1,
	\label{eq:stored}
\end{equation}
from the energy deposited during a particular charging protocol,
\begin{equation}
	\Delta E_{\mathrm{ch}}(\tau)
	=\tr\!\left[(\rho(\tau)-\rho(0))H_B\right].
	\label{eq:charging-energy}
\end{equation}
These quantities coincide only when the initial battery is in its
ground state. The internal energy and von Neumann entropy are denoted by
$E_\rho=\tr(\rho H_B)$ and
$S(\rho)=-\tr(\rho\ln\rho)$, respectively, and
$\omega_\beta$ denotes the Gibbs state at inverse temperature
$\beta$. Unless stated otherwise, we set $\hbar=1$ in the theoretical
discussion and restore it when expressing energies and frequencies in
experimental units.

\subsection{Passivity, ergotropy, and stored energy}

The energy stored in a battery does not, by itself, determine how much
useful work can be extracted from it. This distinction is captured by
the notion of passivity. A state $\sigma$ is passive with respect to
$H_B$ if no cyclic unitary operation can lower its energy:
\begin{equation}
	\tr(\sigma H_B)
	\leq
	\tr(U\sigma U^\dagger H_B)
	\qquad \text{for every unitary } U.
\end{equation}
For a finite-dimensional system, a state is passive if and only if it
commutes with the Hamiltonian and its populations are non-increasing
with increasing energy. In other words, the largest population must
occupy a lowest-energy level, with the ordering understood consistently
within degenerate energy subspaces
\cite{allahverdyan2004,Perarnau2015}. Complete passivity requires that
$\sigma^{\otimes n}$ remain passive for every number $n$ of copies.
For a finite-dimensional battery with a non-degenerate ground level,
the completely passive states are Gibbs states, including the
zero-temperature limit
\cite{allahverdyan2004,Perarnau2015,alimuddin2020}. If the ground
level is degenerate, every state supported in the ground subspace is
also completely passive, whereas the zero-temperature Gibbs state
selects only the maximally mixed state over that subspace. Passivity
therefore places a constraint on the work available from a state,
independent of the details of the protocol used to prepare it.

The maximum work extractable from a state by a cyclic unitary operation
is called its ergotropy
\cite{allahverdyan2004,Alicki2013,campaioli2024}:
\begin{equation}
	\begin{split}
		\mathcal{W}(\rho)
		&=
		\tr(\rho H_B)
		-\min_U\tr(U\rho U^\dagger H_B)\\
		&=
		\tr\!\left[(\rho-\sigma_\rho)H_B\right],
	\end{split}
	\label{eq:erg}
\end{equation}
where
\begin{equation}
	\sigma_\rho
	=\sum_{j=1}^{d}r_j|e_j\rangle\langle e_j|
\end{equation}
is the passive state with the same spectrum as $\rho$. It is obtained
by assigning the largest eigenvalue of $\rho$ to the lowest-energy
eigenstate of $H_B$, the second-largest to the next-lowest, and so on.
The unitary attaining the minimum in \eqref{eq:erg} maps the
eigenbasis of $\rho$ onto the energy eigenbasis in this order.

Equivalently, if
$p_j=\langle e_j|\rho|e_j\rangle$ denotes the population of the
$j$th energy eigenstate, then
\begin{equation}
	\mathcal{W}(\rho)
	=\sum_{j=1}^{d}\varepsilon_j(p_j-r_j).
	\label{eq:erg-population}
\end{equation}
Here, the eigenvalues $r_j$ are arranged in non-increasing order, while
the energy eigenvalues $\varepsilon_j$ are arranged in non-decreasing
order. This expression makes explicit that ergotropy depends on the
population distribution in the energy basis relative to its passive
rearrangement. A state can therefore possess nonzero stored energy but
zero ergotropy if it is passive. Conversely, a state with a nonzero
ergotropy contains energy that can, in principle, be converted into
work by a suitable cyclic unitary.

The distinction between stored energy and ergotropy is central to the
assessment of battery performance. The former measures the energy
available above the ground state, whereas the latter measures the
portion that is extractable under unrestricted cyclic unitary
operations. In particular, a highly energetic state need not be an
effective work-storage state if its population distribution is passive.
The purity of a state alone is also insufficient to determine its
ergotropy; the relevant quantity is the relation between its spectrum
and the energy spectrum of the battery. The ergotropy itself can be
decomposed into a coherent contribution, associated with off-diagonal
coherences in the energy basis, and an incoherent contribution that
depends only on the populations; recent work has examined how these
two contributions evolve and trade off during charging
\cite{wangdou2026}.

The same construction also constrains the maximum energy
that can be deposited in a battery. The maximum energy reachable from
$\rho$ by a cyclic unitary operation is associated with the
antiergotropy, while the difference between the maximum and minimum
energies reachable from $\rho$ under entropy-preserving operations
defines the battery capacity $\mathcal C$
\cite{juliafarre2020,campaioli2024}. Ergotropy and antiergotropy thus
characterise the two directions of energy variation accessible under
unitary transformations, whereas the capacity bounds the total energy
span available when entropy is conserved. Maximising the energy stored
in a state, maximising its ergotropy, and maximising its capacity are
consequently distinct optimisation problems. Bounds on these quantities can be
obtained from properties of the driving interaction and the energy
fluctuations of the state
\cite{juliafarre2020,garciapintos2020}.

Energy fluctuations also constrain the rate at which a battery can be
charged. García-Pintos et al. showed that fluctuations of the
free-energy operator
\begin{equation}
	F=H_B+\beta^{-1}\ln\rho
\end{equation}
provide an upper bound on charging power
\cite{garciapintos2020}. Here the relevant quantity is the rate of
change of the extractable free energy relative to a reference bath at
inverse temperature $\beta$. Its expectation value differs from the
mean energy by an entropy term,
$\langle F\rangle=\langle H_B\rangle-\beta^{-1}S(\rho)$. For fixed
$H_B$, fixed $\beta$, and unitary evolution of the battery, the
entropy is constant and the two rates of change coincide; under
open-system dynamics the entropy contribution must be retained.
Within this framework, when the variance of $F$ vanishes at a given
instant, the instantaneous rate of change of the free energy vanishes
at that instant. This local condition does not exclude a nonzero
integrated energy change over a finite protocol, which requires the
bound to hold throughout the interval or the variance to remain zero
on it. The result is derived for closed-system unitary driving at a
fixed reference temperature $\beta$; its application to dissipative
charging or measurement-assisted protocols requires a separate
treatment of the associated energy and entropy exchanges.
The choice of operator entering such power bounds, and the assumptions
under which the bounds apply, remain subjects of further investigation
\cite{wang2021}.

\subsection{Restricted operations and collective work extraction}

Ergotropy in \eqref{eq:erg} assumes that arbitrary cyclic unitary
operations can be implemented on the battery. In practice, the
accessible operations may be restricted by locality, control
capabilities, ancillary resources, or the requirement that different
battery cells be operated in parallel. The amount of extractable work
therefore depends not only on the state and Hamiltonian, but also on
the operation set used to define the discharge process.

For a composite battery, possible restrictions include local unitaries
acting independently on individual cells, parallel local unitaries
applied simultaneously, and operations conditioned on measurements
performed on an ancillary system. Each restriction defines a
different operational notion of extractable work. Local ergotropy and
related extensions quantify the work accessible from a subsystem or
through joint operations on a system and its environment
\cite{sen2021,formicola2025,castellano2025}. Daemonic ergotropy
considers measurements on an auxiliary system that provide additional
information about the battery and can increase the work extracted
under measurement-conditioned operations
\cite{Daemonic2017,morrone2023,kua2025}. The energetic and
information-processing costs of implementing these measurements
must, however, be considered separately when assessing the efficiency
of a complete cycle. Catalysts provide another way to enlarge the set
of accessible transformations: an auxiliary system is returned to
its initial state at the end of the protocol, although its presence
can facilitate transformations that would otherwise be inaccessible
\cite{diaz2018,rodriguez2023a}. A weaker requirement is that the joint
unitary preserve only the mean energy of the auxiliary system, rather
than return its full state; such energy-invariant assistants can
likewise enlarge the accessible transformations \cite{chaki2026}.
Parallel ergotropy, in contrast, restricts extraction to simultaneous
local unitaries and provides a useful baseline for evaluating the
contribution of collective operations \cite{castellano2025}.

The role of collective operations was highlighted by Alicki and
Fannes, who showed that the work extractable from an ensemble of
identical batteries under global unitary operations can exceed the
sum of the ergotropies of the individual cells
\cite{Alicki2013}. The enhancement arises because a global operation
can rearrange the populations of the composite state in a way that
is inaccessible to independent local operations. Such a process can
generate correlations, including entanglement, among the cells during
work extraction. The additional work is therefore associated with
the global operation set rather than with an increase in the energy
of each cell considered separately.

\begin{figure}
	\centering
	\includegraphics[width=0.9\columnwidth]
	{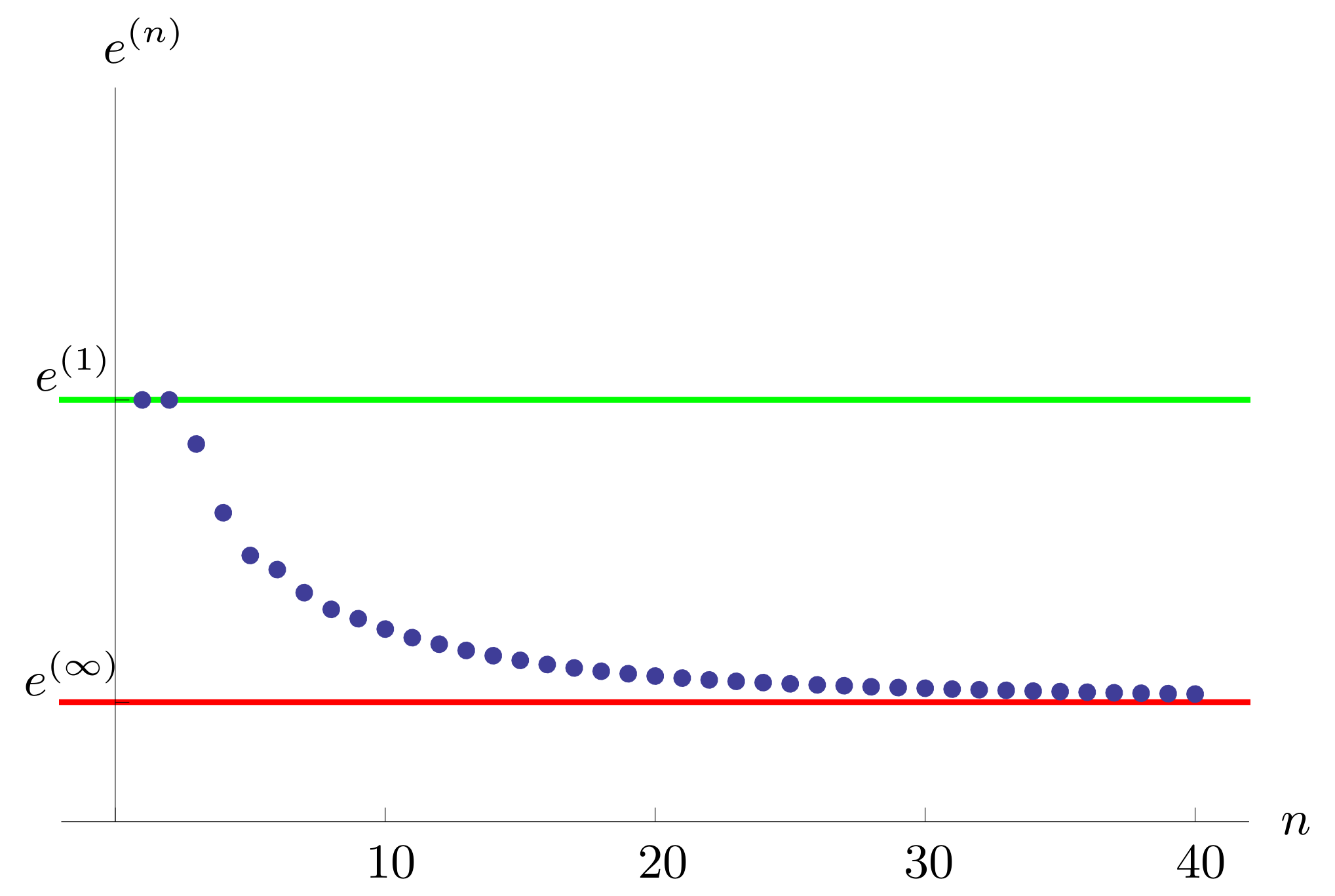}
	\caption{\label{fig:framework}
		Passive-state energy per copy, $e^{(n)}$, as a function of the
		number of copies $n$. The single-copy value $e^{(1)}$ approaches
		the asymptotic value $e^{(\infty)}$ as the number of copies
		increases. Their difference quantifies the additional work per
		copy accessible through global unitary operations. Reproduced
		from Ref.~\cite{Alicki2013}.}
\end{figure}

For many identical copies of a battery with a non-degenerate ground
state, the global-unitary ergotropy per copy approaches the difference
between the initial energy and the energy of the Gibbs state with the
same entropy \cite{Alicki2013,Perarnau2015}. Equivalently, this
difference can be expressed as a nonequilibrium free-energy difference
at the inverse temperature $\beta$ chosen so that the Gibbs state has
entropy $S(\rho)$. The result follows from the concentration of the spectrum
of $\rho^{\otimes n}$ in the typical subspace as $n$ becomes large:
a global rearrangement can then extract an increasing fraction of
the available energy above the corresponding passive state. The
remaining passive energy per copy approaches its asymptotic value,
as illustrated in \figrefshort{fig:framework}. The difference between
the single-copy and asymptotic passive energies quantifies the
additional work made accessible by collective operations.

This asymptotic result should be interpreted with two qualifications.
First, the extraction protocol requires a global operation acting
jointly on all copies; its implementation may involve substantial
control resources and its cost is not included in the ergotropy.
Second, the asymptotic limit is approached as the number of copies
increases and does not, by itself, establish a comparable advantage
for a finite-size device.

The scaling of collective charging power is subject to additional
constraints. Gyhm, Šafránek, and Rosa derived an upper bound on the
instantaneous charging power of a battery composed of $L$ identical
cells,
\begin{equation}
	|P(t)|\leq
	\frac{k}{2}
	\left\|H_s-E_{s,\min}\right\|
	\left\|V(t)-v_{\min}(t)\right\|,
\end{equation}
where $H=\sum_{l=1}^{L}H^{(l)}$ is the total bare Hamiltonian, $H_s$
is the single-cell Hamiltonian at a given cell, $E_{s,\min}$ is its
ground-state energy, $V(t)$ is the driving Hamiltonian, $v_{\min}(t)$
is its lowest eigenvalue, and $k$ is the largest number of cells
coupled together by a single term in $V(t)$ \cite{gyhm2022}. The first
factor involves only single-cell properties and is independent of
$L$, whereas $\|V(t)-v_{\min}(t)\|$ is a driving potential that can
grow with the amplitude and the number of driven terms. A comparison on
equal footing therefore requires the collective driving potential not
to exceed that of the corresponding parallel protocol,
$\|V(t)-v_{\min}(t)\|\leq
\|V^{\parallel}(t)-v^{\parallel}_{\min}(t)\|$
\cite{gyhm2022}. Under this equal-potential constraint, the ratio of
collective to parallel charging power is bounded by $\gamma k$, with
$\gamma$ independent of $L$. A local drive whose terms couple at most
a bounded number of cells ($k$ fixed) therefore cannot produce an
advantage growing with $L$; an advantage extensive in the system size
requires $k\propto L$, that is, genuinely global operations. The
result therefore identifies the nonlocality of the driving operation
as an important ingredient in collective power scaling. It does not,
however, remove the need to specify coupling normalisation or to
account for the energy invested in the control field when comparing
different charging protocols. These issues are considered in
Sec.~\ref{sec:metrics} and Sec.~\ref{sec:controversies}.
Collective extraction can also reduce work fluctuations, which is
a distinct effect from an increase in the mean extractable work
\cite{perarnau-llobet2019,vitagliano2018}.

\subsection{Open-system dynamics and energy balance}

Realistic quantum batteries exchange energy with chargers,
environments, and control fields. Their dynamics are therefore not
generally described by unitary evolution of the battery alone. Under
the weak-coupling and Markovian approximations, the reduced state
can be described by a Lindblad master equation,
\begin{equation}
	\dot\rho
	=-i[H_B+H_{\mathrm{c}}(t),\rho]
	+\sum_k\gamma_k\mathcal{D}[L_k]\rho,
	\label{eq:lindblad}
\end{equation}
where $H_{\mathrm{c}}(t)$ denotes the coherent control or
battery--charger coupling, $L_k$ are jump operators, $\gamma_k$
are their rates, and
\begin{equation}
	\mathcal{D}[L]\rho
	=L\rho L^\dagger
	-\frac{1}{2}\{L^\dagger L,\rho\}.
\end{equation}
For a time-independent bare battery Hamiltonian, the rate of change
of its internal energy can be separated into a coherent contribution
and a dissipative contribution:
\begin{equation}
	\frac{d}{dt}\tr(\rho H_B)
	=\dot{\mathcal{W}}-\dot Q,
	\label{eq:balance}
\end{equation}
with
\begin{align}
	\dot{\mathcal{W}}
	=&-i\tr\!\left(\rho[H_B,H_{\mathrm{c}}(t)]\right),\\
	\dot Q
	=&-\sum_k\gamma_k
	\tr\!\left[H_B\mathcal{D}[L_k]\rho\right].
\end{align}
Here, $\dot Q$ is defined as the heat current flowing from the
battery into its environment; with this convention, a positive
$\dot Q$ decreases the battery energy. The physical interpretation
of $\dot{\mathcal W}$ depends on the nature of $H_{\mathrm c}$.
It represents a coherent energy contribution to the battery's
energy balance, but should not in general be identified with
externally performed work. When $H_{\mathrm c}(t)$ describes an
externally prescribed control applied to the battery,
$\dot{\mathcal W}$ can be interpreted as the power delivered by
the external agent. When $H_{\mathrm c}$ instead describes the
interaction between the charger and the battery, the same term
represents a coherent energy current mediated by their coupling.
This current can flow in either direction, corresponding to
energy transfer from the charger to the battery or vice versa,
rather than work performed by an external agent.

If the battery Hamiltonian itself is explicitly time dependent,
an additional contribution
$\tr[\rho\,\partial_t H_B]$ must be included in the energy balance.
The separation between work and heat is thus tied to the chosen
system--environment partition and to the Hamiltonian used to
describe the battery
\cite{barra2019,barra2022,ahmadi2023}.

A nonequilibrium steady state satisfies
$d\tr(\rho H_B)/dt=0$, but this does not require the coherent and
dissipative currents to vanish separately. Persistent energy
currents can balance one another, leaving a finite steady-state
ergotropy sustained by an external drive
\cite{tacchino2020,kamin2023,kamin2024}. Whether such a state
constitutes a charged battery depends on the intended operation:
a state maintained by continuous driving may function as a
nonequilibrium energy conductor, whereas a stored-energy resource
must also be assessed after the drive is switched off. The
post-charging dynamics are therefore essential for distinguishing
persistent energy transport from energy storage.

The photonic systems discussed in later sections provide important
examples of the open-system framework. For $N$ two-level emitters
coupled to a single cavity mode, the coherent dynamics in the
rotating-wave approximation are described by the Tavis--Cummings
Hamiltonian,
\begin{equation}
	H_{\mathrm{TC}}
	=\omega_c a^\dagger a
	+\frac{\omega_q}{2}\sum_{j=1}^{N}\sigma_j^z
	+g\sum_{j=1}^{N}
	\left(a\sigma_j^+ + a^\dagger\sigma_j^-\right),
	\label{eq:TC}
\end{equation}
with cavity loss and emitter decay represented by dissipative
terms. Retaining the counter-rotating terms gives the Dicke
Hamiltonian. In the uniformly coupled case, the collective
light--matter coupling is proportional to $g\sqrt{N}$
\cite{Ferraro2018,Andolina2018,gemme2023,andolina2019a}.
The single-emitter coupling also depends on the cavity mode volume.
Consequently, increasing the number of emitters by changing the
cavity volume can modify both the collective field amplitude and
the single-emitter coupling. This dependence is central to the
normalisation issues discussed in Sec.~\ref{sec:controversies}.
In waveguide and photonic-band-gap systems, the corresponding
coupling is instead governed by the relevant mode structure and
spectral density
\cite{tabesh2020,song2024a}.

Repeated-interaction and collision models offer a complementary
description in which the environment consists of a sequence of
ancillas prepared in specified states
\cite{barra2022,landi2021,morrone2023a}. By treating each ancilla
as an explicit subsystem, these models allow the energy changes
of the battery and ancillas to be evaluated separately. They can
also make explicit the work associated with switching the
battery--ancilla interaction on and off. This accounting is
particularly useful when the distinction between work and heat
is otherwise ambiguous, and when the cyclic operation of a
charging protocol is at issue.

A quantised drive provides another description in which the
control field is included explicitly as part of the physical
system. In this setting, the energy supplied by the drive is
tracked through the joint dynamics of the field and the battery,
rather than being represented only by an externally prescribed
Hamiltonian. Work statistics can be defined through two-point
measurements of the relevant energy observable at the beginning
and end of a protocol. In the standard two-point measurement
scheme, the initial measurement removes coherence between
different energy eigenspaces; the resulting work distribution
therefore depends on the initial energy populations. Other
operational definitions, including schemes designed to retain
information about coherence, need not give the same statistics
\cite{friis2018,crescente2020,perarnau-llobet2019}. Protocols
optimised for mean energy can consequently differ from those
optimised for work fluctuations. Reporting the variance of the
work distribution, where accessible, provides information beyond
the mean energy change
\cite{imai2023,garciapintos2020}. Treating the drive quantum
mechanically also exposes the energetic cost of preparing its
initial state, a contribution that is often omitted from
efficiency estimates and is revisited in Sec.~\ref{sec:metrics}.

\subsection{Scope and limitations}

The framework above provides a common language for analysing
stored energy, ergotropy, collective operations, and open-system
charging. Its application nevertheless involves choices that
must be made explicit.

First, the ergotropy in \eqref{eq:erg} is a state functional
defined with respect to a specified battery Hamiltonian and an
assumed set of cyclic unitary operations. It does not include the
costs of generating, stabilising, or switching off the control
field. Nor does it automatically include the resources required
to implement a global or measurement-conditioned operation.
These costs must be incorporated separately when assessing the
performance of a complete charging and discharging cycle
\cite{barra2022,santos2022}.

Second, the separation between the battery Hamiltonian and the
interaction energy becomes less straightforward in the
strong-coupling regime. When the battery--charger interaction is
comparable to the bare subsystem frequencies, assigning energy
uniquely to the battery and to the charger may depend on the
chosen system--environment partition. In thermal settings, an
effective description may require the Hamiltonian of mean force
\cite{wang2024a,gemme2024,dou2022}. The operational definition
of stored energy and extractable work should therefore be stated
together with the Hamiltonian convention adopted.

Third, theoretical ergotropy and experimentally accessible work
are not identical notions. Ergotropy is evaluated from the
density operator, whereas its experimental determination may
require state tomography or other measurement protocols with
finite resolution, limited access, and non-negligible resource
costs \cite{li2025d,gemme2022}. If only populations are measured,
the stored energy may be accessible without a complete
reconstruction of the ergotropy, which can also depend on
coherences and on the spectrum of the state.

These considerations delimit the claims that can be made from
a state-based measure alone. A meaningful assessment of a
quantum battery must specify the battery Hamiltonian, the
operation set used to define extractable work, the treatment
of control and interaction energies, and the measurement
procedure used to infer the relevant quantities. These choices
provide the foundation for the performance metrics and
experimental comparisons developed in the following sections.
	

\section{Figures of merit}\label{sec:metrics}

The performance of a quantum battery (QB) is characterised by several
figures of merit, each of which captures a different aspect of its
operation. Their values, however, depend not only on the physical
protocol but also on the conventions adopted in defining and comparing
them. In particular, the scaling of a performance measure with the
number of battery units can change depending on whether the coupling
per unit or the total control strength is held fixed. Likewise, a
reported quantum advantage depends on the choice and optimisation of
the classical baseline. We discuss the main figures of merit below,
following the sequence of battery operation from energy storage to
work extraction and long-term operation.

The energy stored in a battery is the energy above its ground-state
value at the end of charging, given by $E(\tau)$ in
\eqref{eq:stored}. It can generally be reconstructed from measurements
of the energy-level populations. By contrast, the work extractable
through cyclic unitary operations is quantified by the ergotropy
$\erg(\rho(\tau))$ in \eqref{eq:erg}, which depends on the state and
the battery Hamiltonian. The distinction is important because a
battery can store substantial energy while having little extractable
work if its state is close to passive. Capacity provides a further
characterisation by bounding the energy accessible along the
unitary orbit of a given state \cite{juliafarre2020,campaioli2024}.
Maximising stored energy, maximising ergotropy, and approaching the
capacity bound are thus independent optimisation problems. Conversely,
maximising ergotropy does not necessarily maximise stored energy.
Reported values of stored energy, capacity, and ergotropy are thus not
interchangeable, and comparisons must specify which quantity is being
optimised.

Power characterises how rapidly energy is deposited in the battery.
The instantaneous charging power is
$P(t)=\dd E_\rho/\dd t$, whereas the average charging power over a
protocol of duration $\tau$ is
$\bar P=\Delta E_{\mathrm{ch}}(\tau)/\tau$, where
$\Delta E_{\mathrm{ch}}$ is defined in \eqref{eq:charging-energy}
\cite{Binder2015,juliafarre2020}. Both have
dimensions of energy per unit time when $\hbar$ is restored. The term
``charging power'' is used here for these dimensional quantities;
``charging speed'' and ``charging rate'' refer more generally to the
rate at which the battery energy increases and do not define
independent figures of merit. Quantum speed limits constrain the
minimum time required to reach a target state. For example, reaching
an orthogonal target within a time $\tau$ requires sufficiently large
fluctuations of the driving Hamiltonian
\cite{Binder2015,garciapintos2020}. Julià-Farré et al. derived bounds
on battery capacity and charging power that make this constraint
explicit \cite{juliafarre2020,garciapintos2020}. García-Pintos et al.
related charging power to fluctuations of a free-energy operator
\cite{garciapintos2020}. A subsequent analysis challenged this
derivation for both closed and open dynamics, including the choice
of operator used to formulate the bound \cite{wang2021}. Other
approaches employ the quantum Fisher information of the evolving
state to relate the achievable power to the speed of its trajectory
in Hilbert space \cite{shrimali2024,caravelli2021}. These bounds
constrain the dynamics generated by the driving Hamiltonian, but do
not, by themselves, account for the energy required to generate and
control the drive.

The role of coupling normalisation is particularly clear in
cavity-based systems. In the Tavis--Cummings model
\eqref{eq:TC}, the collective coupling scales as $g\sqrt{N}$, where
$g$ is the single-emitter coupling and $N$ is the number of emitters,
while $g$ itself depends on the cavity-mode volume. Increasing $N$ at
fixed mode volume therefore leaves $g$ unchanged while the collective
coupling grows as $\sqrt{N}$; increasing the mode volume in proportion
to $N$ at fixed emitter density instead keeps $g\sqrt{N}$ approximately
fixed while lowering $g$. Consequently, comparing collective charging
with parallel charging at fixed per-emitter coupling is not equivalent
to comparing the two protocols at fixed total field amplitude.
Although both comparisons may be described as collective charging,
they correspond to different resource constraints
\cite{zhang2023,gyhm2024}. A scaling exponent alone
therefore does not identify the physical origin of an enhancement.
Nevertheless, the normalisation convention is not always reported
alongside the exponent.

Much of the debate over quantum charging advantage centres on the
ratio
$\Gamma_N=\bar P_{\mathrm{coll}}/\bar P_{\mathrm{par}}$, which
compares the average power of a collective protocol with that of a
parallel protocol acting on $N$ battery units. Its value depends
critically on the resources and operations available to the parallel
protocol. Binder et al. introduced this comparison through the
Quantacell, an array of two-level cells charged either by independent
local drives or by a single global operation
\cite{Binder2015}. Using a quantum speed limit, they bounded the
maximum charging power and showed that the achievable power is
governed by the energy variance of the drive, rather than directly
by the number of cells. Their derivation assumes closed-system
unitary driving and does not include the cost of implementing the
global operation. Campaioli et al. instead considered the minimum
time required to reach a target state under different classes of
unitary operations. They constructed a circuit in which a two-body
interaction reaches the target along a shorter path than any product
of local unitaries \cite{Campaioli2017}. In this setting, the
advantage arises from the allowed operation set rather than from a
specific charging Hamiltonian; the comparison is between idealised
circuits and does not include dissipation or control costs. Ferraro
et al. obtained $\Gamma_N\propto\sqrt{N}$ for the Dicke battery
under this type of comparison \cite{Ferraro2018}. Gyhm et al. showed
that an advantage extensive in $N$ requires global operations and
derived a bound on the scaling achievable by local protocols
\cite{gyhm2022}. Their bound applies to $k$-local interactions,
in which each interaction term involves at most $k$ battery units,
and allows extensive scaling only when $k\propto L$, that is, for
genuinely global operations.

\begin{figure}
	\centering
	\includegraphics[width=0.9\columnwidth]{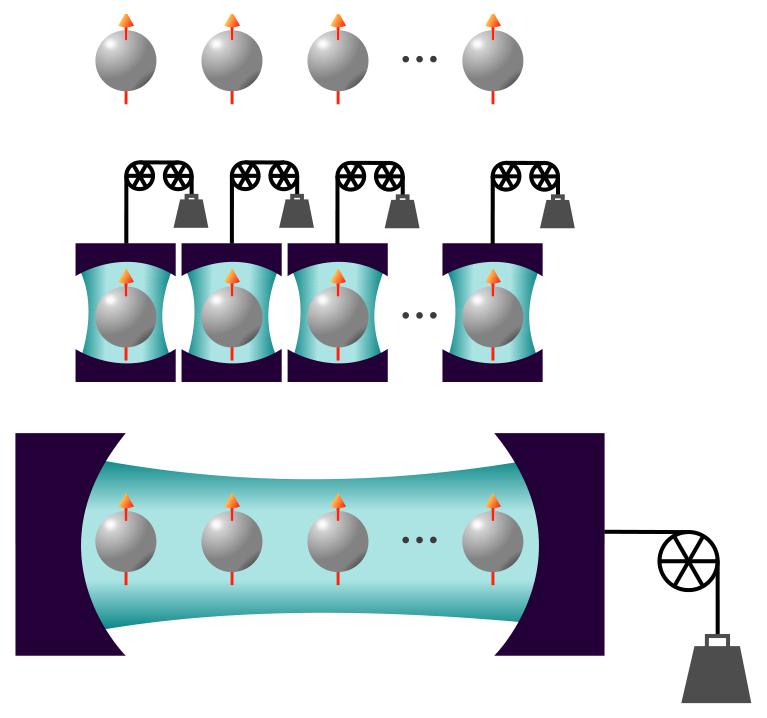}
	\caption{\label{fig:quantacell} The Quantacell baseline. An array
		of two-level cells charged either by independent local drives
		or by a single global operation. Reproduced from
		\cite{Binder2015}.}
\end{figure}

\begin{figure}
	\centering
	\includegraphics[width=0.9\columnwidth]{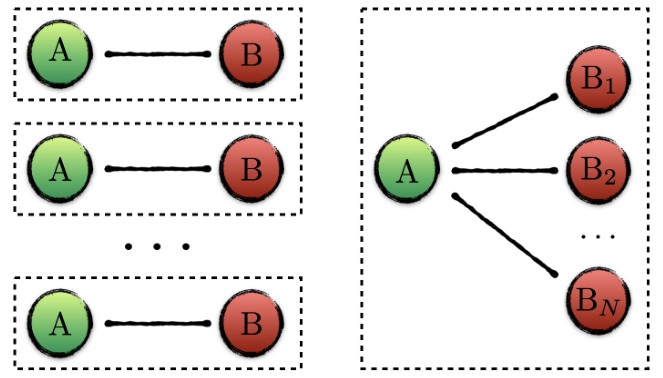}
	\caption{\label{fig:spinmodel} Collective-versus-parallel
		comparison within a single many-body spin model. Both protocols
		are treated on the same footing. Reproduced from
		\cite{andolina2019b}.}
\end{figure}

The interpretation of such enhancements has also been revisited
from the perspective of coupling normalisation. Under certain
conditions, an increase in the field amplitude associated with the
collective coupling can mimic the effect attributed to a collective
operation. A meaningful comparison therefore requires the
parallel and collective protocols to be placed on the same footing:
their control parameters should be optimised independently, while
the per-unit coupling and total control energy are treated
consistently \cite{zhang2023,gyhm2024}. Andolina et al. performed
such a comparison within a single spin model, treating the parallel
and collective protocols on the same footing
\cite{andolina2019b}. The two representative baselines underlying
$\Gamma_N$ are illustrated by the Quantacell in
\figrefshort{fig:quantacell} and the spin model in
\figrefshort{fig:spinmodel}.

Efficiency is another widely used figure of merit, but its
definition is less standardised because the energy input can be
accounted for in different ways. A natural definition is
$\eta=\erg_{\mathrm{out}}/W_{\mathrm{in}}$, where
$\erg_{\mathrm{out}}$ denotes the extractable work and
$W_{\mathrm{in}}$ the energy input. The latter may refer to the
energy lost by the charger or the work performed by a classical
drive. A more comprehensive accounting may also include the energy
required to generate and switch the drive, or the energy supplied
by an environment that sustains a dissipative current
\cite{barra2022,santos2022,ahmadi2023}. In repeated-interaction
protocols, the work associated with switching the interaction can
be explicitly included. The resulting efficiency may then be a
stochastic quantity with its own probability distribution, rather
than a single ratio \cite{barra2022,landi2021}. Similarly, when
measurement or feedback is involved, the energetic costs of
information acquisition and erasure should be considered in the
overall accounting \cite{gherardini2020,mitchison2021}. Thus,
efficiency values cannot be meaningfully compared unless the
definition of the input energy and the costs included in its
denominator are clearly specified.

Stability characterises how well a battery retains its capacity to
deliver work after charging. A charged battery left coupled to its
environment may undergo relaxation, leading to a loss of ergotropy
even when some of its energy remains stored. The relevant quantity
is therefore not only the energy or ergotropy at the end of charging,
but also the time over which the stored work remains extractable
\cite{pirmoradian2019,song2025,xu2024}. Self-discharge can be
suppressed through mechanisms such as dark states, adiabatic or
transitionless driving, environmental band-gap engineering, and
bound states in structured reservoirs
\cite{quach2020a,santos2019,chen2025a,zhang2025c,song2025}.
For a battery prepared in its highest-energy state and subsequently
discharged under local noise, correlated depolarizing and bit-flip
channels can provide varying degrees of protection for global and
local performance relative to independent channels, with the
protected quantities and the size of the effect depending on the
channel and the correlation strength \cite{wang2025h}. Repeated
operation introduces an additional source of degradation:
successive charging and discharging cycles can affect both state
preparation and the system's coupling, a process commonly referred
to as ageing \cite{pirmoradian2019,razzoli2025}. Consequently, a
battery with high average charging power $\bar P$ but a short
storage time may deliver less extractable work over a complete
operating cycle than a slower but more stable battery.

Beyond their mean values, energy and work are also characterised
by fluctuations. Energy measurements on a finite battery yield a
probability distribution whose variance can depend on the system
size, quantum coherence, the driving field, and coupling to the
environment \cite{crescente2020,imai2023,friis2018}. Work
fluctuations are therefore relevant to the precision and
reliability of energy storage and extraction. Collective operations
can, in some settings, reduce the variance of extracted work while
increasing its mean. Charging bounds can consequently be refined
by considering the statistics of extractable work rather than its
mean alone \cite{perarnau-llobet2019,garciapintos2020,imai2023}.
Friis and Huber derived a trade-off between work and correlations
in Gaussian charging. Subsequent work showed that anomalous
discharging can occur when the ergotropic and energetic orderings
of two states differ \cite{friis2018,vitagliano2018,medina2025}.
Reporting only the mean power, without its variance or success
probability, may therefore conceal protocols whose performance
is highly variable across experimental runs.

Assessing these fluctuations experimentally requires access to
the relevant energy or work distributions. Since ergotropy is a
functional of the quantum state, its evaluation generally requires
quantum-state tomography or a model that specifies the relevant
coherences. In optical platforms, detectors typically record
intensities or photon counts, from which the density matrix must
be reconstructed. This reconstruction introduces additional
uncertainties and relies on assumptions about the relevant loss
channels \cite{li2025d,gemme2022,quach2022}. Variance estimates
are therefore not directly comparable unless the reconstruction
procedure, Hilbert-space truncation, and number of measurement
repetitions are also reported. In particular, a cutoff sufficient
to reproduce the mean energy may fail to capture the tails of the
work distribution accurately \cite{imai2023,friis2018}.

These figures of merit are interdependent and can impose competing
requirements on battery operation. Increasing $\bar P$ by reducing
the charging time $\tau$ generally requires stronger driving, which
may increase the control energy and thereby affect the efficiency,
depending on whether this cost is included in its definition.
Charging a battery close to its capacity need not maximise its
ergotropy, since the capacity bounds the energy span available under
entropy-preserving operations rather than the work extractable by a
cyclic unitary. Protecting a charged state against environmental decay
may require decoupling it from the environment or applying
continuous control. The former can remove the channel used in
dissipative charging, whereas the latter introduces additional
control costs. Likewise, increasing $N$ at fixed total coupling
can lead to different scaling behaviour from increasing $N$ at
fixed per-unit coupling. No single figure of merit can therefore
provide a complete assessment of battery performance.

Meaningful comparisons across different models and platforms
require explicit statements of the conventions underlying each
reported quantity. We therefore introduce a five-entry ledger
that will be used throughout this Review:
(i) the quantity being optimised;
(ii) the classical baseline and whether it is independently
optimised;
(iii) the coupling normalisation and total control energy,
including which quantity is held fixed;
(iv) the costs included in the efficiency denominator; and
(v) the measured observable and the storage interval before
readout. Each entry addresses a question that should be answerable
from the reported data. The first identifies the functional being
maximised; the second specifies the baseline protocol and whether
its free parameters are independently optimised or held fixed;
the third states what remains fixed as $N$ increases, such as the
coupling per unit or the total control energy; the fourth accounts
for the costs included in the efficiency denominator, including
those associated with driving, measurement, feedback, and reset;
and the fifth identifies the observable used to assess performance
and the storage time preceding readout. Failure to specify any of
these entries limits the reproducibility and comparability of the
reported result.

The experimental comparison in \sref{sec:experiment} illustrates
how the ledger distinguishes quantities that might otherwise be
treated as equivalent, while \sref{sec:controversies} uses the
same framework to separate established results from claims that
depend on particular operating conditions. For scaling results,
the range of $N$ used in the fit, numerical truncation, and
convergence criteria should also be reported. An exponent
accompanied by these details constitutes a testable prediction
that can be independently examined on another platform.


\section{Charging architectures and protection mechanisms}
\label{sec:types}

Quantum batteries can be classified according to how energy is
injected into the storage system and how its subsequent transfer or
retention is controlled. This perspective is more informative than
a classification based solely on the underlying physical platform,
since the same platform can support different charging mechanisms,
while a given mechanism can be implemented in several physical
settings. Broadly, energy can be supplied directly by an external
drive, transferred coherently from an auxiliary charger or through
many-body interactions, or delivered through an engineered
environment. A further set of strategies addresses the retention
of stored energy by suppressing backflow or protecting the battery
against environmental perturbations. These mechanisms are not
mutually exclusive: a given device may combine several of them.
We discuss them in turn, focusing on their physical principles,
representative implementations, and resource requirements.

\subsection{Directly driven batteries}

In directly driven architectures, energy is supplied by an external
field acting on the battery itself. The charging protocol is
typically implemented by a time-dependent modulation of the
battery Hamiltonian or by a prescribed drive coupled to its
degrees of freedom. Representative approaches include pulsed and
harmonic driving, parametric amplification, two-photon processes,
and counterdiabatic protocols
\cite{zhang2019,chen2020,downing2023,downing2024,downing2024b,yang2026}.
Three-level systems provide additional control channels. In
particular, stimulated Raman adiabatic passage and
shortcuts-to-adiabaticity implementations can transfer population
while reducing occupation of lossy intermediate states
\cite{dou2020,dou2021}.
Periodic modulation and Floquet engineering offer another means
of controlling the charging dynamics, with the quasienergy
structure determining the stability of the driven states
\cite{bai2020,mondal2022}. More recently, optimal-control and
machine-learning approaches have been used to identify driving
waveforms that exploit favourable regions of the parameter space,
including regimes near quantum critical points
\cite{erdman2024,rodriguez2024,evangelakos2024,abah2022,grazi2025}.

Optical fields provide a natural implementation of this class
of protocols because their amplitude, phase, frequency, and
polarisation can be controlled. Quadratic and parametric
interactions enable the charging of bosonic modes through
one- or two-photon processes, whereas coherently driven
three-level emitters can realise dark-state population transfer
\cite{downing2023,downing2024b,dou2020,dou2021}. These schemes
offer considerable flexibility in shaping the charging dynamics.
Their performance, however, depends on resources that are
external to the battery. Increasing the drive amplitude or
shortening the pulse generally requires additional field energy
and bandwidth, while multilevel protocols introduce extra
levels and control channels that must themselves be stabilised.
Consequently, a short charging time or a large stored energy
does not, by itself, establish an improvement in charging
efficiency.

The central trade-off in directly driven batteries is therefore
between dynamical control and the resources required to implement
it. Adiabatic protocols can improve robustness against parameter
variations, but their long duration may limit the average charging
power. Counterdiabatic driving can shorten the protocol, although
the auxiliary fields needed to implement it introduce additional
control costs. Likewise, optimal-control methods can identify
high-performance waveforms, but the resulting advantage depends
on whether the energy and bandwidth required to realise those
waveforms are included in the resource accounting. Direct driving
thus provides a versatile route to charging, while also making
the distinction between battery performance and control cost
particularly important.

\subsection{Charger-mediated and many-body batteries}

In charger-mediated architectures, energy is initially stored
in an auxiliary system and subsequently transferred to the
battery through a coherent interaction. The Dicke and
Tavis--Cummings models, in which multiple two-level emitters
couple to a common cavity mode, provide the standard examples
\cite{Ferraro2018,gemme2023,crescente2020a,wang2024a,dou2022,yang2024}.
Extensions include two-photon and intensity-dependent
interactions, off-resonant coupling, interatomic interactions,
multilevel emitters, and multimode resonator--qutrit couplings
\cite{crescente2020a,huang2023,gemme2024,wang2024a,zahia2025,yang2024b}.
In spin-chain batteries, energy is instead redistributed through
interactions between neighbouring battery units, so that the
many-body interaction itself provides the charging channel
\cite{Le2018,zhang2024,mojaveri2024a,dou2022a,zhang2025}.
Disorder, many-body localisation, and proximity to quantum
critical points have also been explored as means of controlling
energy transport and charging dynamics
\cite{rossini2019,arjmandi2023,catalano2024,grazi2024}.
Related proposals based on Sachdev--Ye--Kitaev models and
free-fermion systems extend these ideas to different interaction
graphs and dynamical regimes
\cite{rosa2020,rossini2020,grazi2025a}. Continuous-variable,
optomechanical, micromaser, and organic-molecular systems
provide further implementations involving bosonic or hybrid
degrees of freedom
\cite{wang2024,qi2021,gangwar2024,konar2024a,shaghaghi2022,ueki2022,li2025a}.

\begin{figure}
	\centering
	\includegraphics[width=0.9\columnwidth]{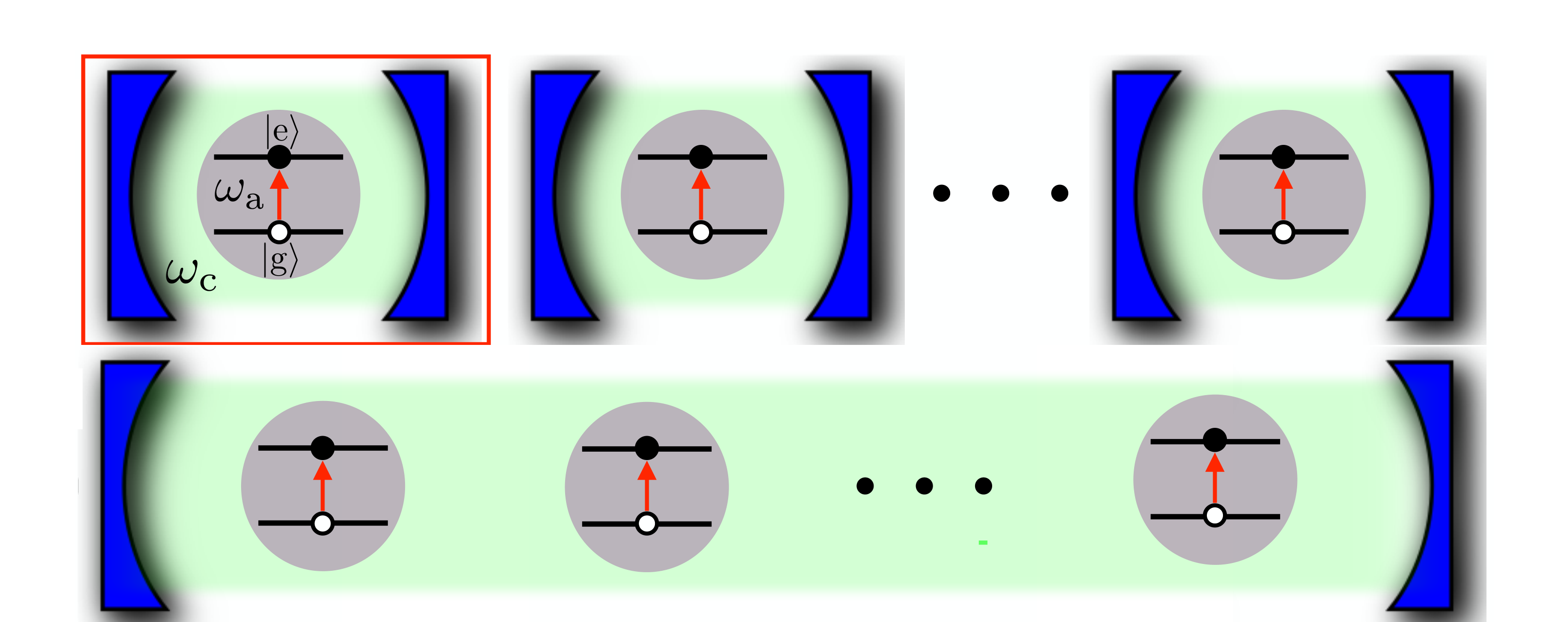}
	\caption{\label{fig:dicke} The Dicke battery. An ensemble of
		two-level emitters is coupled to a common cavity mode and
		compared with independently driven Rabi cells, reproduced
		from \cite{Ferraro2018}.}
\end{figure}

A principal motivation for collective charging is that a common
charger can couple to many battery units simultaneously. In
cavity-based systems, the collective light--matter coupling
can scale as $g\sqrt{N}$, where $g$ is the single-emitter
coupling strength and $N$ is the number of emitters. This
collective enhancement can produce charging powers that grow
faster than linearly with system size under suitable
normalisations and operating conditions
\cite{Ferraro2018,quach2020,quach2022,tibben2025}. The
Dicke-battery proposal by Ferraro et al. established a
paradigmatic setting for studying this effect, in which an
ensemble of two-level systems is coupled to a common cavity
mode \cite{Ferraro2018}. The Tavis--Cummings model retains
the excitation-conserving light--matter interaction, whereas
the full Dicke model also includes counter-rotating terms.
As illustrated in \figrefshort{fig:dicke}, the collective
configuration can be compared with an array of independently
driven Rabi cells. Multilevel extensions, including
$\Xi$-type emitters, provide additional pathways for
collective energy transfer while retaining the essential
role of the common mode \cite{yang2024}.

The scaling of the charging power, however, depends on the
precise definition of the charging protocol and on how the
coupling resources are normalised. In particular, the
collective and parallel configurations need to be compared
under a clearly specified constraint on the coupling strengths
or total driving resources. The charging time at which the
power is evaluated also matters, since coherent energy
exchange can produce oscillations and make the maximum
power sensitive to the chosen charging interval. Thus,
superlinear scaling is a statement about a specified
dynamical and resource-constrained comparison, rather than
an intrinsic property of collective coupling alone. These
issues are examined further in~\sref{sec:controversies}.

The initial state of the charger is another important resource.
Fock, coherent, and squeezed states can lead to different
charging dynamics even when their mean energies are equal;
the charger state must therefore be regarded as part of the
protocol specification
\cite{Andolina2018,andolina2019a,yang2024a,centrone2023,rinaldi2025}.
Moreover, correlations generated between the charger and
battery can affect the amount of energy that is ultimately
available for extraction. Energy stored in the battery
subsystem need not be entirely extractable as work when
part of the relevant correlations or coherence is encoded
in the joint charger--battery state
\cite{andolina2019a,shi2022,gyhm2024}. In the
ultrastrong-coupling regime, counter-rotating interactions
can further modify the energy assigned to the battery and
complicate the use of its bare Hamiltonian as the relevant
energy observable
\cite{wang2024a,gemme2024,dou2022}. These considerations
show why a power-per-cell figure alone cannot fully
characterise the performance of a charger-mediated battery.

\subsection{Environment-mediated and remote charging}

An environment can act not only as a source of dissipation but
also as an energy source or a mediator of energy transfer. A
thermal or nonequilibrium reservoir can, under suitable
conditions, prepare an inverted population that is subsequently
transferred to a battery through an auxiliary charger. Collision
models provide a particularly transparent description of this
process, in which a sequence of ancillas deposits energy into
the battery in controlled steps
\cite{barra2019,farina2019,tacchino2020,landi2021,barra2022,massa2025}.
A dissipative three-level mediator can likewise generate unidirectional
energy flow from an external source to the battery and stabilize a
maximal-ergotropy state independently of the battery's initial state
\cite{zhang2025d}.
Environmental memory offers a different resource. In a
non-Markovian setting, energy previously transferred from the
battery to its surroundings can partially return, modifying
the charging dynamics and, in some cases, prolonging the
retention of energy
\cite{tabesh2020,kamin2020,morrone2023a,bhanja2024,xu2024}.
Common or structured reservoirs can also mediate interactions
between spatially separated units, enabling energy transfer
without a direct coherent coupling
\cite{xu2021,xu2022,xu2022a,liu2024,chen2025a}.
Waveguide bound states, photonic band gaps, and non-Markovian
electromagnetic modes are examples in which the reservoir
provides the transmission channel between a charger and a
remote battery
\cite{song2024a,hu2025,wang2025c,han2025}.
Measurement and feedback constitute a related, but
conceptually distinct, approach: the control protocol is
conditioned on information obtained from the environment or
an ancillary system, thereby linking energy transfer to
measurement and information processing
\cite{gherardini2020,mitchison2021,yao2022,du2025}.

Photonic environments provide a useful setting for studying
remote charging. A waveguide with a suitable band structure
can support a bound state that retains part of the field near
the emitter. The resulting field-mediated interaction allows
energy exchange with a spatially separated battery without
requiring a direct coherent link
\cite{song2024a,hu2025,han2025}. Structured
spectral densities, coupled cavities, and photonic-crystal
environments provide related ways of shaping the reservoir
response. In these systems, the relevant memory timescale is
set by physical properties such as the reservoir bandwidth
and the dispersion relation, rather than by an independent
phenomenological memory parameter
\cite{tabesh2020,xu2022a,chen2025a}. The environment is
therefore an engineered component of the charging protocol.
Preparing and maintaining a band gap, a bound state, or a
nonequilibrium reservoir requires resources that should be
included when assessing the overall performance. Likewise,
an advantage confined to a narrow spectral window should
be reported together with the parameter range over which
it occurs.

The role of the environment also complicates the separation
between work and heat. When the reservoir participates
coherently in energy exchange with the battery, the
identification of heat and work depends on the chosen
system--environment partition and, in strongly coupled
regimes, may require an effective description based on the
Hamiltonian of mean force
\cite{ahmadi2023,carrega2020,crescente2024}. Non-Markovian
memory does not necessarily improve energy retention:
depending on the spectral density and operating regime, it
can also accelerate energy loss
\cite{kamin2020,tiwari2023,liu2025}. A persistent oscillation
of energy between a charger and a battery should therefore
not be interpreted automatically as improved storage. Its
practical relevance depends on whether the energy can be
extracted when required, rather than merely exchanged
reversibly within the coupled system. Similarly, claims that
noise acts as a resource require a specification of the
reservoir state, its preparation procedure, and the
associated energetic cost
\cite{ghosh2021,liu2025,shastri2025}.

\subsection{Directional and protection-based designs}

The preceding architectures specify how energy is supplied
to or transferred into a battery. A separate question is how
to prevent the stored energy from flowing back to the charger
or being lost to the environment. Directional and
protection-based designs address this problem by engineering
the pathways through which energy can propagate or decay.
Their mechanisms include flux-controlled interference,
directional mediators, and reservoir engineering
\cite{ahmadi2024,sun2025,guo2025,khan2025,zafar2026,lin2026}.
Dissipation can itself generate directionality when coherent
and dissipative pathways interfere, while engineered
reservoirs can further modify the resulting transfer
\cite{zafar2026,lin2026,khan2026}. Chiral squeezing provides
another route: a driven bosonic chain can use parametric
amplification and squeezing to modify the fluctuations and
the effective state of the system
\cite{ahmadi2026}. Other proposals focus less on directional
transfer than on protecting the charged state. Topological
and higher-order topological designs use edge or corner
modes to reduce sensitivity to specified forms of disorder
\cite{lu2025,zhao2022,ezawa2026,cavazzoni2026}.
Non-Hermitian and parity-time-symmetric models engineer
asymmetric transport, often in the vicinity of exceptional
points
\cite{konar2024,yang2025a}. Dark states, subradiance, and
symmetry-protected subspaces can instead suppress selected
decay channels
\cite{quach2020a,liu2019,khodadad2025a,fasser2024}.
Finally, catalysts, indefinite causal order,
measurement-based auxiliary protocols, and
energy-invariant ancillary systems modify the allowed
operations and can change charging performance without
necessarily changing the battery Hamiltonian
\cite{rodriguez2023a,zhu2023,qu2023,chaki2025,chaki2026}.
No-go theorems and analyses of asymptotic freedom provide
complementary bounds on the gains available from such
protocol-level resources
\cite{sathe2025,purkait2026}. In graph-structured
many-body batteries, for example, the extractable work can
remain extensive while the maximum charging power grows
superlinearly with system size
\cite{ghosh2025}.

Nonreciprocal transfer generally arises from interference
between distinct pathways connecting the same input and
output channels. The relative phase can be controlled by a
flux threading a coupling loop or by the phase of a coherent
interaction relative to a shared reservoir
\cite{ahmadi2024,sun2025,guo2025}. Photonic platforms are
particularly suitable because coupling phases and loss rates
can often be tuned independently. Topological designs rely
on a different mechanism: their protection follows from
the structure of the relevant bands and the symmetries
that support the edge or corner modes
\cite{lu2025,zhao2022,cavazzoni2026}. These forms of
protection should not be conflated. Interference-based
directionality is generally sensitive to detuning and phase
errors, whereas topological protection applies only to
perturbations that preserve the relevant symmetry or
spectral gap. Neither mechanism, by itself, guarantees
protection against arbitrary amplitude damping. Similarly,
gain in a non-Hermitian effective description must be
supplied by an external pump, whose energetic cost is not
captured by the effective Hamiltonian alone
\cite{konar2024,yang2025a}.

These proposals therefore rely on different conditions.
Interference-based directionality requires well-defined
pathways and a controlled relative phase, and it is limited
by detuning and loss. Topological protection is robust only
against perturbations within the class allowed by the
protecting symmetry or gap. Non-Hermitian gain requires an
external energy supply, while a catalytic protocol must
return its auxiliary system sufficiently close to its
initial state for the catalyst to be reusable
\cite{qu2023}, and an energy-invariant assistant need
preserve only the mean energy of the auxiliary system
\cite{chaki2026}. These requirements are part of
the physical implementation, not merely technical details
of the theoretical model.

\begin{figure}
	\centering
	\includegraphics[width=0.7\columnwidth]{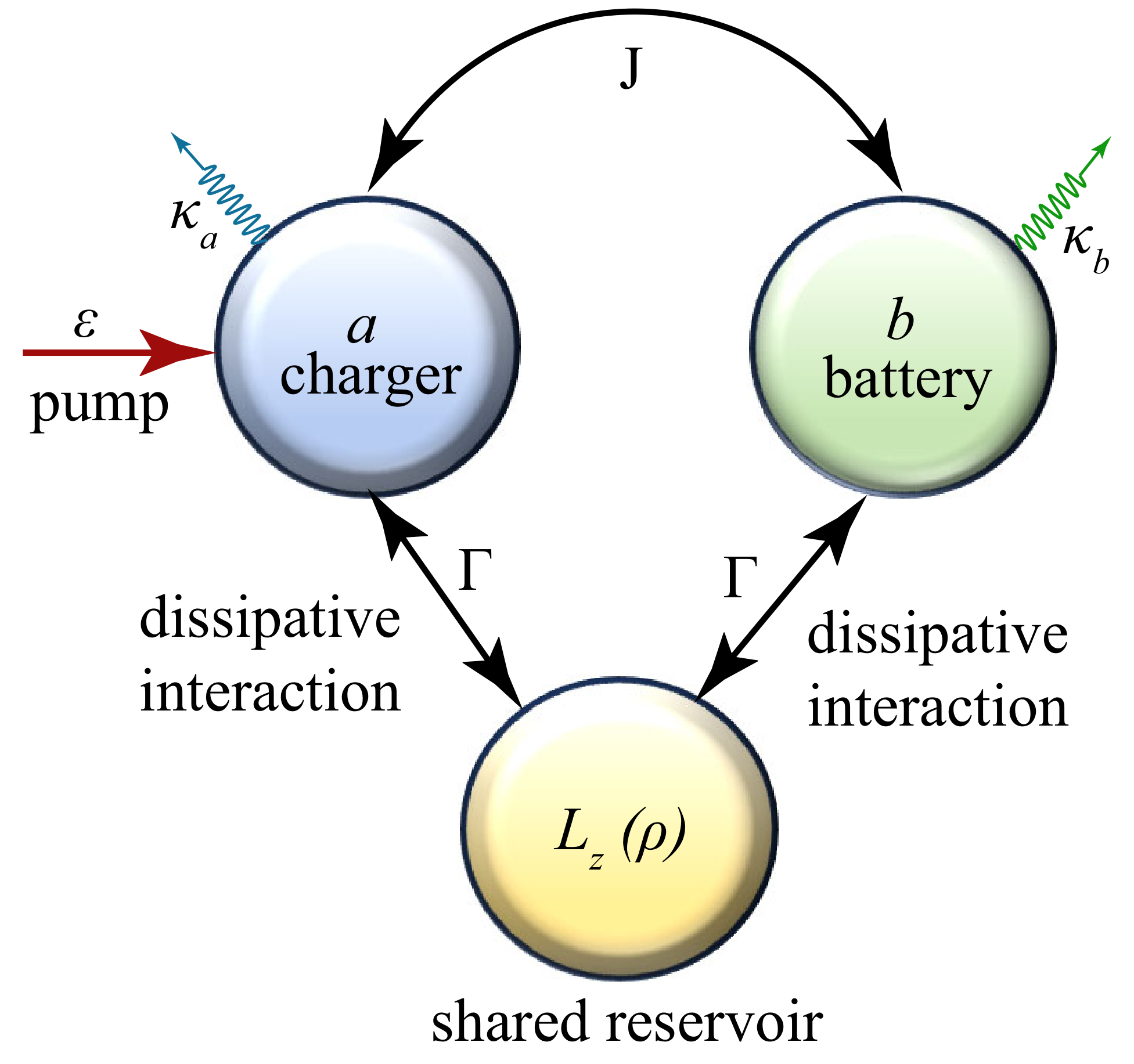}
	\caption{\label{fig:ahmadi} Directional energy transfer
		mediated by a shared reservoir. A coherent coupling
		connects the charger and battery, which also interact
		collectively with a common reservoir, reproduced from
		\cite{ahmadi2024}.}
\end{figure}

\begin{figure}
	\centering
	\includegraphics[width=0.9\columnwidth]{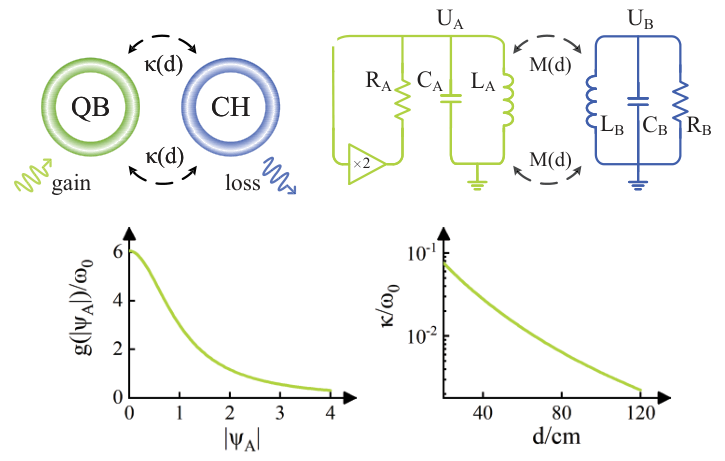}
	\caption{\label{fig:pt} Directional energy transfer near
		an exceptional point in a parity-time-symmetric
		resonator arrangement, reproduced from
		\cite{yang2025a}.}
\end{figure}

\begin{figure*}
	\centering
	\includegraphics[width=0.9\textwidth]{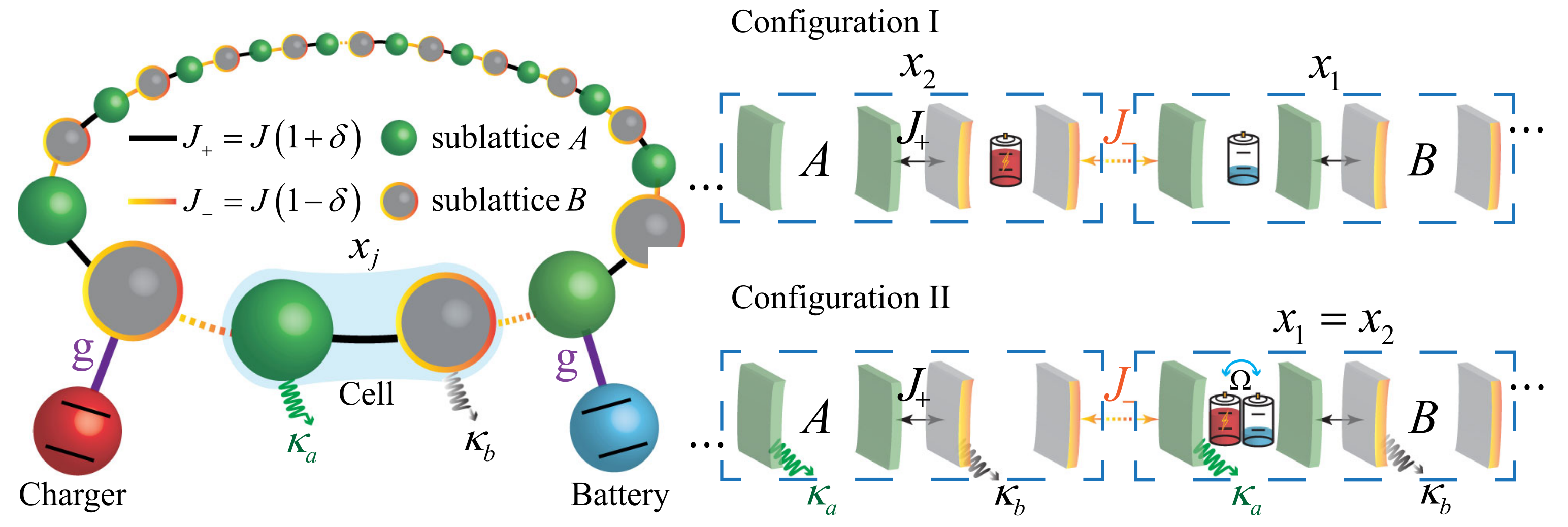}
	\caption{\label{fig:topological} A topological charging
		chain. A charger and a battery are attached to opposite
		ends of a dimerised lattice, with the two coupling
		configurations distinguished in the original proposal,
		reproduced from \cite{lu2025}.}
\end{figure*}

Several proposals illustrate how these mechanisms can be
implemented. Ahmadi et al. used a shared dissipative
reservoir to generate nonreciprocal energy transfer
\cite{ahmadi2024}. A charger and a battery are coupled
coherently, and both interact with the same reservoir.
The coherent and dissipative pathways interfere, with
their relative phase determined by the coupling parameters
and the reservoir couplings. At the appropriate balance
between these contributions, the transfer becomes
direction-dependent, and the stored energy can exceed that
of the reciprocal configuration by a factor of four under
the conditions considered in the proposal. The arrangement
is shown in \figrefshort{fig:ahmadi}. Yang et al. used a
parity-time-symmetric arrangement of two resonators to
obtain directional wireless energy transfer near an
exceptional point, as illustrated in
\figrefshort{fig:pt} \cite{yang2025a}. Lu et al. adopted
a different strategy, using a topological edge mode to
protect the charging channel against a specified class of
disorder; in this case, the protection is provided by the
band structure rather than by a finely adjusted
interference phase \cite{lu2025}. The corresponding
configuration is shown in
\figrefshort{fig:topological}.

A related proposal uses a thermal reservoir as a resource
for nonreciprocal charging
\cite{khan2026}. The model is based on the two-mode
configuration of \cite{ahmadi2024}, with the vacuum
reservoir replaced by one with a finite thermal occupation
$n_{\mathrm{th}}$. The collective jump operator
$L_z=u_a a+u_b b$ acts on both modes, and the
nonreciprocity condition $J=-i\mu\Gamma/2$ remains
unchanged. Thus, within the model, directional transfer
persists at nonzero reservoir occupation.

The battery energy contains both coherent and
temperature-dependent contributions. For symmetric rates,
the steady-state energy is
\[
E_b=
\frac{16\omega\Gamma^2 A^2}{\gamma^4}
+\frac{\omega n_{\mathrm{th}}\Gamma
	(\Gamma^2+\kappa^2)}{\gamma^3},
\qquad
\gamma=\Gamma+\kappa.
\]
The thermal contribution increases linearly with
$n_{\mathrm{th}}$. For the parameters
$\Gamma=0.04\omega$, $\kappa=0.003\omega$, and
$A=0.1\omega$, the coherent contribution is
$74.9\,\hbar\omega$, while each unit increase in
$n_{\mathrm{th}}$ adds approximately
$0.81\,\hbar\omega$.

\begin{figure}
	\centering
	\includegraphics[width=0.9\columnwidth]{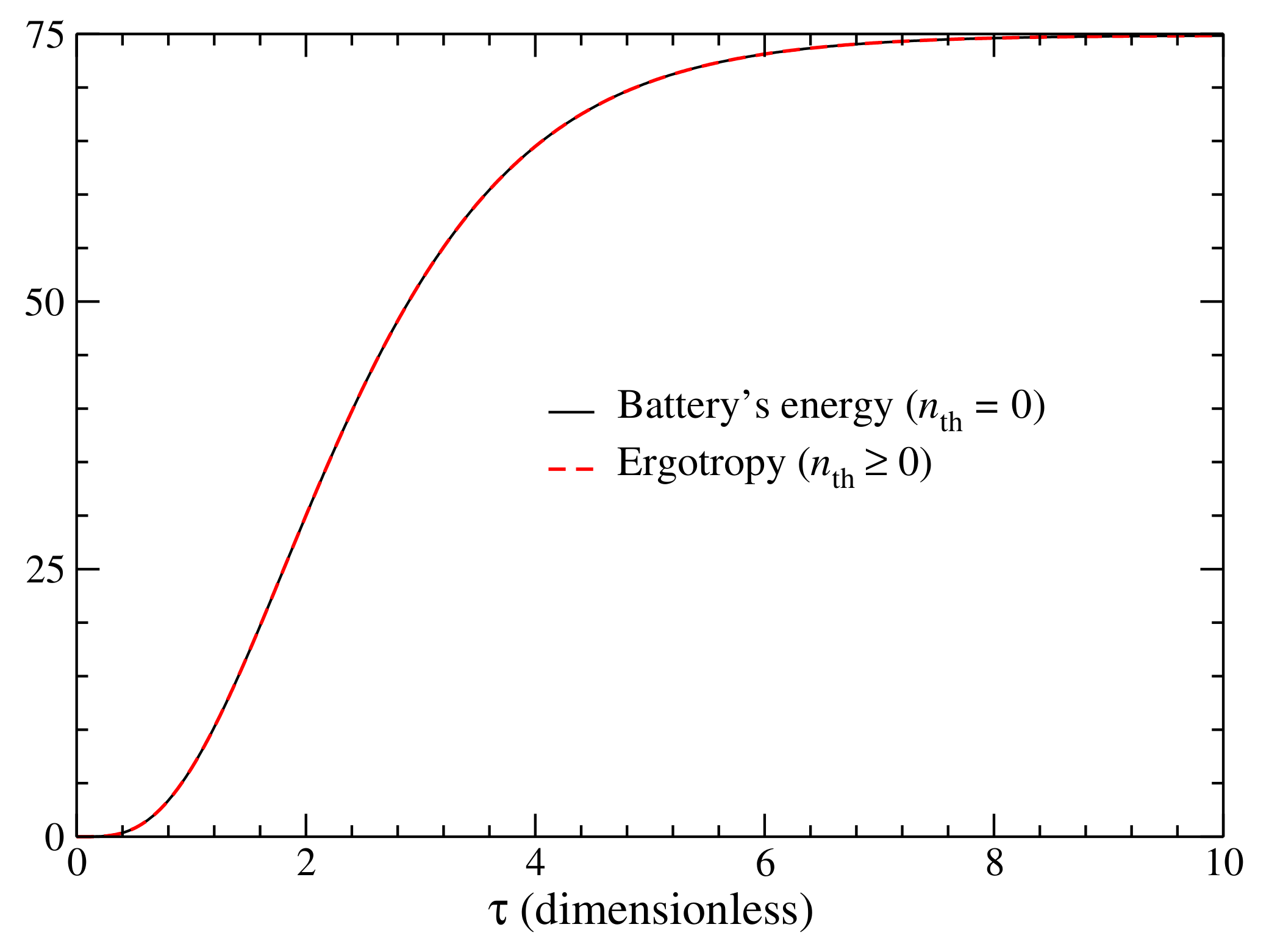}
	\caption{\label{fig:thermal} Stored energy and ergotropy
		in a thermal reservoir. The black curve shows the
		battery energy for vacuum-reservoir engineering, while
		the red dashed curve shows the ergotropy at finite
		thermal occupation. The two coincide throughout the
		charging dynamics in the parameter regime considered.
		Energies are in units of $\hbar\omega$ and time is
		expressed as $\tau=Jt$. Reproduced from
		\cite{khan2026}.}
\end{figure}

An increase in the battery energy does not necessarily
imply an increase in its extractable work. In this model,
the thermal reservoir increases the occupation
$\langle b^\dagger b\rangle$, whereas the coherent
correlator $\langle b^2\rangle$
factorises as
$\langle b^2\rangle=\langle b\rangle^2$ and remains
independent of the thermal occupation. The passive-energy
determinant of \sref{sec:framework} is
$D=[1+2(\langle b^\dagger b\rangle-|\langle b\rangle|^2)]^2
-4|\langle b^2\rangle-\langle b\rangle^2|^2$; the second
term vanishes by the factorisation just stated, so that $D$
reduces to $[1+2\,\Delta n]^2$ with
$\Delta n=\langle b^\dagger b\rangle-|\langle b\rangle|^2$
the thermal excess occupation, equal to the thermal energy
fraction $\chi_b^{\rm nr}/\omega$ in the steady state. The
passive energy $\omega(\sqrt D-1)/2$ then equals
$\omega\,\Delta n$, which cancels the thermal excess in the
total energy and leaves the ergotropy at its
vacuum-reservoir value, as shown in
\figrefshort{fig:thermal}.

The comparison with a reciprocal configuration is also
parameter dependent. In the absence of the thermal
reservoir, the reciprocal and nonreciprocal steady states
coincide at $\Gamma=\kappa$, and the reciprocal design
can perform better in the overdamped regime. With a
finite-temperature reservoir, the ratio of the two
energies increases with $n_{\mathrm{th}}$ and can cross
unity at a critical occupation. The nonreciprocal
advantage is therefore thermally activated only in the
parameter regime where this crossing occurs. At
$\Gamma=\kappa$, the crossing lies above
$n_{\mathrm{th}}=1$.

These conclusions rely on a resonant, Markovian,
single-mode description and on the exact nonreciprocity
condition. A finite-bandwidth or detuned reservoir
requires a separate treatment. The authors also point
out that the closed-form expression for the symmetric-rate
case is singular in earlier treatments of this model,
and regularise it by introducing an infinitesimal
imbalance between the two rates. The resulting thermal
enhancement should therefore be interpreted within the
assumptions and limiting procedure of the model.

\subsection{Exact one-way and lossless designs}

Recent proposals have gone beyond optimising directional
transfer or reducing dissipation, and have identified
parameter conditions under which one transfer channel
or a dominant loss channel is cancelled exactly within
the underlying model. The mechanisms differ substantially:
they rely, respectively, on linewidth matching in a
flux-threaded ring, interference in a giant-atom geometry,
and squeezing-assisted reservoir coupling. These results
provide analytical design conditions for directional or
lossless operation, although their exactness is subject to
the approximations and parameter constraints of each
model.

\begin{figure}
	\centering
	\includegraphics[width=0.5\columnwidth]{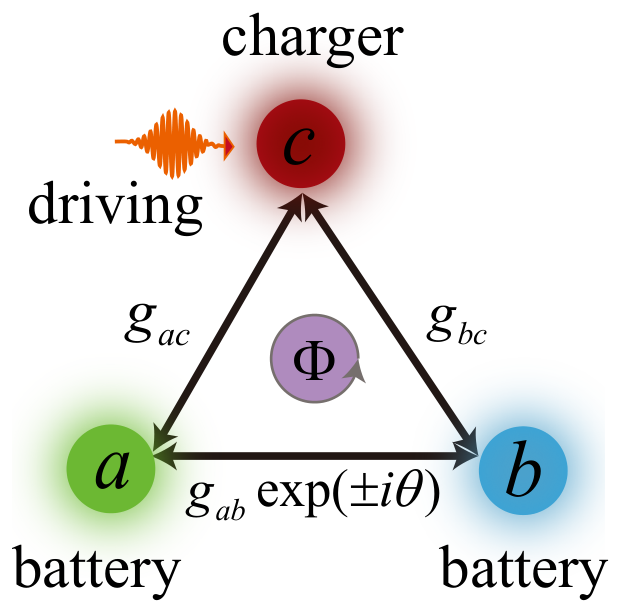}
	\caption{\label{fig:diode} A three-mode quantum battery
		diode. A driven charger and two battery cells form a
		ring threaded by a flux, reproduced from
		\cite{wang2026diode}.}
\end{figure}

Wang et al. proposed, in a preprint that has not yet
undergone peer review, a flux-threaded three-mode ring
comprising a driven charger $c$ and two battery cells
$a$ and $b$ \cite{wang2026diode}. The configuration is
shown in \figrefshort{fig:diode}. The phase $\theta$
controls the circulation around the loop. At
$\theta=m\pi$, the spectrum is degenerate and the
time-reversal symmetry is restored. Away from these
values, the two circulation directions become
inequivalent, and reversing the flux interchanges the
transmission coefficients $T_{c\to b}$ and
$T_{b\to c}$. At quarter flux, the first-moment
dynamics is confined to a real invariant manifold,
because a suitable transformation renders the drift
matrix real. This structure provides the basis for
suppressing transient energy backflow over a finite
range of damping rates. The suppression is not
unconditional: for a uniform ring with
$\kappa=0.1g$, the current into the storage cell
can still reach a minimum of
$-0.569\,g\omega$. Concentrating the dissipation in
one battery cell, with $\kappa_a=2g$, reduces the
minimum backflow to $-0.087\,g\omega$. The damping
threshold for eliminating transient backflow is
also lowered, from approximately $0.35g$ in the
uniform configuration to $0.14g$ for the assisted
cell.

A stronger result follows from requiring the charger
to remain dark under reverse driving. Imposing
$\langle c\rangle=0$ in the steady-state equations
gives the matching condition
\[
\kappa_a=\frac{2g_{ac}g_{ab}}{g_{bc}},
\]
together with the flux condition
$\theta=-\pi/2$. Eliminating the lossy battery cell
then produces an effective two-mode coupling with
amplitudes $g_{bc}\pm\Gamma$, where
$\Gamma=2g_{ac}g_{ab}/\kappa_a$. At the matching
point, the reverse coupling is cancelled while the
forward coupling is doubled. The resulting directionality
is therefore an exact steady-state property of the
model, rather than merely a large transmission
asymmetry. Deviations from the matching condition
restore the reverse channel. For a fractional mismatch
$\epsilon$ in one matching parameter, the
forward-to-reverse energy ratio scales as
$(2/\epsilon\pm1)^2$, corresponding to approximately
46, 32, and 26 dB of isolation for mismatches of
1\%, 5\%, and 10\%, respectively. A flux error
$\delta$ gives an isolation ratio proportional to
$\cot^2(\delta/2)$. For $\kappa=0.1g$, the
steady-state gain relative to a reciprocal ring
reaches approximately 196, while the transient
maximum reaches approximately 292 at $gt=6.27$.
The transient maximum and the steady-state gain
should be distinguished, since they characterise
different stages of the charging dynamics. Thermal
noise limits the isolation of total energy, with
the ratio scaling inversely with $n_{\mathrm{th}}$,
whereas dephasing shifts the matching condition.
The latter can be compensated by retuning the
linewidth of the assisted battery cell.

\begin{figure}
	\centering
	\includegraphics[width=\columnwidth]{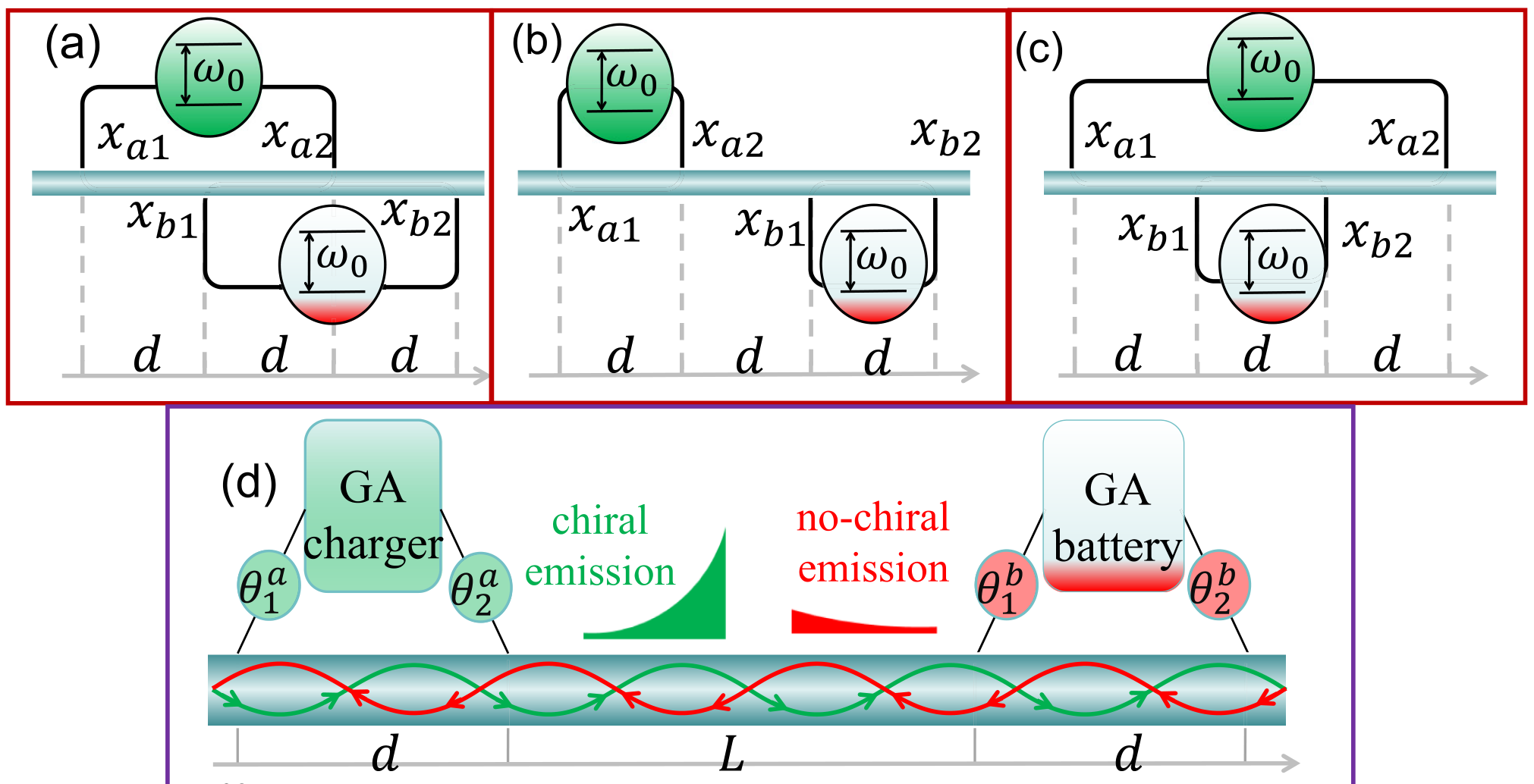}
	\caption{\label{fig:giant} Giant-atom configurations and remote
		charging protocol. (a) Braided, (b) separated, and (c) nested
		configurations of two two-level giant atoms coupled to a common
		waveguide at two spatial points each. (d) Remote chiral charging
		protocol, in which the phases $\theta_{1,2}^{a}$ and
		$\theta_{1,2}^{b}$ are controlled by an external magnetic flux.
		Reproduced from \cite{yan2026giant}.}
\end{figure}

Yan et al. proposed a different route to lossless
energy transfer in a specific waveguide model, within the
Wigner--Weisskopf approximation, using giant atoms
coupled to a common waveguide at multiple spatial points
\cite{yan2026giant}. The charger and battery are each
coupled to the waveguide at two points, with the
inner coupling points of one atom lying between the
outer points of the other, as illustrated in
\figrefshort{fig:giant}. For a phase
$\theta=k_0d$ accumulated over the separation $d$,
the individual decay rate is
$2\gamma(1+\cos 2\theta)$, while the collective
decay rate is
$\gamma(3\cos\theta+\cos3\theta)$. Both vanish at
$\theta=\pi/2$, corresponding to
$d=\lambda_0/4$, whereas the coherent exchange
coupling
$\gamma(3\sin\theta+\sin3\theta)/2$
remains finite. Destructive interference therefore
suppresses emission into the waveguide while
preserving the coherent interaction between the
two atoms. Within the Wigner--Weisskopf
description, the resulting dynamics reproduce
closed-system energy transfer. The maximum average
power is $0.072\,\omega_0$, compared with
$0.0407\,\omega_0$ at $\theta=n\pi$, while the
maximum energy fluctuation is
$0.5\,\omega_0$, compared with
$0.4329\,\omega_0$. The maximum ergotropy is
$0.250\,\omega_0$ for the separated configuration
and $0.329\,\omega_0$ for the nested configuration;
neither reaches the ideal lossless operating point.
A remote-transfer variant uses flux-controlled
phases between the coupling points of each atom.
When the phase offset satisfies
$\theta-\theta_{a,b}=(2N+1)\pi$, one propagation
direction is decoupled. Together with a suitably
engineered dissipation profile, this condition can
confine the dynamics to a dark state and produce
unidirectional transfer. The direction is reversed
by changing the flux. The exact cancellation holds
within the Wigner--Weisskopf master-equation
description and should not be taken as a
model-independent statement about arbitrary
waveguide environments.

\begin{figure}
	\centering
	\includegraphics[width=0.8\columnwidth]{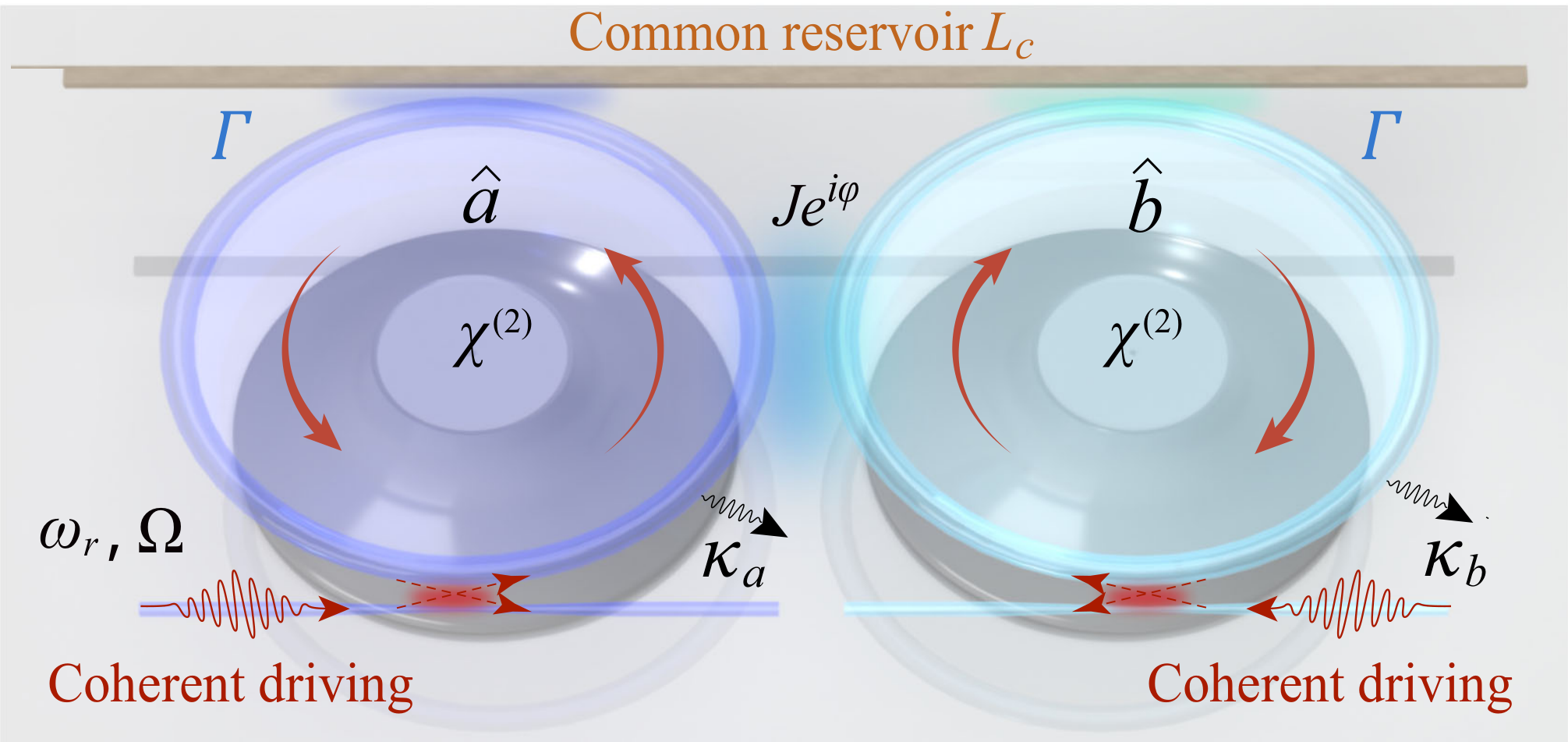}
	\caption{\label{fig:squeeze} Squeezing-assisted
		enhancement of reservoir-mediated nonreciprocity.
		Two coherently coupled cavity modes interact with
		a common reservoir, while intracavity
		$\chi^{(2)}$ elements generate mode squeezing.
		Reproduced from \cite{liu2026squeeze}.}
\end{figure}

Liu et al. examined whether squeezing can enhance
the reservoir-mediated nonreciprocity of
\cite{ahmadi2024} \cite{liu2026squeeze}. Their
configuration, shown in \figrefshort{fig:squeeze},
consists of two cavity modes with equal frequencies,
coupled coherently with strength $J$ and phase
$\phi$, and dissipatively coupled to a common
reservoir at rate $\Gamma$. Each cavity is also
driven coherently and has an individual loss rate
$\kappa_{a,b}$. A $\chi^{(2)}$ element inside each
cavity generates squeezing with amplitude
$r_{a,b}$ and phase $\theta_{a,b}$. The
nonreciprocal operating point is
$\phi=\pm\pi/2$ and $J=\Gamma/2$, for which
the effective one-way coupling has magnitude
$2J$. In the presence of squeezing, the effective
coupling becomes
\[
\mp 2iJ\left(
\cosh r_a\cosh r_b
-e^{i\Delta\theta}\sinh r_a\sinh r_b
\right),
\]
where $\Delta\theta=\theta_a-\theta_b$.
Its magnitude, normalised by $2J$, defines
the enhancement factor $G$.

The two squeezing pathways interfere. For
identical squeezing, their contributions cancel
in the enhancement factor, since
$\cosh^2r-\sinh^2r=1$, and the effective
coupling remains $2J$. Breaking the symmetry
between the squeezing parameters or phases can
increase the coupling. In particular, for
$r_a+r_b=2r$ and $\Delta\theta=\pi$, the
effective coupling reaches $2J\cosh 2r$.
At this phase difference, the maximum is
independent of the squeezing imbalance
$\Delta r$. If only one cavity is squeezed,
the same enhancement requires a squeezing
amplitude $2r$ in that cavity, making the
relative squeezing phase an important control
resource. Squeezing the common reservoir alone
does not produce the same enhancement, because
it modifies the noise correlations without
changing the linear response responsible for
the directional coupling.

The consequences for battery performance are
quantified by comparing configurations in which
both cavities and the reservoir are squeezed,
only the battery cavity is squeezed, or only
the charger cavity is squeezed. The corresponding
steady-state energies satisfy
\[
E_a^{\mathrm{ss}}+E_b^{\mathrm{ss}}
-E^{\mathrm{ss}}=E_c^{\mathrm{ss}}.
\]
The squeezing-dependent contribution grows as
$\sinh^2r$ above the reciprocal value
$64J^2\epsilon^2/(2J+\kappa)^4$. The ergotropy
and average charging power can increase rapidly
with the squeezing amplitude. The optimal
coupling $J$ depends on the target quantity,
and a threshold squeezing strength
$r_{\mathrm{th}}$ separates a regime dominated
by coherent contributions from one in which
correlations become increasingly important.
At sufficiently large $J$, the stored energy
is supplied predominantly through the modified
dissipative channel. The same coupling
configuration can act as an isolator, with
vanishing backward transmission and a forward
response proportional to
\[
\cosh 2r_a\cosh 2r_b
-\cos\Delta\theta\,\sinh 2r_a\sinh 2r_b.
\]
These enhancement laws rely on an ideal
broadband Markovian reservoir and do not
include saturation of the squeezing process.
A lithium-niobate microring was proposed as
a possible implementation, with
$\omega/2\pi=2.4\,\mathrm{THz}$,
$\kappa/2\pi=8\,\mathrm{MHz}$, and
$Q\approx3\times10^5$.

These proposals illustrate three distinct routes to
exact directional or lossless operation: linewidth
matching in a flux-threaded ring, destructive
interference in a giant-atom waveguide geometry,
and squeezing-assisted modification of a shared
reservoir. In each case, exact cancellation is
obtained only under a specific set of phase,
geometry, or coupling conditions. Its robustness
must therefore be assessed separately from the
ideal cancellation itself. The ring diode is
sensitive to flux and linewidth mismatch; the
giant-atom scheme requires control of the
interference phase set by the coupling-point
separation; and the squeezing-assisted design
requires stable relative squeezing phases and
an external pump. The energy required to
generate and maintain these control resources
is not automatically included in the reported
battery performance.

\subsection{Representative proposals and constraints}

The preceding architectures have been explored in a variety
of physical settings. Four representative proposals illustrate
how different charging and protection mechanisms address
distinct limitations, while also showing why improvements
within an idealised model do not necessarily translate into
an overall advantage at the device level.

\begin{figure}
	\centering
	\includegraphics[width=0.9\columnwidth]{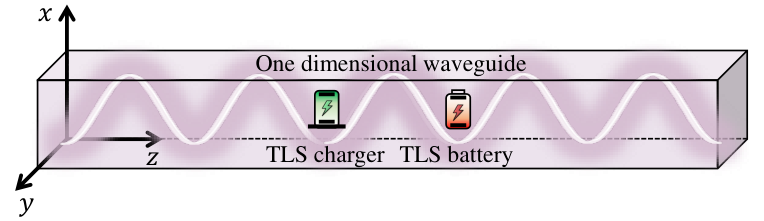}
	\caption{\label{fig:waveguide} Remote charging mediated
		by a structured electromagnetic environment. Two atoms
		exchange energy through the vacuum field of a
		rectangular metallic waveguide, reproduced from
		\cite{song2024a}.}
\end{figure}

Song et al. proposed a wireless remote-charging scheme
designed to reduce the effects of environmental decoherence
\cite{song2024a}. Two noninteracting two-level systems,
serving as the charger and battery, are placed inside a
rectangular metallic waveguide and separated by a distance
well beyond the range of direct dipole--dipole interactions.
The vacuum field of the waveguide acts as a structured
reservoir that mediates their interaction. Its non-Markovian
memory sustains energy exchange between the two systems
without requiring a direct coherent link or independent
addressing, as illustrated in \figrefshort{fig:waveguide}.
The proposal therefore turns the electromagnetic
environment from a source of decoherence into a
communication channel. Its potential implementation
benefits from waveguide-QED platforms, although the
performance depends on the reservoir spectrum and on
maintaining the conditions required for the mediated
interaction.

Dou et al. investigated how interatomic interactions
modify collective charging in an externally driven Dicke
battery \cite{dou2022}. The maximum stored energy depends
on the interaction strength, with a critical value
separating different dynamical regimes. For an ensemble
of $N$ two-level systems, the maximum charging power
scales as $P_{\max}\propto N^\alpha$. The reported
exponent is approximately $\alpha=1.88$ in the
ultrastrong-coupling regime, whereas it approaches
$\alpha=1.5$ in the deep-strong-coupling regime,
recovering the scaling of the corresponding Dicke
battery. This result illustrates that additional
many-body interactions can modify the charging
scaling, but that the resulting enhancement depends
on the coupling regime and on the comparison
protocol.

A different limitation is addressed by Song et al.,
who studied self-discharge in a nitrogen-vacancy centre
in diamond \cite{song2025}. In their proposal, the
coherent contribution to the ergotropy decays more
slowly than its incoherent counterpart under
environmental decoherence. Hyperfine coupling
between the electron spin and the native
$^{14}\mathrm{N}$ nuclear spin increases the
fraction of ergotropy associated with coherence.
This can reduce the loss of extractable work and
improve the storage performance. The use of a
native nuclear spin provides an experimentally
accessible control resource, although the
resulting improvement remains dependent on the
decoherence channels and on the dynamics of
the coupled spin system.

Finally, Lu et al. proposed a topological charging
chain in which a symmetry-protected edge mode
provides the energy-transfer channel
\cite{lu2025}. As shown in
\figrefshort{fig:topological}, the charger and
battery are attached to opposite ends of a
one-dimensional dimerised lattice. The band
structure supports an edge mode that enables
energy transfer while reducing sensitivity to
disorder that preserves the protecting symmetry
or spectral gap. Unlike interference-based
directionality, the protection does not rely
on tuning a relative phase between two
transfer pathways. It is nevertheless
restricted to the perturbations compatible
with the underlying topological protection
and does not imply immunity to general
dissipative processes.

Taken together, these examples address different
bottlenecks: environmental decoherence during
remote transfer, interaction-dependent collective
charging, self-discharge during storage, and
disorder in the charging channel. None removes
the need for a complete resource assessment.
Structured reservoirs must be prepared and
maintained; enhanced many-body charging depends
on the interaction resources and comparison
baseline; coherence-based protection remains
sensitive to the relevant noise channels; and
topological robustness applies only to a
specified class of perturbations. These
limitations motivate a closer examination
of what current experiments actually measure
and which aspects of quantum-battery operation
have been demonstrated.

\section{Experimental verification}\label{sec:experiment}

Experiments on quantum batteries do not measure performance figures of
merit directly. They prepare an initial state, apply a charging protocol
for a finite duration, and measure observables from which quantities
such as stored energy, ergotropy, or charging power are inferred within
a specified model. The strength of an experimental claim therefore
depends on both the observable and the assumptions required to connect
it to the quantity of interest. Population measurements, for example,
determine the mean energy with respect to the battery Hamiltonian,
$E(\tau)=\tr[\rho(\tau)H_B]-\tr[\rho(0)H_B]$, but do not by themselves
determine ergotropy. The latter depends on the eigenvalue spectrum of
the battery state and generally requires state tomography or an
equivalent measurement protocol. Evaluating charging power further
requires time-resolved measurements. More fundamentally, energy
transfer to a battery does not necessarily imply that the final state
contains an equal amount of extractable work.

\begin{figure*}
	\centering
	\includegraphics[width=0.7\textwidth]{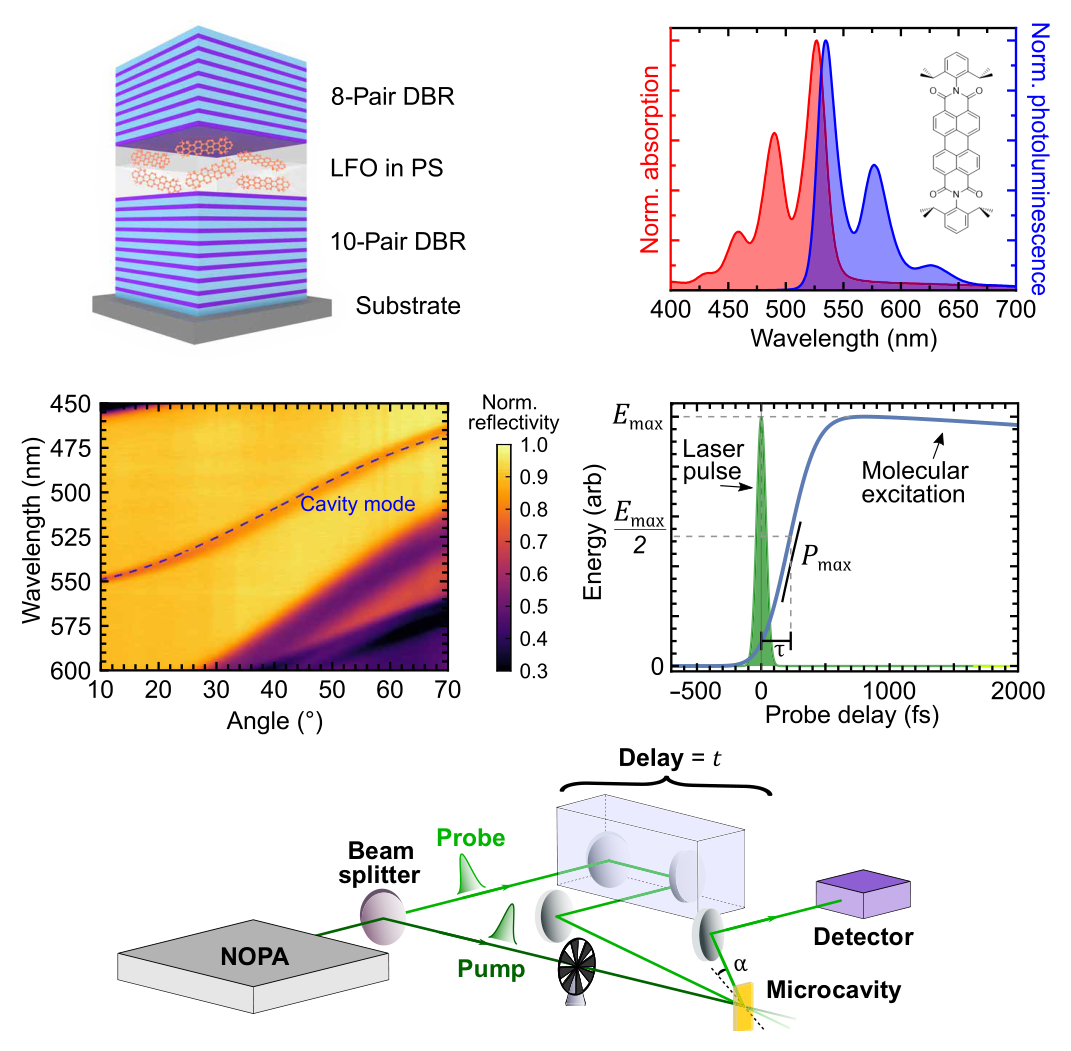}
	\caption{\label{fig:organic} An organic microcavity operating by
		superabsorption. The panels show the mirror stack and molecular
		layer, absorption and photoluminescence spectra, angle-resolved
		reflectivity locating the cavity mode, pump-probe measurements
		of the charging dynamics, and the experimental geometry.
		Reproduced from \cite{quach2022}.}
\end{figure*}

\begin{figure*}
	\centering
	\includegraphics[width=0.7\textwidth]{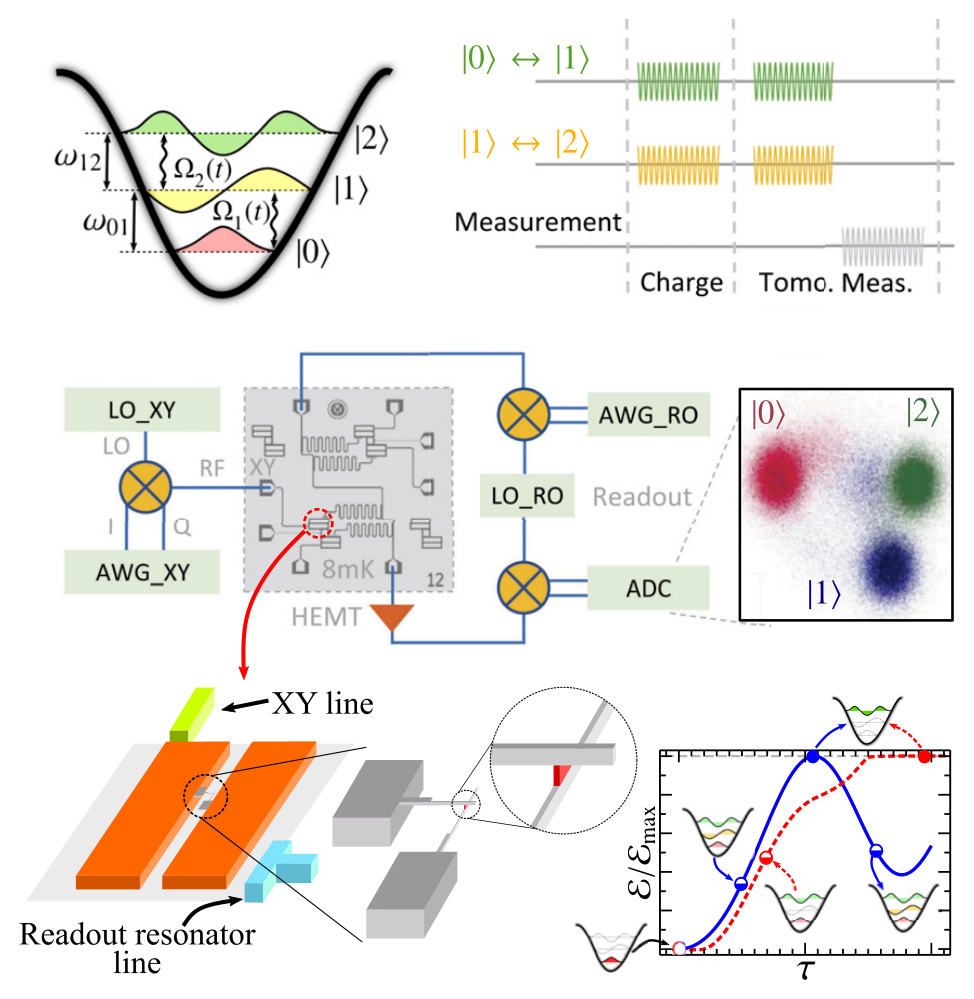}
	\caption{\label{fig:transmon} Stimulated-Raman charging of a
		three-level transmon. The panels show the level scheme and
		drive frequencies, sequential pulse sequence and tomographic
		readout, device and control lines, and measured energy as a
		function of delay. Reproduced from \cite{hu2022}.}
\end{figure*}

Two experiments illustrate how these distinctions arise in optical
and superconducting platforms. Quach et al. constructed an organic
microcavity consisting of a layer of Lumogen-F dye between two mirrors
and observed superabsorption, whereby the absorption rate increases
with the number of coupled emitters \cite{quach2022}. The cavity
structure, spectroscopic data, and measured absorption dynamics are
shown in \figrefshort{fig:organic}. Hu et al. used the three lowest
levels of a transmon to implement a stimulated-Raman charging protocol
and compared sequential and simultaneous pulse sequences
\cite{hu2022}. The level scheme, pulse sequences, and measured
populations are presented in \figrefshort{fig:transmon}. These
experiments probe different aspects of charging: the former measures
collective absorption, whereas the latter provides information about
the state of a superconducting battery. Neither, however, demonstrates
a complete cycle in which work is delivered to an external load.

Organic microcavities provide prominent room-temperature examples
of collective charging. Several experiments have investigated their
charging dynamics through optical absorption and emission
measurements \cite{quach2022,quach2020,tibben2025,ueki2022}.
The observed enhancement in absorption is associated with collective
light--matter interactions and can be characterised through its
dependence on the number of emitters. However, the directly measured
quantities are optical observables rather than the battery's
extractable work. Inferring the stored exciton energy or ergotropy
requires a model of the molecular ensemble, including the relevant
radiative and nonradiative channels. The treatment of these channels
can affect the inferred charging dynamics and scaling behaviour
\cite{li2025a,elghaayda2026}. Although optical energy can be recovered
through emission, this process should be distinguished from a
demonstration of controlled work extraction against a specified load.

Superconducting circuits provide a complementary setting, in which
individual quantum states can be prepared and manipulated with high
precision. Transmon and qutrit implementations have realised
three-level charging protocols, frequency-modulated stimulated-Raman
transfer, and comparisons between sequential and simultaneous pulses
\cite{hu2022,zheng2022,gemme2024a,hu2026}. Related experiments have
also reconstructed coherent ergotropy through state tomography
\cite{li2025d,li2025e}. Such measurements provide more direct access
to the quantity defined in \eqref{eq:erg} than population-based
energy estimates, since the density matrix contains the information
needed to determine the state's spectrum and its relation to the
battery Hamiltonian. Cyclic operation and repeated charge--discharge
processes have also been investigated in related solid-state devices
\cite{razzoli2025,massa2025}.

Digital simulations on cloud quantum processors have extended the
range of protocols that can be explored experimentally. Examples
include optimised charging waveforms and catalyst-assisted charging
\cite{gemme2022,qu2023}, daemonic work extraction \cite{elyasi2025},
and variational algorithms for estimating ergotropy or optimising
work extraction \cite{hoang2024,medina2024}. These
implementations test the dynamics of prescribed models using
gate-based quantum processors, rather than operating as independent
physical energy-storage devices. Their conclusions are therefore
conditioned on finite circuit depth, gate errors, and the noise
models used in the analysis. Ergotropy is inferred from the
reconstructed density matrix; it is not measured through the delivery
of work to a physical load.

The control available in superconducting circuits also makes them
promising platforms for a more complete energy accounting. Pulse
amplitudes, phases, and line attenuations can be calibrated, providing
a route to estimating the energy supplied by external drives
\cite{hu2022,zheng2022,li2025d}. In practice, however, this energy
is rarely included in reported efficiency estimates. Moreover,
although tomography provides access to ergotropy, its resource
requirements increase rapidly with system size. It reconstructs
the battery state, but does not by itself establish that the
corresponding work can be extracted and delivered to an external
system.

\begin{figure}
	\centering
	\includegraphics[width=0.9\columnwidth]{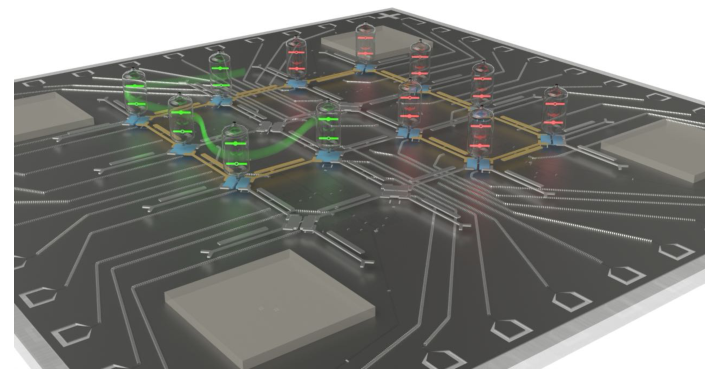}
	\caption{\label{fig:solidstate} A superconducting many-body
		battery implemented on a 16-qubit lattice with twelve active
		cells. Reproduced from \cite{hu2026}.}
\end{figure}

A recent superconducting implementation by Hu et al. used a
16-qubit lattice with twelve active cells to investigate collective
charging \cite{hu2026}. The charging power was compared with that
of a classical, uncorrelated baseline in which each
cell is driven by an independent resonant local field; the two
drives are matched by their Hamiltonian norms so that the quantum
protocol does not draw on a larger drive potential (the condition
$\eta\ge0$). This matching of input resources is important
for interpreting the reported advantage, although the drive energy
was not included in the reported ergotropy. The experiment reported
a charging advantage without relying on long-range or many-body
interactions. State tomography yielded nonzero coherent and
incoherent contributions to ergotropy, together with entanglement
among the cells. The measured quantities therefore go beyond a
population-based energy proxy and provide access to the ergotropy
defined in \eqref{eq:erg}. The device is shown in
\figrefshort{fig:solidstate}.

Nuclear magnetic resonance (NMR) and other spin-based platforms
employ ensemble-based readout. Star-topology molecules have been
used to charge spin batteries and investigate the role of quantum
discord at room temperature \cite{joshi2022,cruz2022}. The measured
signals are typically ensemble-averaged magnetisation or
populations, rather than single-shot work statistics. Consequently,
the fluctuation bounds discussed in \sref{sec:metrics} cannot be
tested directly from these measurements. The small thermal
polarisation also sets the absolute energy scale. For protons at
300 K in a 9.4 T magnetic field, the ratio of Zeeman splitting
to thermal energy is
$\hbar\omega/k_BT\simeq6.4\times10^{-5}$, corresponding to a
polarisation of approximately $p\simeq3.2\times10^{-5}$ per spin.
Complete inversion of this polarisation yields an ergotropy of
$p\hbar\omega$, where $p$ denotes the thermal
population difference (the purity factor), equal to
$p\simeq\hbar\omega/(2k_BT)$. A fully charged pure state
$\lvert 1\rangle$ instead holds $\hbar\omega$ above the ground
state. Thus, a relative efficiency
close to unity can coexist with an absolute work output far below
the pure-state benchmark. The difference is not a contradiction:
the two values refer to different initial states and resource
references. In particular, the ratio between the two ergotropies
is $p\simeq3.2\times10^{-5}$. The five-entry ledger in
\sref{sec:metrics} makes explicit the initial-state and
measurement conventions underlying such comparisons. Silicon
spin qubits extend related readout and calibration techniques to
solid-state devices, although the reported characterisation of
on-chip control-pulse distortions does not itself constitute a
measurement of a battery observable \cite{ni2025}.

\begin{figure}
	\centering
	\includegraphics[width=0.9\columnwidth]{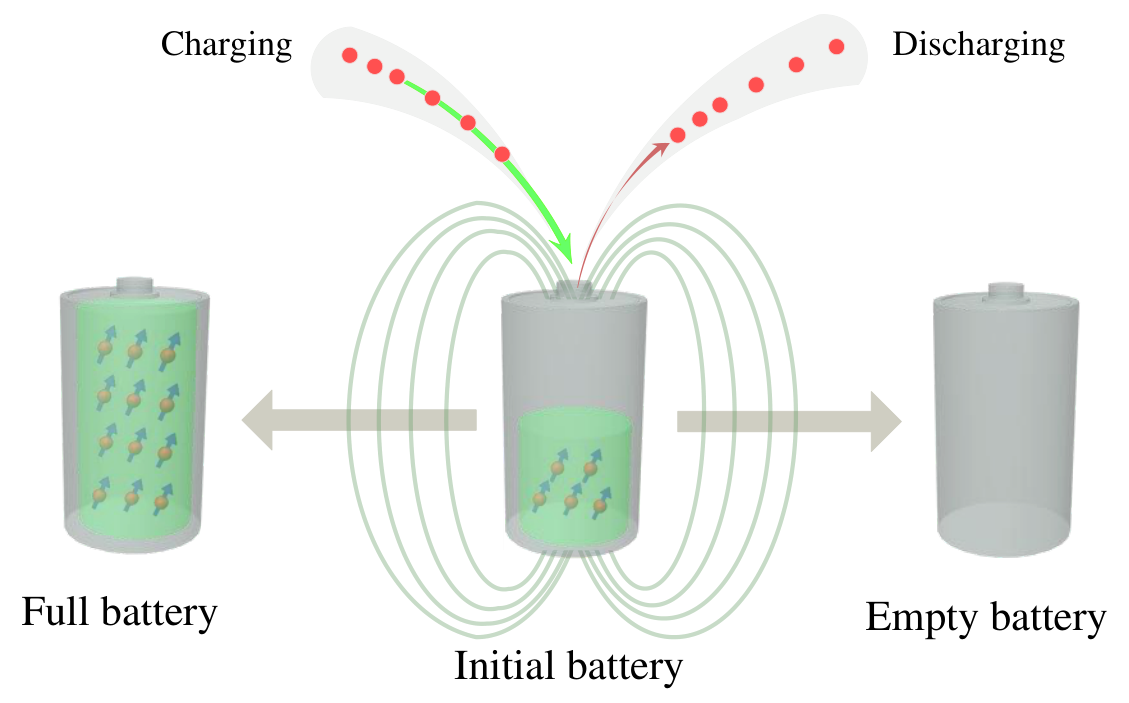}
	\caption{\label{fig:photonic} Photonic simulation of a cyclic
		charging and discharging protocol. Reproduced from
		\cite{yang2024c}.}
\end{figure}

Photonic and linear-optical platforms have primarily been used to
simulate battery dynamics and test work-related protocols, rather
than to store energy for subsequent use. A photonic simulation of
a cyclic unitary has tested capacity-related relations and simulated
charging under a Heisenberg Hamiltonian
\cite{yang2024c,maillettedebuywenniger2023}. The charging and
discharging steps are illustrated in \figrefshort{fig:photonic}.
Indefinite causal order has also been implemented using a photonic
quantum switch, with a reported charging advantage in a regime of
weak battery--ancilla coupling \cite{zhu2023,lai2024}. In addition,
theoretical work has examined precision and work fluctuations in
Gaussian charging \cite{friis2018} and squeezing-assisted charging
in open systems \cite{centrone2023}. These analyses derive predicted
work distributions, means, or variances; they do not report
experimental measurements of work-extraction statistics, and the
optical operations they consider do not by themselves constitute an
experimental implementation. Since photons leave the apparatus after
the protocol, photonic schemes of this type also do not address the
storage and retention of energy in a persistent battery.

Despite this progress, several gaps remain between experimental
demonstrations and the quantities commonly optimised in theory.
Experiments often measure populations, absorption rates, or photon
counts, whereas theoretical studies frequently report ergotropy,
average charging power, or collective-to-parallel advantage
ratios. Connecting the two requires a model that accounts for
unobserved degrees of freedom, dissipation, and measurement
imperfections. The distinction is particularly important when
the inferred quantity depends on state coherence or on the
eigenvalue spectrum of the density matrix. In addition, a protocol
requiring many coherent gates may take longer to implement than
the relaxation timescale it is intended to overcome
\cite{campaioli2024}. For room-temperature platforms, the level
splitting must also be sufficiently large relative to thermal
energy for the charged state to be distinguished from thermal
background fluctuations \cite{quach2023}. These considerations
become more consequential in repeated operation, where ageing,
reset costs, state-preparation fidelity, and accumulated control
errors can affect the net performance. Only a limited number of
experiments have investigated repeated charge--discharge
operation, and a complete charge--store--discharge--reset cycle
remains to be established across platforms
\cite{razzoli2025,massa2025,pirmoradian2019}.

Reproducibility requires reporting not only the measured signal
but also the procedures used to infer the claimed performance.
For example, a scaling exponent can depend on the system-size
range included in the fit, finite-size effects, and the numerical
truncation and convergence criteria used in the accompanying
simulation. State reconstruction introduces additional dependence
on measurement settings, calibration, and the estimator used.
For stochastic protocols or sampled parameter scans, the random
seed and sampling distribution may also affect the reported
results. Reporting these details is essential for distinguishing
differences in the underlying physical mechanisms from variations
introduced by data processing and measurement procedures.

The most significant experimental challenge is to move beyond
demonstrating energy transfer or reconstructing an extractable-work
bound, and to show that work can be delivered to a specified load.
Such a demonstration requires a controllable coupling between
the battery and an external work repository, together with
measurements of the delivered energy, conversion efficiency,
and storage time. This coupling is often left implicit in
theoretical battery models, even though it is essential for
establishing device-level functionality. Proposals to power
microwave quantum electronics using a local energy store make
this requirement explicit
\cite{kurman2026,wang2025}. In cavity and waveguide architectures,
for example, an output mode can serve as the work repository.
Specifying and characterising this mode is therefore both a
device-design consideration and a necessary part of experimental
verification.

\section{Connections to quantum information science}\label{sec:qis}

Quantum batteries are primarily studied as energy-storage devices,
but their operational description also connects them to quantum
information, computation, and metrology. These connections arise
mainly from shared concepts and mathematical structures, rather
than from demonstrated device-level applications. In particular,
quantum information theory provides tools for characterising
correlations, measurement-assisted work extraction, fluctuations,
and operational constraints. Conversely, quantum batteries offer
a physical setting in which information-theoretic quantities can
be related to energy storage and work extraction.

One prospective connection concerns the use of quantum batteries
to supply energy to quantum information hardware. On-chip energy
supply has been proposed as a way to reduce the heat load associated
with control lines in cryogenic processors, and is discussed in
\sref{sec:uses}. Assessing such an architecture requires more than
establishing that a battery can transfer energy to a qubit. The
energy delivered per channel must be compared with the noise and
heat load associated with the conventional control line that the
battery is intended to replace
\cite{metzler2023,quach2023,kurman2026,wang2025,wang2025a}.
This comparison must also account for the resources required to
prepare, maintain, and control the battery. No quantum-battery
experiment has yet established this device-level comparison.
State preparation and tomography demonstrate control over an
energy store, but do not by themselves show that it can power
quantum operations more efficiently than conventional supplies.

A more direct connection is provided by the role of information
in work extraction. Daemonic ergotropy quantifies the additional
work that can be extracted when a measurement on an ancillary
system reveals correlations with the battery. Its extension to
continuous monitoring relates the work gain to the information
obtained from the measurement record
\cite{Daemonic2017,morrone2023,kua2025}. The extractable work
therefore depends not only on the reduced state of the battery,
but also on the information available to the extracting agent.
Related ideas appear in studies of local passivity and local
ergotropy, which characterise how extractable work is distributed
among subsystems of a shared battery. These quantities have also
been used to investigate many-body localisation and other
properties of interacting systems
\cite{sen2021,formicola2025,arjmandi2023}. In addition,
entropic uncertainty relations provide bounds on extractable
work that can be inferred from partial measurements
\cite{song2024,ali2024}, while steering-based witnesses have
been proposed to characterise energy transfer
\cite{song2026,zhang2025a}. Together, these approaches show how
information about correlations and measurement outcomes can
constrain or enhance the work accessible from a quantum battery.

Work fluctuations provide another link between quantum batteries
and quantum metrology. For a finite quantum system, charging and
work extraction are generally characterised by probability
distributions rather than by a single deterministic value.
The fluctuations of these quantities can constrain the mean
charging power and the precision with which parameters governing
the charging process can be estimated
\cite{garciapintos2020,imai2023,friis2018}. The precise form
of the relevant fluctuation measure, however, remains under
discussion. In particular, bounds formulated in terms of
free-energy-operator fluctuations have been challenged
\cite{wang2021}. Collective operations can, under appropriate
conditions, reduce work fluctuations while increasing the
mean extracted work. This connects charging protocols to the
resource theory of coherence and to quantum metrology
\cite{perarnau-llobet2019,vitagliano2018,caravelli2021,hammam2022}.
Related fluctuation constraints also enter the charging-power
bounds discussed in \sref{sec:metrics}, so that some results
in quantum-battery theory can be interpreted as statements
about the precision and fluctuations of quantum processes.
Stronger speed limits for observables and bounds involving
the capacity of entanglement provide further connections
\cite{shrimali2024}. Nevertheless, whether a quantum battery
can improve the precision of a practical estimation task
beyond an appropriate classical benchmark remains an open
question. At present, the connection is established mainly
at the level of shared fluctuation relations and bounds.

Optical platforms offer a possible route to testing these
relations because photon counting can provide access to
work-related counting statistics
\cite{centrone2023,friis2018}. A central difficulty is
defining work consistently in an open optical setting, where
the field that drives the battery may also be part of the
system being measured. The measured photon statistics do
not automatically coincide with the work distribution of
the battery. A two-point measurement protocol, for example,
would require a clearly specified initial and final energy
measurement on the relevant system. If the driving field
is included, the joint field--battery system must be treated
consistently; if it is excluded, the energy exchanged with
the field must be accounted for through an appropriate
operational definition. Such measurements require control
over the input state and the system boundary that is not
yet available in most charging experiments.

Quantum batteries have also been proposed as probes of
spacetime thermality and quantum-field effects. Work
extraction from a moving battery has been considered as
a witness of the Unruh effect, while dissipative battery
dynamics have been studied in BTZ and black-hole analogue
spacetimes \cite{chen2025,tian2025,liu2025b}. In these
proposals, the battery acts as a detector: its ergotropy
or decay dynamics can encode information about the
effective temperature or scrambling properties of the
background. These studies extend the thermodynamic
framework of passivity and open-system dynamics to
settings involving curved spacetime or analogue
gravitational systems. They remain theoretical
correspondences, however, and their experimental
prospects depend on the development of the underlying
analogue-gravity platforms. They should therefore be
distinguished from experiments that directly demonstrate
quantum-battery operation.

Quantum memories and energy teleportation motivate a
further group of proposals. A switchable coherent battery
with substantial ergotropy can be viewed as an energy
store that preserves not only its energy but also the
coherence of its quantum state \cite{li2025}. Conversely,
a quantum memory can be regarded as a resource whose
performance depends on preserving coherence, rather than
merely maintaining population inversion
\cite{cruz2022,joshi2022}. Protocols based on indefinite
causal order, measurement-based auxiliary extraction, or
energy-invariant assistants have also been proposed to
transfer energy through local operations and classical
communication, making information and correlations
relevant to the transfer process
\cite{zhu2023,chaki2025,chaki2026}. The no-go result for
universal charging protocols imposes additional
information-theoretic constraints on this class of
schemes \cite{sathe2025}. These proposals highlight
the role of the allowed operation set: the energy
that can be transferred, and the coherence that can
be preserved, depend on which local operations,
measurements, and auxiliary resources are available.

A photonic quantum switch provides an experimental
illustration of this connection. The indefinite causal
order used in the charging protocol is implemented
through a coherent superposition of two optical path
orders \cite{zhu2023,lai2024}. The protocol therefore
uses not only an energy supply but also an
interferometrically stable optical configuration.
A device-level assessment would need to include the
resources required to prepare and maintain this
configuration, in addition to the energy transferred
to the battery. Without such an accounting, the
experiment demonstrates the operational role of
indefinite causal order in a charging protocol, but
does not by itself establish a net advantage in
energy storage.

Overall, quantum information science contributes
operational tools for specifying allowed operations,
quantifying correlations, and characterising
measurement-assisted work extraction and fluctuations.
Quantum batteries, in turn, provide a physical context
in which these abstract information-theoretic concepts
can be connected to energy storage and work. The
reverse direction remains much less developed.
No experiment has yet established that a quantum
battery can power a quantum gate, improve the precision
of a measurement beyond an appropriate classical
benchmark, or extend the operational lifetime of a
quantum memory. The current relationship is therefore
asymmetric: quantum information theory has enriched
the characterisation of quantum batteries more clearly
than quantum batteries have advanced quantum
information processing. This distinction is important
when assessing proposed applications, just as the
distinction between measured populations and inferred
ergotropy is essential when interpreting experiments
(see \sref{sec:experiment}).

\section{Potential applications}\label{sec:uses}

Quantum batteries are not intended to replace conventional
electrochemical energy-storage technologies. The devices discussed
in \sref{sec:experiment} store far less energy than lithium-ion
batteries, and the collective effects reviewed here primarily
enhance the rate of energy transfer rather than the total amount
of energy that can be stored. Their potential applications therefore
lie in settings where the quantum character of the energy source
or load is relevant to device operation, such as powering coherent
circuits, transferring energy between remote quantum nodes, or
enhancing collective optical absorption.

Several proposals share a common operating principle: the battery
is charged in advance and subsequently transfers energy to a
quantum load while maintaining the coherence required for its
operation. In this context, the relevant performance measures
extend beyond the amount of energy delivered to include the
transfer rate, fidelity, and preservation of phase relations.
These requirements distinguish a quantum energy source from a
conventional supply coupled to a quantum device through a
transducer, although the extent of this distinction depends on
the specific implementation. Among the applications discussed
below, collective absorption in a microcavity has been demonstrated
at the device level, whereas the proposed applications in quantum
processing and remote energy transfer remain at the theoretical
or numerical stage.

\subsection{Requirements for quantum loads}

A useful application of a quantum battery requires more than
the delivery of energy to a quantum system. The load must occupy
a quantum state whose subsequent evolution depends on the
transferred energy, and the charging process must preserve the
coherence relevant to the intended operation. A population
transfer alone is not sufficient to establish a quantum advantage,
since a classical drive can also change the populations of a
quantum system. The advantage must instead be identified through
a suitable device-level quantity, such as gate fidelity or the
fidelity of coherent energy transfer.

Scalability is another essential requirement. A collective
enhancement demonstrated for a small number of two-level systems
does not necessarily persist at the scale of a practical quantum
processor, which may involve tens to thousands of qubits. A further
constraint follows from the fluctuations of quantum work and
power. For a closed battery, their noise-to-signal ratios are
bounded from below by functions of the charging speed
\cite{mohan2026}. Consequently, stronger collective charging can
increase the power while also making the delivered energy less
reliable. Interactions of intermediate range may provide a
compromise between charging speed and output fluctuations,
consistent with these bounds. This constraint has no direct
classical counterpart in the same form, because the output energy
of a classical battery is not an operator.

\subsection{On-chip energy supply for quantum processors}

One proposed application is the power supply of a quantum
processor operated at millikelvin temperatures. Superconducting
processors are typically driven by microwave pulses delivered
through attenuated control lines. The number of these lines
contributes to the heat load at the mixing chamber and limits
the number of qubits that can be accommodated in a cryostat.
Kurman et al. proposed an alternative architecture in which a
bosonic battery shares a resonator with the qubits
\cite{kurman2026}. The battery is initially prepared in a Fock
state, and each qubit is tuned relative to the battery resonance.
The detuning selects between two operating regimes: near
resonance, where energy is exchanged directly, and the dispersive
regime, where virtual exchange mediates an effective interaction
that can implement multi-qubit entangling operations.

The proposed benefit is primarily architectural. Replacing
individual drive lines with a shared energy store could reduce
the heat load at the mixing chamber and, according to the
proposal, allow up to four times as many qubits to be accommodated
in a cryostat. The battery is not a net source of energy: it
must first be charged, and its energy is subsequently used and
recycled during gate operations. Its proposed role is instead
to provide a coherent energy resource to the processor. This
distinguishes the architecture from simply improving the
efficiency of a conventional microwave supply. However, the
preparation and maintenance of high-fidelity Fock states in
a lossy resonator remain significant experimental challenges,
and readout lines are still required in the proposed design.

\subsection{Collective quantum gates}

The same energy-storage architecture can support logical
operations in addition to supplying energy. In the near-resonant
regime, the gate time scales as $1/\sqrt{N}$, where $N$ is the
number of addressed qubits. The collective enhancement
therefore appears as a reduction in circuit depth, rather than
simply as an increase in the charging rate. In the dispersive
regime, virtual exchange enables multi-qubit parity-check
operations, which are important building blocks for quantum
error correction.

Numerical simulations indicate that a Fock-state battery can
achieve higher gate fidelities than a coherent-state battery
with the same mean energy. This provides a particularly direct
example of how the quantum state of an energy store can affect
a device-level performance measure. The improvement arises
from the collective dynamics and the properties of the
initial battery state, rather than from an increase in the
energy available for a fixed mean-energy budget. Whether
this advantage persists in the presence of realistic control
errors and dissipation remains to be established experimentally.
Moreover, the simulations assume that the required Fock state
has already been prepared, so the resources and errors associated
with its preparation must be included in a complete assessment
of the architecture.

\subsection{Coherent energy transfer between remote quantum nodes}

Another potential application is the transfer of energy between
quantum nodes located on separate chips or at different positions
within a cryogenic setup. Yang and Dou formulated such a process
as a scattering problem involving parity-time symmetry, in which
a gain-balanced link transfers energy to a consumption hub
\cite{yang2025a}. In their model, the transferred energy
oscillates in the unbroken-symmetry phase, grows hyperbolically
in the symmetry-broken phase, and approaches a steady value
when gain saturation is included. The scheme is reported to
tolerate metre-scale motion of the hub, suggesting a possible
application to links between cryogenic stages and room-temperature
components. Hu et al. considered the reverse process, in which
the same type of link charges an energy store \cite{hu2025}.

The proposed distinction from conventional wireless power
transfer lies in the coherent character of the transferred
excitation. A parity-time-symmetric link can, under the
assumptions of the model, preserve phase relations across
the separation, allowing the receiving node to use the
transferred energy coherently. By contrast, a rectified
microwave signal does not automatically provide the same
phase-coherent resource. The main challenge is the gain
mechanism: an active element requires an external power
supply, whose energy consumption is not included in the
reported transfer efficiency. In addition, a receiver
incorporating gain is not a passive load. Although the
link dynamics have been analysed over metre-scale distances,
the end-to-end efficiency, accounting for the primary source,
gain elements, and delivered coherent excitation, has not
yet been established.

\subsection{Collective absorption in organic microcavities}

A different application concerns the enhancement of energy
absorption rather than the coherent delivery of energy to a
quantum processor. Hymas et al. introduced charge-transport
layers into the organic microcavity discussed in
\sref{sec:experiment}, enabling the polariton population to
generate an electrical current. They measured a complete
charge-discharge cycle at room temperature \cite{hymas2026}.
Under illumination by a 625 nm LED at an intensity of
10 mW cm$^{-2}$, the reported discharging power density is
of the order of 10--40 $\mu$W cm$^{-2}$. The cavity increases
the external quantum efficiency by approximately a factor
of three compared with a cavity-free control. The discharging
power is reported to scale as $N^2$, where $N$ is the number
of molecules, while the open-circuit voltage scales as
$\sqrt{N}$.

The proposed mechanism is related to the superabsorption
discussed in this Review. Molecules strongly coupled to a
common optical mode can absorb collectively, leading to an
absorption rate that increases with the number of participating
units. The measured electrical current demonstrates that
collective optical absorption can be incorporated into a
device with an electrical output. It should not, however,
be interpreted as a direct measurement of ergotropy or as
evidence that all of the absorbed optical energy is available
as useful work. The measurements also reveal important
limitations. An estimate based on exciting every molecule
in the $3\times10^{14}$-molecule active layer gives a stored
energy of approximately $10^{-4}$ J, but this is not the
energy demonstrated to be retained during the measured
operating cycle. The retention time is only tens of
nanoseconds, limited by intersystem crossing and triplet
decay. Improving the lifetime of the stored excitation is
therefore essential before the architecture can be considered
a practical energy-storage device.

\subsection{Experimental status and practical limitations}

The applications discussed above represent different levels
of experimental maturity and address distinct performance
objectives. The microcavity device has demonstrated an
electrical output following collective absorption, whereas
the cryogenic-processor and remote-routing architectures
remain proposals supported by theoretical analysis or
numerical simulations. The fluctuation bound discussed
above is a general theoretical constraint, not an
experimentally demonstrated application. These distinctions
are important when assessing the practical significance
of the proposed advantages.

Two broad application directions can nevertheless be
identified. The first uses a precharged quantum energy
store to supply a coherent resource to a quantum load,
as proposed for on-chip processing and remote-node routing.
The second exploits collective absorption to enhance
power output under weak illumination, as in the organic
microcavity device. Neither direction addresses the need
for large storage capacity. Collective enhancement can
increase the rate at which energy is transferred or
absorbed, but it does not increase the energy capacity
of a fixed number of storage units. The practical
prospects of quantum batteries will therefore depend
on whether these rate and coherence advantages can
be maintained under realistic conditions, while
accounting for losses, control resources, state
preparation, and readout.

\section{Controversies, benchmarks, and open problems}
\label{sec:controversies}

The thermodynamic framework and performance measures of quantum
batteries provide a common basis for analysing their operation,
but important questions remain about how proposed advantages
should be interpreted and compared. Many apparent disagreements
do not arise from conflicting physical results, but from differences
in the allowed operations, comparison protocols, energy accounting,
and measured observables. Once these conditions are specified,
some competing interpretations can be reconciled. Others point
to genuine limitations that have yet to be resolved. The central
issue is therefore not simply whether a quantum battery exhibits
an enhanced figure of merit, but under what conditions that
enhancement constitutes a meaningful and reproducible advantage.

\subsection{Collective charging and the meaning of quantum advantage}

The origin of collective charging speed-ups remains one of the
longest-standing debates in the field. Ferraro et al. found
superlinear charging power in the Dicke battery and attributed
the enhancement to the collective coupling of $N$ emitters
to a single cavity mode \cite{Ferraro2018}. Binder and Campaioli
had previously connected charging advantages to global
operations, which can drive a system towards a target state
along a shorter path \cite{Binder2015,Campaioli2017}. Gyhm
et al. subsequently proved that an advantage extensive in
$N$ cannot arise without global operations \cite{gyhm2022}.
Other studies have attributed the enhancement to coherent
cooperative coupling rather than entanglement, and have
shown that entanglement can even hinder charging under
certain conditions \cite{zhang2023,gyhm2024,shi2022,liu2021}.
The interpretation also depends on how the collective
coupling is normalised. If the mode volume decreases as
emitters are added, the zero-point field amplitude increases,
so part of the reported scaling can result from an enhanced
single-emitter coupling rather than collective dynamics
alone \cite{zhang2023,gyhm2024}.

These interpretations are compatible once the underlying
conditions are distinguished. Global operations can produce
a charging speed-up, but this concerns the allowed operation
set and does not, by itself, establish that entanglement is
responsible for the enhancement. The scaling exponent alone
is therefore insufficient to demonstrate an entanglement-assisted
advantage, since non-entangling global operations can produce
the same scaling \cite{Hovhannisyan2013,gyhm2022}. Likewise,
an enhancement arising from an increased field strength
should be distinguished from one obtained at fixed per-unit
coupling and control resources \cite{zhang2023,Campaioli2017}.
In terms of the five-entry ledger introduced in
\sref{sec:metrics}, this debate concerns the classical
baseline and the normalisation of the coupling and control
resources: whether the reference protocol is independently
optimised and which physical quantities are held fixed.

Cavity-mediated charging illustrates why this distinction
matters. In the Tavis--Cummings model of \eqref{eq:TC},
the collective coupling is $g\sqrt{N}$, where $g$ depends
on the mode volume and the dipole moment of a single emitter.
Adding emitters at fixed mode volume is physically different
from increasing their number while compressing the mode.
Only the former keeps the single-emitter field amplitude
fixed \cite{zhang2023,gyhm2024}. A parallel protocol
consisting of $N$ separate cavities introduces yet another
mode volume per unit. Unless the geometry and normalisation
of the compared configurations are specified, the resulting
scaling cannot be uniquely attributed to entanglement,
global operations, or an enhanced field.

The distinction can have a substantial quantitative effect.
If the mode volume is reduced in proportion to $1/N$ as
the number of emitters increases, the zero-point field
amplitude grows as $\sqrt{N}$. The single-emitter coupling
then acquires an additional factor of $\sqrt{N}$, on top
of the collective enhancement, so that the effective
coupling can scale as $N$ rather than $\sqrt{N}$. By
contrast, at fixed mode volume, the single-emitter coupling
remains constant and the collective $\sqrt{N}$ dependence
is retained. Thus, two protocols with different mode-volume
scaling can exhibit different charging-rate exponents,
even when both involve the same number of emitters.
An undeclared change in normalisation can therefore lead
to a qualitatively different interpretation of the observed
scaling.

The definition of quantum advantage is subject to a related
ambiguity. A ratio between collective and parallel charging
power is meaningful only when the parallel protocol is
independently optimised over its driving field. Fixing its
waveform rather than optimising it can artificially reduce
the reference power \cite{Binder2015,Campaioli2017}.
Similarly, restricting the comparison to a subset of
states or controls can produce an apparent advantage
that disappears when the classical baseline is allowed
the same control bandwidth. No-go and reliability results
further qualify such claims: universal charging protocols
are subject to fundamental limitations, and dephased charging
can exhibit asymptotic freedom
\cite{sathe2025,purkait2026}. A claim of reliable advantage
also requires specifying the allowed perturbations, their
strength, and whether performance is evaluated in the worst
case; a larger mean power alone does not guarantee improvement
in every run. Full-counting-statistics comparisons across
different charger initial states quantify fluctuations for
those states, but do not by themselves establish such a
worst-case guarantee \cite{rinaldi2025}. Moreover, an
enhancement in power does not necessarily imply an
enhancement in stored work. For graph-structured chargers,
the extractable work can remain linear in system size,
even when the maximum and instantaneous powers scale
superlinearly \cite{ghosh2025}. The defensible conclusion
is therefore conditional: a global protocol can reach
a specified target state faster than a reference protocol
under a defined set of controls. Without an independently
optimised baseline, the reported advantage cannot be
assessed unambiguously.

\subsection{Environmental resources and energy accounting}

Whether an environment assists or hinders charging depends
on its dynamical and thermodynamic properties. Dissipative
charging, thermalisation-assisted charging, and nonequilibrium
steady states demonstrate that reservoirs can prepare
active battery states without a coherent drive
\cite{barra2019,farina2019,tacchino2020,kamin2023}.
Non-Markovian memory can also return energy to a battery
after an initial loss, potentially extending the storage
time and increasing extractable work
\cite{tabesh2020,kamin2020,morrone2023a,bhanja2024}.
Other studies have found that dephasing enhances charging
only within a restricted parameter range, while adding
chargers can reduce efficiency in the strong-coupling
regime. Local dissipation and dephasing can likewise
degrade the performance of Dicke and Tavis--Cummings
batteries when their effects are not compensated
\cite{shastri2025,liu2025,canzio2025,hu2025}.

These findings are not inherently contradictory. A
structured spectral density, a common reservoir, or a
nonequilibrium reservoir state can constitute an engineered
resource supplied by the experimentalist
\cite{xu2021,xu2022a,liu2024,chen2025a}, whereas an
unstructured Markovian bath does not provide the same
resource. Consequently, claims of noise-assisted or
environment-assisted performance should specify the
reservoir state, its correlation time and spectral
properties, and the resources required to prepare and
maintain it. Otherwise, the comparison may effectively
be between an engineered and an unengineered environment,
with the resulting difference being presented as an
intrinsic advantage of the battery
\cite{ghosh2021,ahmadi2023,carrega2020}. In the
five-entry ledger, this issue concerns the costs included
in the efficiency denominator, particularly the energy
and control resources required to engineer the reservoir.

A related difficulty arises in defining and accounting
for energy in the strong-coupling regime. When the
battery--charger interaction becomes comparable to the
bare frequencies, counter-rotating terms can contribute
significantly to the energy of the composite system.
The division between the battery Hamiltonian and the
interaction energy is then no longer unique
\cite{wang2024a,gemme2024,dou2022,crescente2020a}.
Different studies may consequently adopt different
definitions of stored energy while remaining internally
consistent. The efficiency denominator introduces
a further ambiguity: the energy supplied by a classical
drive, a measurement record, a feedback loop, or a
reset operation may or may not be included
\cite{barra2022,santos2022,gherardini2020,mitchison2021}.
Repeated-interaction models make the switching cost
explicit and show that efficiency itself can fluctuate
\cite{barra2022,landi2021}.

These considerations make the system boundary and
energy convention essential parts of any performance
claim. A meaningful comparison requires an explicit
Hamiltonian for the battery and its interactions, together
with a clear account of the control and auxiliary resources
included in the efficiency denominator. In the ledger,
these requirements concern both the normalisation of
the coupling and control energy and the costs assigned
to the charging protocol. Without them, efficiencies
reported for different architectures cannot be compared
on a common basis.

\subsection{Fluctuations, finite-size scaling, and reliability}

The interpretation of charging advantages also depends
on fluctuations and finite-size effects. Scaling exponents
are generally fitted over a finite range of system sizes,
and numerical truncations that accurately reproduce
the mean energy may be insufficient to evaluate the
variance of the work distribution
\cite{imai2023,friis2018}. The appropriate measure
of fluctuations is itself still under discussion. For
example, a proposed charging-power bound based on
free-energy-operator fluctuations was subsequently
shown to fail for both closed and open dynamics
\cite{garciapintos2020,wang2021}. Collective operations
can reduce work fluctuations while increasing the mean
extracted work, whereas anomalous discharging can occur
when the ergotropic ordering of states differs from
their energetic ordering \cite{perarnau-llobet2019,medina2025}.
A protocol optimised only for the mean charging power
may therefore perform poorly when assessed through
the full distribution of work or power.

Finite-size scaling and fluctuations should consequently
be analysed together. A fitted exponent does not establish
asymptotic scaling unless the accessible system-size
range is sufficient to distinguish competing behaviours.
Likewise, convergence of the mean energy does not
guarantee convergence of higher moments or of the
work distribution. Numerical studies of many-body
batteries should therefore report convergence tests
for state reconstruction and fluctuation measures,
as well as the parameter ranges and sampling procedures
used to obtain scaling laws. These details are necessary
to assess whether an apparent enhancement is robust
or specific to a restricted numerical regime.

Reliability is particularly important when a battery
is intended to supply a quantum load. An increase
in average power may be accompanied by larger
shot-to-shot fluctuations, so the mean alone may
not characterise the usefulness of the delivered energy.
The lower bounds on work and power fluctuations
discussed in \sref{sec:uses} make this trade-off
explicit \cite{mohan2026}. A practical assessment
must therefore distinguish high average charging
performance from the ability to deliver a predictable
amount of energy within a prescribed time interval.

\subsection{Storage, self-discharge, and useful work}

\begin{figure}
	\centering
	\includegraphics[height=0.5\textwidth]{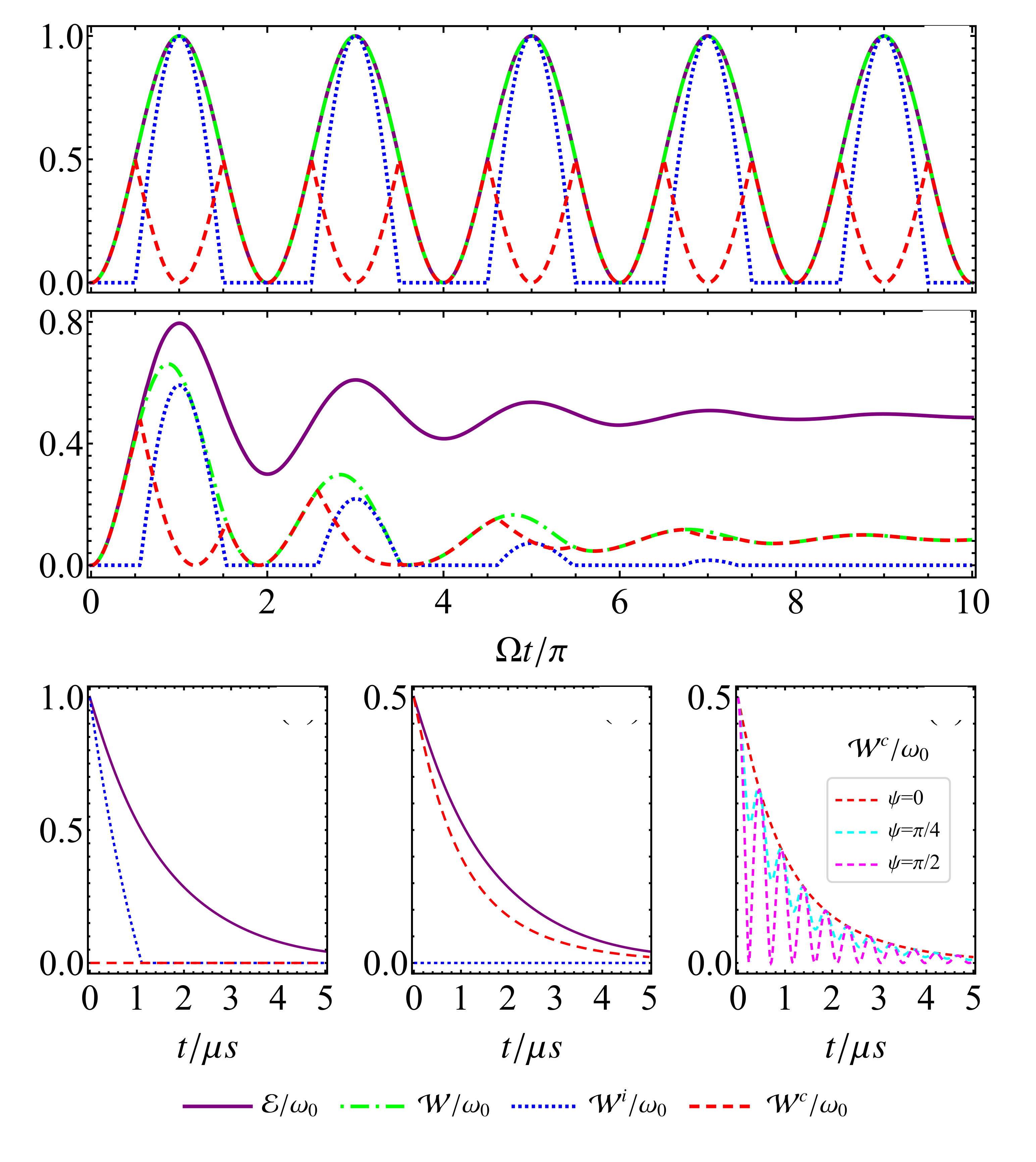}
	\caption{\label{fig:superext} Self-discharge. Stored energy,
		ergotropy, and the incoherent and coherent contributions
		to ergotropy as functions of time after the drive is
		switched off. The lower row shows the individual
		ergotropy components at fixed phases
		$\psi=0$, $\pi/4$, and $\pi/2$. Reproduced from
		\cite{song2025}.}
\end{figure}

Charging performance at the end of a charging protocol
does not by itself determine how much useful work
remains available after storage. Quach and Munro
proposed dark states that decouple a charged battery
from its environment and reported superextensive
capacity and power density \cite{quach2020a}.
In their proposal, the energy density of the charger
and battery, as well as the power density, increases
faster than linearly with system size. Song et al.
subsequently examined the same quantities after
the drive is switched off, resolving the stored energy
into incoherent and coherent ergotropy contributions
as the state decays \cite{song2025}. As shown in
\figrefshort{fig:superext}, ergotropy decays faster
than energy. A battery can therefore retain a
substantial amount of energy while losing much of
its capacity to deliver useful work.

This distinction has direct consequences for claims of
superextensive performance. An exponent evaluated
at the maximum charging point may characterise the
rate at which energy is initially accumulated, but
it does not establish how much work remains
extractable after a finite storage interval. The
relevant figure of merit must therefore account for
the evolution of ergotropy during storage, as well
as the time and resources required to discharge
the battery. Dark-state protection, suppressed
dissipation, and enhanced charging rates address
different aspects of battery performance and should
not be treated as interchangeable measures of
a practical advantage.

\subsection{From theoretical metrics to experimental tests}

The largest remaining gap is between theoretical
performance measures and experimentally accessible
observables. Theoretical studies commonly optimise
ergotropy, charging power, or ratios between
protocols, whereas experiments often measure
populations, absorption rates, or photon counts
\cite{quach2022,yang2024c,joshi2022}. Tomographic
reconstruction of coherent ergotropy has narrowed
this gap, but so far mainly for small systems with
a specified noise model \cite{li2025d,gemme2022}.
The final step, namely delivering work to a specified load
while measuring the associated efficiency and
storage time, remains implicit in many theoretical
proposals \cite{kurman2026,razzoli2025}. Yet this
is precisely the operation required to make a
device-level claim experimentally testable.

A battery charged collectively may not deliver
more useful work to a load than an independently
optimised local protocol supplied with the same
control energy. In that case, the advantage concerns
the state prepared inside the battery rather than
its performance as an energy source. The distinction
is especially important for protocols involving
catalysts, energy-invariant assistants, indefinite causal
order, or quantum simulation. The resources required to
prepare and operate a catalyst, an energy-invariant
assistant, a photonic switch, or a digital gate sequence
must be included in the accounting
\cite{qu2023,zhu2023,chaki2026,elyasi2025}.
Otherwise, the apparent advantage may reflect
resources external to the battery rather than
an improvement in its ability to store and deliver
useful work.

A complete experimental test should therefore
follow the entire operational cycle: charging,
storage, discharging into a specified load, and
resetting the device and its auxiliary resources.
The energy delivered to the load, the residual
energy and ergotropy in the battery, and the
resources consumed during control and reset
should be measured or independently estimated.
The comparison protocol must also be specified,
including the classical baseline, coupling
normalisation, and the observable used to
evaluate performance. Cavity and waveguide
experiments already provide access to quantities
such as coupling strengths, line attenuations,
losses, and photon numbers, which can be used
to construct a more complete energy ledger
\cite{quach2022,hu2022,yang2024c}. Reporting
the five entries introduced in \sref{sec:metrics}
alongside the measured observables would make
results easier to reproduce and compare.

The five-entry ledger is therefore not intended
to impose a single definition of quantum-battery
performance. Rather, it makes explicit the
assumptions behind each reported figure of merit:
the quantity being optimised, the classical
baseline, the coupling normalisation and control
resources, the costs included in the efficiency
denominator, and the observable actually measured.
Some ambiguities can be resolved by reporting
these choices more transparently. Others require
new experiments, particularly those that measure
the complete transfer of useful work to a load.
Without a clearly defined comparison and an
operationally specified output, even a more
accurate model of a given device cannot provide
a decisive test of its claimed advantage.

\section{Summary and outlook}\label{sec:conclusion}

The thermodynamic foundations of quantum batteries are now
well established, but their practical capabilities remain
to be demonstrated. The theory of extractable work in
finite quantum systems provides a rigorous framework
for quantifying the work stored in a quantum state.
What remains unresolved is whether the quantum
properties of a battery can translate into a reproducible
device-level advantage over a suitably optimised
classical energy supply. As discussed throughout this
Review, this question cannot be answered by a single
figure of merit or scaling exponent. It requires a
consistent account of the charging protocol, the
resources consumed, the energy retained, and the
work ultimately delivered to a load.

Several theoretical results are firmly established.
For a finite-dimensional system with a fixed
Hamiltonian, passivity determines the states from
which no work can be extracted by cyclic unitary
operations. The maximum extractable work from
an arbitrary state is given by its ergotropy, obtained
by comparing its energy with that of the corresponding
passive state \cite{allahverdyan2004,Perarnau2015,Alicki2013}.
For a non-degenerate ground level, completely passive
states are Gibbs states, including the zero-temperature
limit. For multiple
copies, global unitaries can extract work approaching
the free-energy bound, whereas local operations
may not attain the same limit
\cite{Alicki2013,Perarnau2015}. Bounds on charging
power also follow from quantum speed limits
\cite{Binder2015,juliafarre2020}. These results
provide a common theoretical basis across different
experimental platforms. By contrast, stronger bounds
that directly connect charging power to fluctuations
of a free-energy operator remain contested
\cite{garciapintos2020,wang2021}.

Other conclusions depend more strongly on the
physical setting and the comparison protocol.
Collective charging can enhance power, but the
magnitude and origin of this enhancement depend
on the allowed operations, the coupling normalisation,
and the reference protocol. A superlinear scaling
exponent alone does not establish an advantage
attributable to entanglement or other specifically
quantum resources \cite{Ferraro2018,gyhm2022,
	zhang2023,gyhm2024}. Similarly, dissipation can
facilitate charging when the reservoir is engineered,
but can degrade performance in an uncontrolled
environment \cite{barra2019,carrega2020,tabesh2020}.
Non-Markovian memory can improve charging or
retention within parameter regimes determined
by the reservoir properties \cite{kamin2020,morrone2023a}.
Strong coupling further complicates the definition
of stored energy by making the partition between
the battery and interaction energies less clear
\cite{wang2024a,gemme2024}. Such results are
not universal prescriptions; their significance
must be assessed in light of the assumptions
and resources involved.

The experimental evidence has established several
important ingredients of quantum-battery operation,
including collective absorption, energy transfer,
and the preparation and characterisation of
nonclassical battery states. In some systems,
ergotropy has also been reconstructed through
quantum-state tomography
\cite{quach2022,hu2022,joshi2022,li2025d}.
Nevertheless, a complete device-level demonstration
remains outstanding. In particular, experiments
have yet to establish work delivery to a specified
load over a complete repeated
charge--store--discharge--reset cycle, with the
energy required for control and auxiliary operations
included in the accounting
\cite{razzoli2025,kurman2026}. The distinction
between preparing an energetic or coherent state
inside a battery and delivering useful work to
an external load is therefore central to assessing
the practical significance of the field.

The five-entry ledger introduced in
\sref{sec:metrics} provides a practical way to
make such assessments. By specifying the quantity
optimised, the classical baseline, the coupling
normalisation and control resources, the costs
included in the efficiency denominator, and the
observable actually measured, it makes the
assumptions behind a reported advantage explicit.
It does not impose a single definition of
quantum-battery performance. Rather, it provides
a common basis for interpreting results obtained
under different conventions and for identifying
which comparisons remain incomplete.

\subsection{Current limitations}

Three limitations currently constrain the practical
claims that can be made about quantum batteries.
First, experimental systems remain small in terms
of both their number of constituents and their
usable energy capacity. Implementations typically
involve a limited number of energy levels or
qubits, and their stored energy remains far below
that of conventional energy supplies. Collective
enhancement therefore offers a potential increase
in the rate of energy transfer, rather than a
comparable increase in the total storage capacity
of a fixed number of constituents
\cite{quach2022,hu2026,hymas2026}.

Second, storage times remain limited by decoherence
and self-discharge. In some systems, ergotropy
can decay faster than the total stored energy,
so that an energetically excited battery progressively
loses its ability to deliver useful work. Room-temperature
implementations can exhibit retention times as
short as tens of nanoseconds, illustrating the
difficulty of maintaining useful excitations over
experimentally relevant timescales
\cite{song2025,hymas2026}. Consequently,
an enhancement measured immediately after
charging need not survive until the energy
is extracted.

Third, a substantial gap remains between
theoretical performance measures and experimental
observables. Experiments commonly measure
populations, absorption rates, and photon counts,
whereas theoretical studies often optimise
ergotropy, charging power, or their scaling with
system size. Although state tomography has
enabled the reconstruction of ergotropy in
small systems, the delivery of work to a specified
load, together with a complete accounting of
control and reset costs, has not yet been
demonstrated over a repeated operating cycle
\cite{kurman2026,razzoli2025,li2025d}.
These limitations concern the field as a whole
and should not be taken to diminish the
significance of individual experimental
achievements. They instead identify the
requirements that must be met before
proposed advantages can be translated
into practical energy-storage technologies.

\subsection{Priorities for future research}

A central priority is to demonstrate a complete
energy-transfer cycle with a clearly specified
load. Platforms based on cavity and waveguide
quantum electrodynamics are promising because
their coupling strengths, losses, and input
photon numbers can be calibrated and measured.
A complete charge--store--discharge--reset
protocol could therefore be implemented with
the control energy included in the accounting
and a defined output mode serving as the load
\cite{quach2022,hu2022,yang2024c,kurman2026}.
Defining the load is essential: without one,
collective enhancement characterises the state
prepared inside the device; with one, it becomes
a testable claim about the work delivered to
another system. Superconducting circuits provide
a natural starting point because their microwave
drives and output channels can be calibrated.
Organic microcavities may extend related
measurements to room-temperature platforms,
where incoherent illumination and distinct
dissipation mechanisms introduce additional
challenges \cite{quach2022,tibben2025,li2025d}.

A second priority is to adopt transparent and
reproducible comparison protocols. Collective
and parallel charging schemes should be compared
at fixed per-unit coupling and fixed total control
energy, with the reference protocol independently
optimised over its own drive. The range of system
sizes used to determine a scaling exponent
should also be reported, together with sufficient
numerical convergence tests to establish the
reliability of the fitted scaling
\cite{zhang2023,gyhm2024}. Similar reporting
standards should apply to environment-assisted
charging. The spectral density, correlation time,
reservoir state, and preparation costs should
be specified whenever structured reservoirs
or non-Markovian dynamics are invoked to
enhance performance
\cite{tabesh2020,carrega2020}.
Reporting these quantities would substantially
reduce the ambiguity that currently complicates
comparisons across different charging architectures.

A third priority is to characterise fluctuations
alongside mean energy and power. Most experiments
reported to date focus on average quantities,
whereas the width and reliability of the work
distribution remain largely unexplored at the
device level. Theoretical bounds connect these
fluctuations to the charging dynamics and
the design of a quantum battery
\cite{mohan2026}. Since a collective protocol
that increases mean charging power may also
increase relative fluctuations, the two quantities
need not be optimised independently. Measuring
both for the same battery and the same load
would provide a direct test of these theoretical
predictions and clarify the trade-off between
charging speed and output reliability.

A further direction concerns the robustness
of directional energy transfer and storage
protection. In photonic platforms, nonreciprocal
coupling, bound states in waveguide quantum
electrodynamics, and topological edge modes
can suppress energy return to the charger.
Their performance, however, depends on
parameters such as detuning, phase, and
dissipation, which are often idealised in
numerical models \cite{ahmadi2024,song2024a,lu2025}.
Experiments should therefore monitor the
relevant interference phases and quantify
the sensitivity of directional transfer to
parameter fluctuations and loss. Where active
gain is required, the energy consumed by
the gain mechanism must also be included.
Such measurements would establish whether
the predicted suppression of energy backflow
can be maintained under realistic operating
conditions, rather than relying on idealised
scaling behaviour alone.

Ultimately, progress in quantum batteries
will depend on connecting their thermodynamic
advantages to measurable device functions.
The relevant question is not simply whether
a quantum protocol can charge a system faster,
or whether a nonclassical state stores more
ergotropy under a particular set of assumptions.
It is whether the battery can retain and
deliver useful work to a specified load,
with a reproducible advantage after all
relevant resources and losses are accounted
for. Establishing this connection will require
the combined development of reliable storage,
calibrated energy transfer, transparent
benchmarks, and complete experimental
energy accounting. These advances will
determine whether quantum batteries
remain primarily a platform for exploring
quantum thermodynamics or develop into
useful components of future quantum
technologies.

This work is supported by the National Natural Science Foundation of China (Grant No.~12605044), the Zhejiang Province Key R\&D Program of China (Grant No.~2025C01028), and the Natural Science Foundation of Zhejiang Province (Grant No.~LQN26A040020).
	


\begin{thebibliography}{99}

\bibitem{Ferraro2018} D. Ferraro, M. Campisi, G. M. Andolina, V. Pellegrini, and M. Polini, High-power collective charging of a solid-state quantum battery, \href{https://doi.org/10.1103/PhysRevLett.120.117702}{\textcolor{blue}{Phys. Rev. Lett. \textbf{120}, 117702 (2018)}}.
\bibitem{zhang2024a} D. Zhang, S. Ma, Y. Jiang, Y. Yu, G. Jin, and A. Chen, Quantum battery with interactive atomic collective charging, \href{https://doi.org/10.1103/physreva.110.032211}{\textcolor{blue}{Phys. Rev. A (2024)}}.
\bibitem{konar2022} T. K. Konar, L. G. C. Lakkaraju, S. Ghosh, and A. Sen(De), Quantum battery with ultracold atoms: Bosons versus fermions, \href{https://doi.org/10.1103/physreva.106.022618}{\textcolor{blue}{Phys. Rev. A \textbf{106}, 022618 (2022)}}.
\bibitem{rojo-francas2024} A. Rojo-Francàs, F. Isaule, A. C. Santos, B. Juliá-Díaz, and N. T. Zinner, Stable collective charging of ultracold-atom quantum batteries, \href{https://doi.org/10.1103/physreva.110.032205}{\textcolor{blue}{Phys. Rev. A (2024)}}.
\bibitem{quach2022} J. Q. Quach, K. E. McGhee, L. Ganzer, D. M. Rouse, B. W. Lovett, E. M. Gauger, J. Keeling, G. Cerullo, D. G. Lidzey, and T. Virgili, Superabsorption in an organic microcavity: Toward a quantum battery, \href{https://doi.org/10.1126/sciadv.abk3160}{\textcolor{blue}{Sci. Adv. \textbf{8}, eabk3160 (2022)}}.
\bibitem{quach2020} J. Q. Quach, T. Virgili, G. Cerullo, K. E. McGhee, L. Ganzer, and D. G. Lidzey, Organic quantum batteries, \href{https://doi.org/10.1364/up.2020.tu4a.1}{\textcolor{blue}{The 22nd International Conference on Ultrafast Phenomena 2020, Tu4A.1 (2020)}}.
\bibitem{ferraro2020} D. Ferraro, M. Campisi, G. M. Andolina, V. Pellegrini, and M. Polini, Quantum resources for energy storage, \href{https://doi.org/10.1051/epjconf/202023000003}{\textcolor{blue}{EPJ Web Conf., 00003 (2020)}}.
\bibitem{hu2022} C. K. Hu, J. Qiu, P. J. P. Souza, J. Yuan, Y. Zhou, L. Zhang, J. Chu, X. Pan, L. Hu, J. Li, Y. Xu, and Y. Zhong, Optimal charging of a superconducting quantum battery, \href{https://doi.org/10.1088/2058-9565/ac8444}{\textcolor{blue}{Quantum Sci. Technol. \textbf{7}, 045018 (2022)}}.
\bibitem{dou2023} F. Q. Dou and F. M. Yang, Superconducting transmon qubit-resonator quantum battery, \href{https://doi.org/10.1103/physreva.107.023725}{\textcolor{blue}{Phys. Rev. A \textbf{107}, 023725 (2023)}}.
\bibitem{elghaayda2025} S. Elghaayda, A. Ali, S. Al-Kuwari, A. Czerwinski, M. Mansour, and S. Haddadi, Performance of a Superconducting Quantum Battery, \href{https://doi.org/10.1002/qute.202400651}{\textcolor{blue}{Adv. Quantum Technol. \textbf{8}, 2400651 (2025)}}.
\bibitem{yang2024c} X. Yang, Y. H. Yang, X. Z. Liu, J. L. Jiang, X. Z. Zheng, S. M. Fei, and M. X. Luo, Experimental verification of quantum battery capacity with an optical platform, \href{https://doi.org/10.1016/j.xcrp.2024.102300}{\textcolor{blue}{Cell Rep. Phys. Sci. \textbf{5}, 102300 (2024)}}.
\bibitem{hadipour2024} M. Hadipour, S. Haseli, D. Wang, and S. Haddadi, Proposed Scheme for a Cavity-Based Quantum Battery, \href{https://doi.org/10.1002/qute.202400115}{\textcolor{blue}{Adv. Quantum Technol. \textbf{7}, 2400115 (2024)}}.
\bibitem{Alicki2013} R. Alicki and M. Fannes, Entanglement boost for extractable work from ensembles of quantum batteries, \href{https://doi.org/10.1103/PhysRevE.87.042123}{\textcolor{blue}{Phys. Rev. E \textbf{87}, 042123 (2013)}}.
\bibitem{campaioli2024} F. Campaioli, S. Gherardini, J. Q. Quach, M. Polini, and G. M. Andolina, Colloquium: Quantum batteries, \href{https://doi.org/10.1103/revmodphys.96.031001}{\textcolor{blue}{Rev. Mod. Phys. \textbf{96}, 031001 (2024)}}.
\bibitem{Perarnau2015} M. Perarnau-Llobet, K. V. Hovhannisyan, M. Huber, P. Skrzypczyk, J. Tura, and A. Acín, Most energetic passive states, \href{https://doi.org/10.1103/PhysRevE.92.042147}{\textcolor{blue}{Phys. Rev. E \textbf{92}, 042147 (2015)}}.
\bibitem{alimuddin2020} M. Alimuddin, T. Guha, and P. Parashar, Structure of passive states and its implication in charging quantum batteries, \href{https://doi.org/10.1103/physreve.102.022106}{\textcolor{blue}{Phys. Rev. E \textbf{102}, 022106 (2020)}}.
\bibitem{manzano2018} G. Manzano, F. Plastina, and R. Zambrini, Optimal Work Extraction and Thermodynamics of Quantum Measurements and Correlations, \href{https://doi.org/10.1103/physrevlett.121.120602}{\textcolor{blue}{Phys. Rev. Lett. (2018)}}.
\bibitem{castellano2025} R. Castellano, R. Nery, K. Simonov, and D. Farina, Parallel ergotropy: Maximum work extraction via parallel local unitary operations, \href{https://doi.org/10.1103/PhysRevA.111.012212}{\textcolor{blue}{Phys. Rev. A \textbf{111}, 012212 (2025)}}.
\bibitem{cakmak2020} B. Çakmak, Ergotropy from coherences in an open quantum system, \href{https://doi.org/10.1103/physreve.102.042111}{\textcolor{blue}{Phys. Rev. E \textbf{102}, 042111 (2020)}}.
\bibitem{anon2020e} G. Francica, F. C. Binder, G. Guarnieri, M. T. Mitchison, J. Goold, and F. Plastina, Quantum Coherence and Ergotropy, \href{https://doi.org/10.1103/PhysRevLett.125.180603}{\textcolor{blue}{Phys. Rev. Lett. (2020)}}.
\bibitem{lobejko2021} M. Łobejko, The tight Second Law inequality for coherent quantum systems and finite-size heat baths, \href{https://doi.org/10.1038/s41467-021-21140-4}{\textcolor{blue}{Nat. Commun. \textbf{12}, 918 (2021)}}.
\bibitem{safranek2023} D. Šafránek, D. Rosa, and F. C. Binder, Work Extraction from Unknown Quantum Sources, \href{https://doi.org/10.1103/physrevlett.130.210401}{\textcolor{blue}{Phys. Rev. Lett. \textbf{130}, 210401 (2023)}}.
\bibitem{Hovhannisyan2013} K. V. Hovhannisyan, M. Perarnau-Llobet, M. Huber, and A. Acín, Entanglement Generation is Not Necessary for Optimal Work Extraction, \href{https://doi.org/10.1103/PhysRevLett.111.240401}{\textcolor{blue}{Phys. Rev. Lett. \textbf{111}, 240401 (2013)}}.
\bibitem{lorch2018} N. Lörch, C. Bruder, N. Brunner, and P. P. Hofer, Optimal work extraction from quantum states by photo-assisted Cooper pair tunneling, \href{https://doi.org/10.1088/2058-9565/aacbf3}{\textcolor{blue}{Quantum Sci. Technol. (2018)}}.
\bibitem{caravelli2020} F. Caravelli, G. C. D. Wit, L. P. García-Pintos, and A. Hamma, Random quantum batteries, \href{https://doi.org/10.1103/physrevresearch.2.023095}{\textcolor{blue}{Phys. Rev. Research \textbf{2}, 023095 (2020)}}.
\bibitem{kamin2020a} F. H. Kamin, F. T. Tabesh, S. Salimi, and A. C. Santos, Entanglement, coherence, and charging process of quantum batteries, \href{https://doi.org/10.1103/physreve.102.052109}{\textcolor{blue}{Phys. Rev. E \textbf{102}, 052109 (2020)}}.
\bibitem{goold2018} J. Goold, F. Plastina, A. Gambassi, and A. Silva, The Role of Quantum Work Statistics in Many-Body Physics, \href{https://doi.org/10.1007/978-3-319-99046-0_13}{\textcolor{blue}{Fundamental Theories of Physics, 317-336 (2018)}}.
\bibitem{Binder2015} F. C. Binder, S. Vinjanampathy, K. Modi, and J. Goold, Quantacell: powerful charging of quantum batteries, \href{https://doi.org/10.1088/1367-2630/17/7/075015}{\textcolor{blue}{New J. Phys. \textbf{17}, 075015 (2015)}}.
\bibitem{Campaioli2017} F. Campaioli, F. A. Pollock, F. C. Binder, L. Céleri, J. Goold, S. Vinjanampathy, and K. Modi, Enhancing the Charging Power of Quantum Batteries, \href{https://doi.org/10.1103/PhysRevLett.118.150601}{\textcolor{blue}{Phys. Rev. Lett. \textbf{118}, 150601 (2017)}}.
\bibitem{campaioli2018} F. Campaioli, F. A. Pollock, and S. Vinjanampathy, Quantum Batteries, \href{https://doi.org/10.1007/978-3-319-99046-0_8}{\textcolor{blue}{Fundamental Theories of Physics, 207-225 (2018)}}.
\bibitem{rossini2020} D. Rossini, G. M. Andolina, D. Rosa, M. Carrega, and M. Polini, Quantum Advantage in the Charging Process of Sachdev-Ye-Kitaev Batteries, \href{https://doi.org/10.1103/PhysRevLett.125.236402}{\textcolor{blue}{Phys. Rev. Lett. \textbf{125}, 236402 (2020)}}.
\bibitem{gyhm2024} J. Y. Gyhm and U. R. Fischer, Beneficial and detrimental entanglement for quantum battery charging, \href{https://doi.org/10.1116/5.0184903}{\textcolor{blue}{AVS Quantum Sci. \textbf{6}, 012001 (2024)}}.
\bibitem{peng2021} L. Peng, W. B. He, S. Chesi, H. Q. Lin, and X. W. Guan, Lower and upper bounds of quantum battery power in multiple central spin systems, \href{https://doi.org/10.1103/physreva.103.052220}{\textcolor{blue}{Phys. Rev. A \textbf{103}, 052220 (2021)}}.
\bibitem{yang2025b} H. Y. Yang, K. Zhang, X. H. Wang, and H. L. Shi, Optimal energy storage and collective charging speedup in the central-spin quantum battery, \href{https://doi.org/10.1103/physrevb.111.085410}{\textcolor{blue}{Phys. Rev. B \textbf{111}, 085410 (2025)}}.
\bibitem{Le2018} T. P. Le, J. Levinsen, K. Modi, M. M. Parish, and F. A. Pollock, Spin-chain model of a many-body quantum battery, \href{https://doi.org/10.1103/PhysRevA.97.022106}{\textcolor{blue}{Phys. Rev. A \textbf{97}, 022106 (2018)}}.
\bibitem{rossini2019} D. Rossini, G. M. Andolina, and M. Polini, Many-body localized quantum batteries, \href{https://doi.org/10.1103/PhysRevB.100.115142}{\textcolor{blue}{Phys. Rev. B \textbf{100}, 115142 (2019)}}.
\bibitem{downing2024} C. A. Downing and M. S. Ukhtary, Energetics of a pulsed quantum battery, \href{https://doi.org/10.1209/0295-5075/ad2e79}{\textcolor{blue}{EPL \textbf{146}, 10001 (2024)}}.
\bibitem{gao2022} L. Gao, C. Cheng, W. B. He, R. Mondaini, X. W. Guan, and H. Q. Lin, Scaling of energy and power in a large quantum battery-charger model, \href{https://doi.org/10.1103/physrevresearch.4.043150}{\textcolor{blue}{Phys. Rev. Research \textbf{4}, 043150 (2022)}}.
\bibitem{moraes2021} L. F. C. Moraes, A. Saguia, A. C. Santos, and M. S. Sarandy, Charging power and stability of always-on transitionless driven quantum batteries, \href{https://doi.org/10.1209/0295-5075/ac1363}{\textcolor{blue}{EPL (2021)}}.
\bibitem{mohan2021} B. Mohan and A. K. Pati, Reverse quantum speed limit: How slowly a quantum battery can discharge, \href{https://doi.org/10.1103/physreva.104.042209}{\textcolor{blue}{Phys. Rev. A \textbf{104}, 042209 (2021)}}.
\bibitem{hogan2024} A. R. Hogan and A. M. Martin, Quench dynamics in the Jaynes-Cummings-Hubbard and Dicke models, \href{https://doi.org/10.1088/1402-4896/ad2efd}{\textcolor{blue}{Phys. Scr. \textbf{99}, 055118 (2024)}}.
\bibitem{guo2024} W. X. Guo, F. M. Yang, and F. Q. Dou, Analytically solvable many-body Rosen-Zener quantum battery, \href{https://doi.org/10.1103/physreva.109.032201}{\textcolor{blue}{Phys. Rev. A \textbf{109}, 032201 (2024)}}.
\bibitem{monsel2020} J. Monsel, Coherent Quantum Engine, \href{https://doi.org/10.1007/978-3-030-54971-8_6}{\textcolor{blue}{Springer Theses (2020)}}.
\bibitem{mukherjee2021} V. Mukherjee and U. Divakaran, Many-body quantum thermal machines, \href{https://doi.org/10.1088/1361-648x/ac1b60}{\textcolor{blue}{J. Phys.: Condens. Matter \textbf{33}, 454001 (2021)}}.
\bibitem{barra2019} F. Barra, Dissipative Charging of a Quantum Battery, \href{https://doi.org/10.1103/PhysRevLett.122.210601}{\textcolor{blue}{Phys. Rev. Lett. \textbf{122}, 210601 (2019)}}.
\bibitem{caravelli2021} F. Caravelli, B. Yan, L. P. García-Pintos, and A. Hamma, Energy storage and coherence in closed and open quantum batteries, \href{https://doi.org/10.22331/q-2021-07-15-505}{\textcolor{blue}{Quantum \textbf{5}, 505 (2021)}}.
\bibitem{mayo2022} F. Mayo and A. J. Roncaglia, Collective effects and quantum coherence in dissipative charging of quantum batteries, \href{https://doi.org/10.1103/physreva.105.062203}{\textcolor{blue}{Phys. Rev. A \textbf{105}, 062203 (2022)}}.
\bibitem{chen2022} P. Chen, T. S. Yin, Z. Q. Jiang, and G. R. Jin, Quantum enhancement of a single quantum battery by repeated interactions with large spins, \href{https://doi.org/10.1103/physreve.106.054119}{\textcolor{blue}{Phys. Rev. E \textbf{106}, 054119 (2022)}}.
\bibitem{yao2021} Y. Yao and X. Q. Shao, Stable charging of a Rydberg quantum battery in an open system, \href{https://doi.org/10.1103/physreve.104.044116}{\textcolor{blue}{Phys. Rev. E \textbf{104}, 044116 (2021)}}.
\bibitem{behzadi2022} N. Behzadi and H. Kasani, Mechanism of controlling robust and stable charging of open quantum batteries, \href{https://doi.org/10.1088/1751-8121/ac94fc}{\textcolor{blue}{J. Phys. A: Math. Theor. \textbf{55}, 425303 (2022)}}.
\bibitem{yu2023} W. L. Yu, Y. Zhang, H. Li, G. F. Wei, L. P. Han, F. Tian, and J. Zou, Enhancement of charging performance of quantum battery via quantum coherence of bath, \href{https://doi.org/10.1088/1674-1056/ac728b}{\textcolor{blue}{Chin. Phys. B \textbf{32}, 010302 (2023)}}.
\bibitem{yao2025} Y. Yao and X. Q. Shao, Reservoir-assisted quantum battery charging at finite temperatures, \href{https://doi.org/10.1103/vqnk-kzqg}{\textcolor{blue}{Phys. Rev. A \textbf{111}, 062616 (2025)}}.
\bibitem{zhao2025} S. C. Zhao, Z. R. Zhao, and N. Y. Zhuang, Non-Markovian N-spin chain quantum battery in thermal charging process, \href{https://doi.org/10.1103/xqtv-qbyk}{\textcolor{blue}{Phys. Rev. E \textbf{112}, 024129 (2025)}}.
\bibitem{dias2026} J. Dias, H. Wang, K. Nemoto, F. Nori, and W. J. Munro, Efficient charging of multiple open quantum batteries through dissipation and pumping, \href{https://doi.org/10.1103/jy9l-l8hv}{\textcolor{blue}{Phys. Rev. A (2026)}}.
\bibitem{cavaliere2025} F. Cavaliere, G. Gemme, G. Benenti, D. Ferraro, and M. Sassetti, Dynamical blockade of a reservoir for optimal performances of a quantum battery, \href{https://doi.org/10.1038/s42005-025-01993-7}{\textcolor{blue}{Commun. Phys. \textbf{8}, 76 (2025)}}.
\bibitem{li2025b} N. N. Li, L. Wang, S. Q. Liu, H. Fan, F. L. Wu, and S. Y. Liu, Performance of Quantum Batteries in a Collision Model, \href{https://doi.org/10.1002/qute.202500739}{\textcolor{blue}{Adv. Quantum Technol. \textbf{9}, e00739 (2026)}}.
\bibitem{liu2026} Y. Q. Liu, Y. J. Yang, Z. Liu, B. Q. Guo, T. T. Ma, Z. Zhu, W. Liu, X. Zhao, and C. S. Yu, Dissipative quantum battery in the ultrastrong coupling regime between two oscillators, \href{https://doi.org/10.1007/s11433-025-2925-4}{\textcolor{blue}{Sci. China Phys. Mech. Astron. \textbf{69}, 260312 (2026)}}.
\bibitem{hu2025b} W. Hu, S. Yang, J. Tian, Z. He, L. Qiu, and F. Zhang, The performance of quantum battery in a common dephasing environment, \href{https://doi.org/10.1016/j.physe.2025.116229}{\textcolor{blue}{Physica E \textbf{170}, 116229 (2025)}}.
\bibitem{ahmadi2025} B. Ahmadi, P. Mazurek, S. Barzanjeh, and P. Horodecki, Superoptimal charging of quantum batteries via reservoir engineering: Arbitrary energy transfer unlocked, \href{https://doi.org/10.1103/physrevapplied.23.024010}{\textcolor{blue}{Phys. Rev. Applied \textbf{23}, 024010 (2025)}}.
\bibitem{song2022} M. L. Song, L. J. Li, X. K. Song, L. Ye, and D. Wang, Environment-mediated entropic uncertainty in charging quantum batteries, \href{https://doi.org/10.1103/physreve.106.054107}{\textcolor{blue}{Phys. Rev. E \textbf{106}, 054107 (2022)}}.
\bibitem{bai2024} G. Bai, H. Gong, and B. Li, The change in quantum battery capacity under local Pauli noise, \href{https://doi.org/10.1140/epjp/s13360-024-05847-z}{\textcolor{blue}{Eur. Phys. J. Plus \textbf{139}, 1053 (2024)}}.
\bibitem{li2025c} Y. Li, R. F. Liu, J. B. You, W. L. Yang, and H. Guan, Optimal performances of a quantum battery via non-Markovian bath modulation, \href{https://doi.org/10.1103/4hr3-rl2y}{\textcolor{blue}{Phys. Rev. E \textbf{112}, 064106 (2025)}}.
\bibitem{farina2019} D. Farina, G. M. Andolina, A. Mari, M. Polini, and V. Giovannetti, Charger-mediated energy transfer for quantum batteries: An open-system approach, \href{https://doi.org/10.1103/physrevb.99.035421}{\textcolor{blue}{Phys. Rev. B \textbf{99}, 035421 (2019)}}.
\bibitem{Andolina2018} G. M. Andolina, D. Farina, A. Mari, V. Pellegrini, V. Giovannetti, and M. Polini, Charger-mediated energy transfer in exactly-solvable models for quantum batteries, \href{https://doi.org/10.1103/PhysRevB.98.205423}{\textcolor{blue}{Phys. Rev. B \textbf{98}, 205423 (2018)}}.
\bibitem{andolina2019a} G. M. Andolina, M. Keck, A. Mari, M. Campisi, V. Giovannetti, and M. Polini, Extractable work, the role of correlations, and asymptotic freedom in quantum batteries, \href{https://doi.org/10.1103/PhysRevLett.122.047702}{\textcolor{blue}{Phys. Rev. Lett. \textbf{122}, 047702 (2019)}}.
\bibitem{quach2020a} J. Q. Quach and W. J. Munro, Using dark states to charge and stabilise open quantum batteries, \href{https://doi.org/10.1103/PhysRevApplied.14.024092}{\textcolor{blue}{Phys. Rev. Applied \textbf{14}, 024092 (2020)}}.
\bibitem{santos2019} A. C. Santos, B. Çakmak, S. Campbell, and N. T. Zinner, Stable adiabatic quantum batteries, \href{https://doi.org/10.1103/PhysRevE.100.032107}{\textcolor{blue}{Phys. Rev. E \textbf{100}, 032107 (2019)}}.
\bibitem{santos2020} A. C. Santos, A. Saguia, and M. S. Sarandy, Stable and charge-switchable quantum batteries, \href{https://doi.org/10.1103/physreve.101.062114}{\textcolor{blue}{Phys. Rev. E \textbf{101}, 062114 (2020)}}.
\bibitem{mitchison2021} M. T. Mitchison, J. Goold, and J. Prior, Charging a quantum battery with linear feedback control, \href{https://doi.org/10.22331/q-2021-07-13-500}{\textcolor{blue}{Quantum \textbf{5}, 500 (2021)}}.
\bibitem{santos2023} T. F. F. Santos, Y. V. D. Almeida, and M. F. Santos, Vacuum-enhanced charging of a quantum battery, \href{https://doi.org/10.1103/physreva.107.032203}{\textcolor{blue}{Phys. Rev. A \textbf{107}, 032203 (2023)}}.
\bibitem{landi2021} G. T. Landi, Battery Charging in Collision Models with Bayesian Risk Strategies, \href{https://doi.org/10.3390/e23121627}{\textcolor{blue}{Entropy \textbf{23}, 1627 (2021)}}.
\bibitem{delmonte2021} A. Delmonte, A. Crescente, M. Carrega, D. Ferraro, and M. Sassetti, Characterization of a Two-Photon Quantum Battery: Initial Conditions, Stability and Work Extraction, \href{https://doi.org/10.3390/e23050612}{\textcolor{blue}{Entropy \textbf{23}, 612 (2021)}}.
\bibitem{evangelakos2025} V. Evangelakos, E. Paspalakis, and D. Stefanatos, Rapid charging of a two-qubit quantum battery by transverse field amplitude and phase control, \href{https://doi.org/10.1088/2058-9565/add207}{\textcolor{blue}{Quantum Sci. Technol. \textbf{10}, 035024 (2025)}}.
\bibitem{evangelakos2025a} V. Evangelakos, E. Paspalakis, and D. Stefanatos, Fast protocols for charging a three-spin-chain quantum battery, \href{https://doi.org/10.1038/s41598-025-30354-1}{\textcolor{blue}{Sci. Rep. \textbf{15}, 45626 (2025)}}.
\bibitem{downing2024a} C. A. Downing and M. S. Ukhtary, Two-photon charging of a quantum battery with a Gaussian pulse envelope, \href{https://doi.org/10.1016/j.physleta.2024.129693}{\textcolor{blue}{Phys. Lett. A \textbf{518}, 129693 (2024)}}.
\bibitem{ukhtary2025} M. S. Ukhtary and C. N. Rangkuti, Tunable qubit quantum battery with delta-pulse driving, \href{https://doi.org/10.1063/5.0245610}{\textcolor{blue}{Appl. Phys. Lett. \textbf{126}, 034002 (2025)}}.
\bibitem{siddique2025} S. A. Siddique, Md. M. Ali, and A. Sen, Enhancing the Charging Capacity of Many-Body Quantum Batteries through Landau-Zener Driving, \href{https://doi.org/10.1002/qute.202500098}{\textcolor{blue}{Adv. Quantum Technol. \textbf{8}, e2500098 (2025)}}.
\bibitem{hu2025a} M. L. Hu, T. Gao, and H. Fan, Enhancing the Charging Performance of an Atomic Quantum Battery, \href{https://doi.org/10.1002/qute.202500422}{\textcolor{blue}{Adv. Quantum Technol. (2025)}}.
\bibitem{xie2025} Y. X. Xie, J. Wang, and Y. Liu, Performance enhancement of a quantum battery via frequency detuning, \href{https://doi.org/10.1088/1402-4896/adf51d}{\textcolor{blue}{Phys. Scr. \textbf{100}, 085112 (2025)}}.
\bibitem{mojaveri2023} B. Mojaveri, R. J. Bahrbeig, M. A. Fasihi, and S. Babanzadeh, Enhancing the direct charging performance of an open quantum battery by adjusting its velocity, \href{https://doi.org/10.1038/s41598-023-47193-7}{\textcolor{blue}{Sci. Rep. \textbf{13}, 19827 (2023)}}.
\bibitem{andolina2021} G. M. Andolina, D. Farina, A. Mari, M. Polini, and V. Giovannetti, Charger-Mediated Quantum Batteries, \href{https://doi.org/10.3390/proceedings2019012060}{\textcolor{blue}{11th Italian Quantum Information Science Conference (IQIS2018), 60 (2021)}}.
\bibitem{ma2024} H. B. Ma, K. Xu, H. G. Li, Z. G. Li, and H. J. Zhu, Enhancing the charging performance of quantum batteries with the work medium of an entangled coupled-cavity array, \href{https://doi.org/10.1103/physreva.110.022433}{\textcolor{blue}{Phys. Rev. A \textbf{110}, 022433 (2024)}}.
\bibitem{song2024a} W. L. Song, H. B. Liu, B. Zhou, W. L. Yang, and J. H. An, Remote Charging and Degradation Suppression for the Quantum Battery, \href{https://doi.org/10.1103/PhysRevLett.132.090401}{\textcolor{blue}{Phys. Rev. Lett. \textbf{132}, 090401 (2024)}}.
\bibitem{hu2025} M. L. Hu, T. Gao, and H. Fan, Efficient wireless charging of a quantum battery, \href{https://doi.org/10.1103/physreva.111.042216}{\textcolor{blue}{Phys. Rev. A \textbf{111}, 042216 (2025)}}.
\bibitem{tabesh2020} F. T. Tabesh, F. H. Kamin, and S. Salimi, Environment-mediated charging process of quantum batteries, \href{https://doi.org/10.1103/physreva.102.052223}{\textcolor{blue}{Phys. Rev. A \textbf{102}, 052223 (2020)}}.
\bibitem{catalano2024} A. G. Catalano, S. M. Giampaolo, O. Morsch, V. Giovannetti, and F. Franchini, Frustrating Quantum Batteries, \href{https://doi.org/10.1103/prxquantum.5.030319}{\textcolor{blue}{PRX Quantum \textbf{5}, 030319 (2024)}}.
\bibitem{ahmadi2024} B. Ahmadi, P. Mazurek, P. Horodecki, and S. Barzanjeh, Nonreciprocal Quantum Batteries, \href{https://doi.org/10.1103/physrevlett.132.210402}{\textcolor{blue}{Phys. Rev. Lett. \textbf{132}, 210402 (2024)}}.
\bibitem{sun2025} C. Z. Sun, Z. K. Wang, W. B. Yan, Y. J. Zhang, Z. X. Man, and Q. Y. Cai, Nonreciprocal charging in a quantum battery via a mediator, \href{https://doi.org/10.1103/p93y-jflt}{\textcolor{blue}{Phys. Rev. A \textbf{112}, 012429 (2025)}}.
\bibitem{guo2025} Y. Guo, L. Cao, and J. Zhao, Nonreciprocal open quantum battery network in a photonic waveguide array, \href{https://doi.org/10.1103/fn1b-2m9g}{\textcolor{blue}{Phys. Rev. A \textbf{111}, 063520 (2025)}}.
\bibitem{lu2025} Z. G. Lu, G. Tian, X. Y. Lü, and C. Shang, Topological Quantum Batteries, \href{https://doi.org/10.1103/PhysRevLett.134.180401}{\textcolor{blue}{Phys. Rev. Lett. \textbf{134}, 180401 (2025)}}.
\bibitem{konar2024} T. K. Konar, L. G. C. Lakkaraju, and A. S. (De), Quantum battery with non-Hermitian charging, \href{https://doi.org/10.1103/physreva.109.042207}{\textcolor{blue}{Phys. Rev. A \textbf{109}, 042207 (2024)}}.
\bibitem{zhao2022} F. Zhao, F. Q. Dou, and Q. Zhao, Charging performance of the Su-Schrieffer-Heeger quantum battery, \href{https://doi.org/10.1103/physrevresearch.4.013172}{\textcolor{blue}{Phys. Rev. Research \textbf{4}, 013172 (2022)}}.
\bibitem{rodriguez2023a} R. R. Rodríguez, B. Ahmadi, P. Mazurek, S. Barzanjeh, R. Alicki, and P. Horodecki, Catalysis in charging quantum batteries, \href{https://doi.org/10.1103/physreva.107.042419}{\textcolor{blue}{Phys. Rev. A \textbf{107}, 042419 (2023)}}.
\bibitem{zhu2023} G. Zhu, Y. Chen, Y. Hasegawa, and P. Xue, Charging Quantum Batteries via Indefinite Causal Order: Theory and Experiment, \href{https://doi.org/10.1103/physrevlett.131.240401}{\textcolor{blue}{Phys. Rev. Lett. \textbf{131}, 240401 (2023)}}.
\bibitem{gherardini2020} S. Gherardini, F. Campaioli, F. Caruso, and F. C. Binder, Stabilizing Open Quantum Batteries by Sequential Measurements, \href{https://doi.org/10.1103/PhysRevResearch.2.013095}{\textcolor{blue}{Phys. Rev. Research \textbf{2}, 013095 (2020)}}.
\bibitem{erdman2024} P. A. Erdman, G. M. Andolina, V. Giovannetti, and F. Noé, Reinforcement Learning Optimization of the Charging of a Dicke Quantum Battery, \href{https://doi.org/10.1103/physrevlett.133.243602}{\textcolor{blue}{Phys. Rev. Lett. \textbf{133}, 243602 (2024)}}.
\bibitem{rodriguez2024} R. R. Rodríguez, B. Ahmadi, G. Suárez, P. Mazurek, S. Barzanjeh, and P. Horodecki, Optimal quantum control of charging quantum batteries, \href{https://doi.org/10.1088/1367-2630/ad3843}{\textcolor{blue}{New J. Phys. \textbf{26}, 043004 (2024)}}.
\bibitem{rodriguez2023} C. Rodríguez, D. Rosa, and J. Olle, Artificial intelligence discovery of a charging protocol in a micromaser quantum battery, \href{https://doi.org/10.1103/physreva.108.042618}{\textcolor{blue}{Phys. Rev. A \textbf{108}, 042618 (2023)}}.
\bibitem{hoang2024} D. T. Hoang, F. Metz, A. Thomasen, T. D. Anh-Tai, T. Busch, and T. Fogarty, Variational quantum algorithm for ergotropy estimation in quantum many-body batteries, \href{https://doi.org/10.1103/physrevresearch.6.013038}{\textcolor{blue}{Phys. Rev. Research \textbf{6}, 013038 (2024)}}.
\bibitem{joshi2022} J. Joshi and T. S. Mahesh, Experimental investigation of a quantum battery using star-topology NMR spin systems, \href{https://doi.org/10.1103/PhysRevA.106.042601}{\textcolor{blue}{Phys. Rev. A \textbf{106}, 042601 (2022)}}.
\bibitem{juliafarre2020} S. Julià-Farré, T. Salamon, A. Riera, M. N. Bera, and M. Lewenstein, Bounds on the capacity and power of quantum batteries, \href{https://doi.org/10.1103/PhysRevResearch.2.023113}{\textcolor{blue}{Phys. Rev. Research \textbf{2}, 023113 (2020)}}.
\bibitem{garciapintos2020} L. P. García-Pintos, A. Hamma, and A. del Campo, Fluctuations in Extractable Work Bound the Charging Power of Quantum Batteries, \href{https://doi.org/10.1103/PhysRevLett.125.040601}{\textcolor{blue}{Phys. Rev. Lett. \textbf{125}, 040601 (2020)}}.
\bibitem{gemme2022} G. Gemme, M. Grossi, D. Ferraro, S. Vallecorsa, and M. Sassetti, IBM Quantum Platforms: A Quantum Battery Perspective, \href{https://doi.org/10.3390/batteries8050043}{\textcolor{blue}{Batteries \textbf{8}, 43 (2022)}}.
\bibitem{gyhm2022} J. Y. Gyhm, D. Šafránek, and D. Rosa, Quantum Charging Advantage Cannot Be Extensive without Global Operations, \href{https://doi.org/10.1103/PhysRevLett.128.140501}{\textcolor{blue}{Phys. Rev. Lett. \textbf{128}, 140501 (2022)}}.
\bibitem{zhang2023} X. Zhang and M. Blaauboer, Enhanced energy transfer in a Dicke quantum battery, \href{https://doi.org/10.3389/fphy.2022.1097564}{\textcolor{blue}{Front. Phys. \textbf{10}, 1097564 (2023)}}.
\bibitem{barra2022} F. Barra, Efficiency Fluctuations in a Quantum Battery Charged by a Repeated Interaction Process, \href{https://doi.org/10.3390/e24060820}{\textcolor{blue}{Entropy \textbf{24}, 820 (2022)}}.
\bibitem{santos2022} T. F. F. Santos and M. F. Santos, Efficiency of optically pumping a quantum battery and a two-stroke heat engine, \href{https://doi.org/10.1103/physreva.106.052203}{\textcolor{blue}{Phys. Rev. A \textbf{106}, 052203 (2022)}}.
\bibitem{ahmadi2023} B. Ahmadi, S. Salimi, and A. S. Khorashad, On the contribution of work or heat in exchanged energy via interaction in open bipartite quantum systems, \href{https://doi.org/10.1038/s41598-022-27156-0}{\textcolor{blue}{Sci. Rep. \textbf{13}, 160 (2023)}}.
\bibitem{andolina2024} G. M. Andolina, P. A. Erdman, F. Noé, J. Pekola, and M. Schirò, Dicke superradiant heat current enhancement in circuit quantum electrodynamics, \href{https://doi.org/10.1103/physrevresearch.6.043128}{\textcolor{blue}{Phys. Rev. Research \textbf{6}, 043128 (2024)}}.
\bibitem{andolina2025} G. M. Andolina, V. Stanzione, V. Giovannetti, and M. Polini, Genuine Quantum Advantage in Anharmonic Bosonic Quantum Batteries, \href{https://doi.org/10.1103/kzvn-dj7v}{\textcolor{blue}{Phys. Rev. Lett. \textbf{134}, 240403 (2025)}}.
\bibitem{pokhrel2025} S. Pokhrel and J. Gea-Banacloche, Large Collective Power Enhancement in Dissipative Charging of a Quantum Battery, \href{https://doi.org/10.1103/physrevlett.134.130401}{\textcolor{blue}{Phys. Rev. Lett. \textbf{134}, 130401 (2025)}}.
\bibitem{zheng2025} Y. D. Zheng, W. L. Song, and B. Zhou, Effects of interactions and boundary conditions on the performance of many-body quantum batteries, \href{https://doi.org/10.1103/physreve.111.054101}{\textcolor{blue}{Phys. Rev. E \textbf{111}, 054101 (2025)}}.
\bibitem{wang2025d} Z. K. Wang, K. Xu, Z. D. Wei, W. Han, Y. J. Zhang, Z. X. Man, and Y. J. Xia, Classical-driving-assisted qubit-array quantum battery, \href{https://doi.org/10.1103/physreve.111.014121}{\textcolor{blue}{Phys. Rev. E \textbf{111}, 014121 (2025)}}.
\bibitem{quach2023} J. Q. Quach, G. Cerullo, and T. Virgili, Quantum batteries: The future of energy storage?, \href{https://doi.org/10.1016/j.joule.2023.09.003}{\textcolor{blue}{Joule \textbf{7}, 2195-2200 (2023)}}.
\bibitem{camposeo2025} A. Camposeo, T. Virgili, F. Lombardi, G. Cerullo, D. Pisignano, and M. Polini, Quantum Batteries: A Materials Science Perspective, \href{https://doi.org/10.1002/adma.202415073}{\textcolor{blue}{Adv. Mater. \textbf{37}, 2415073 (2025)}}.
\bibitem{ferraro2026} D. Ferraro, F. Cavaliere, M. G. Genoni, G. Benenti, and M. Sassetti, Opportunities and challenges of quantum batteries, \href{https://doi.org/10.1038/s42254-025-00906-5}{\textcolor{blue}{Nat. Rev. Phys. \textbf{8}, 115-127 (2026)}}.
\bibitem{wang2026} L. WANG, F. WU, N. LI, S. GUO, H. FAN, S. LIU, and S. LIU, Research progress of quantum battery, \href{https://doi.org/10.7498/aps.75.20251507}{\textcolor{blue}{Acta Phys. Sin. \textbf{75}, 040607 (2026)}}.
\bibitem{khadim2026} B. Khadim, A. Majid, A. Belgibayeva, Y. Jin, N. Bulut, and M. Alkhedher, Quantum batteries: Unlocking the future of high-tech energy storage, \href{https://doi.org/10.1016/j.est.2025.119249}{\textcolor{blue}{J. Energy Storage \textbf{141}, 119249 (2026)}}.
\bibitem{metwally2025} N. Metwally, A. R. Mohammed, and M. Yassin, Accelerated quantum batteries and business implications, \href{https://doi.org/10.1088/1402-4896/ae26f2}{\textcolor{blue}{Phys. Scr. \textbf{100}, 125016 (2025)}}.
\bibitem{paulino2025} P. J. Paulino, A. Cabot, G. D. Chiara, M. Antezza, I. Lesanovsky, and F. Carollo, Thermodynamics of coupled time crystals with an application to energy storage, \href{https://doi.org/10.1088/2058-9565/ae186c}{\textcolor{blue}{Quantum Sci. Technol. \textbf{11}, 015003 (2026)}}.
\bibitem{mousavitaha2025} K. Al. S. Mousavitaha, V. Singh, and Ö. E. Müstecaplıoğlu, Performance Analysis of a Two-Mode Micromaser Quantum Battery, \href{https://doi.org/10.1002/qute.202500441}{\textcolor{blue}{Adv. Quantum Technol. \textbf{9}, e00441 (2026)}}.
\bibitem{sun2025a} P. Y. Sun, H. Zhou, and F. Q. Dou, Cavity-Heisenberg spin-j chain quantum battery and reinforcement learning optimization, \href{https://doi.org/10.1088/1367-2630/ae2a62}{\textcolor{blue}{New J. Phys. \textbf{27}, 124513 (2025)}}.
\bibitem{ghosh2022} S. Ghosh and A. Sen(De), Dimensional enhancements in a quantum battery with imperfections, \href{https://doi.org/10.1103/physreva.105.022628}{\textcolor{blue}{Phys. Rev. A \textbf{105}, 022628 (2022)}}.
\bibitem{hadipour2025} M. Hadipour, N. N. Yousefi, A. Mortezapour, A. S. Miavaghi, and S. Haseli, Amplified quantum battery via dynamical modulation, \href{https://doi.org/10.1038/s41598-025-99291-3}{\textcolor{blue}{Sci. Rep. \textbf{15}, 14578 (2025)}}.
\bibitem{allahverdyan2004} A. E. Allahverdyan, R. Balian, and Th. M. Nieuwenhuizen, Maximal work extraction from finite quantum systems, \href{https://doi.org/10.1209/epl/i2004-10101-2}{\textcolor{blue}{EPL \textbf{67}, 565-571 (2004)}}.
\bibitem{wangdou2026} C. J. Wang and F. Q. Dou, Ergotropy in quantum batteries, \href{https://doi.org/10.1088/0256-307x/43/6/060602}{\textcolor{blue}{Chin. Phys. Lett. \textbf{43}, 060602 (2026)}}.
\bibitem{wang2021} S. Y. Wang, Fluctuations in Extractable Work and Bounds on the Charging Power of Quantum Batteries, \href{https://doi.org/10.3390/e23111455}{\textcolor{blue}{Entropy \textbf{23}, 1455 (2021)}}.
\bibitem{sen2021} K. Sen and U. Sen, Local passivity and entanglement in shared quantum batteries, \href{https://doi.org/10.1103/physreva.104.l030402}{\textcolor{blue}{Phys. Rev. A \textbf{104}, L030402 (2021)}}.
\bibitem{formicola2025} F. Formicola, G. D. Bello, G. D. Filippis, V. Cataudella, D. Farina, and C. A. Perroni, Local ergotropy dynamically witnesses many-body localized phases, \href{https://doi.org/10.1103/2z1g-rgr9}{\textcolor{blue}{Phys. Rev. Research \textbf{7}, 043086 (2025)}}.
\bibitem{Daemonic2017} G. Francica, J. Goold, F. Plastina, and M. Paternostro, Daemonic Ergotropy: Enhanced Work Extraction from Quantum Correlations, \href{https://doi.org/10.1038/s41534-017-0012-8}{\textcolor{blue}{npj Quantum Inf. \textbf{3}, 12 (2017)}}.
\bibitem{morrone2023} D. Morrone, M. A. C. Rossi, and M. G. Genoni, Daemonic ergotropy in continuously monitored open quantum batteries, \href{https://doi.org/10.1103/physrevapplied.20.044073}{\textcolor{blue}{Phys. Rev. Applied \textbf{20}, 044073 (2023)}}.
\bibitem{kua2025} K. H. Kua, A. Serafini, and M. G. Genoni, Daemonic ergotropy of Gaussian quantum states and the role of measurement-induced purification via general-dyne detection, \href{https://doi.org/10.1088/2058-9565/ae2200}{\textcolor{blue}{Quantum Sci. Technol. \textbf{11}, 015014 (2026)}}.
\bibitem{diaz2018} M. G. Díaz, K. Fang, X. Wang, M. Rosati, M. Skotiniotis, J. Calsamiglia, and A. Winter, Using and reusing coherence to realize quantum processes, \href{https://doi.org/10.22331/q-2018-10-19-100}{\textcolor{blue}{Quantum \textbf{2}, 100 (2018)}}.
\bibitem{chaki2026} P. Chaki, A. Bhattacharyya, K. Sen, and U. Sen, Role of energy-invariant assistants in energy extraction from quantum batteries, \href{https://doi.org/10.1088/1751-8121/ae3ff5}{\textcolor{blue}{J. Phys. A: Math. Theor. \textbf{59}, 065303 (2026)}}.
\bibitem{perarnau-llobet2019} M. Perarnau-Llobet and R. Uzdin, Collective operations can extremely reduce work fluctuations, \href{https://doi.org/10.1088/1367-2630/ab36a9}{\textcolor{blue}{New J. Phys. \textbf{21}, 083023 (2019)}}.
\bibitem{vitagliano2018} G. Vitagliano, C. Klöckl, M. Huber, and N. Friis, Trade-Off Between Work and Correlations in Quantum Thermodynamics, \href{https://doi.org/10.1007/978-3-319-99046-0_30}{\textcolor{blue}{Fundamental Theories of Physics, 731-750 (2018)}}.
\bibitem{tacchino2020} F. Tacchino, T. F. F. Santos, D. Gerace, M. Campisi, and M. F. Santos, Charging a quantum battery via nonequilibrium heat current, \href{https://doi.org/10.1103/physreve.102.062133}{\textcolor{blue}{Phys. Rev. E \textbf{102}, 062133 (2020)}}.
\bibitem{kamin2023} F. H. Kamin, Z. Abuali, H. Ness, and S. Salimi, Quantum battery charging by non-equilibrium steady-state currents, \href{https://doi.org/10.1088/1751-8121/acdb11}{\textcolor{blue}{J. Phys. A: Math. Theor. \textbf{56}, 275302 (2023)}}.
\bibitem{kamin2024} F. H. Kamin, S. Salimi, and M. B. Arjmandi, Steady-state charging of quantum batteries via dissipative ancillas, \href{https://doi.org/10.1103/physreva.109.022226}{\textcolor{blue}{Phys. Rev. A \textbf{109}, 022226 (2024)}}.
\bibitem{gemme2023} G. Gemme, G. M. Andolina, F. M. D. Pellegrino, M. Sassetti, and D. Ferraro, Off-Resonant Dicke Quantum Battery: Charging by Virtual Photons, \href{https://doi.org/10.3390/batteries9040197}{\textcolor{blue}{Batteries \textbf{9}, 197 (2023)}}.
\bibitem{morrone2023a} D. Morrone, M. A. C. Rossi, A. Smirne, and M. G. Genoni, Charging a quantum battery in a non-Markovian environment: a collisional model approach, \href{https://doi.org/10.1088/2058-9565/accca4}{\textcolor{blue}{Quantum Sci. Technol. \textbf{8}, 035007 (2023)}}.
\bibitem{friis2018} N. Friis and M. Huber, Precision and Work Fluctuations in Gaussian Battery Charging, \href{https://doi.org/10.22331/q-2018-04-23-61}{\textcolor{blue}{Quantum \textbf{2}, 61 (2018)}}.
\bibitem{crescente2020} A. Crescente, M. Carrega, M. Sassetti, and D. Ferraro, Charging and energy fluctuations of a driven quantum battery, \href{https://doi.org/10.1088/1367-2630/ab91fc}{\textcolor{blue}{New J. Phys. \textbf{22}, 063057 (2020)}}.
\bibitem{imai2023} S. Imai, O. Gühne, and S. Nimmrichter, Work fluctuations and entanglement in quantum batteries, \href{https://doi.org/10.1103/physreva.107.022215}{\textcolor{blue}{Phys. Rev. A \textbf{107}, 022215 (2023)}}.
\bibitem{wang2024a} L. Wang, S. Q. Liu, F. L. Wu, H. Fan, and S. Y. Liu, Deep strong charging in a multiphoton anisotropic Dicke quantum battery, \href{https://doi.org/10.1103/physreva.110.042419}{\textcolor{blue}{Phys. Rev. A \textbf{110}, 042419 (2024)}}.
\bibitem{gemme2024} G. Gemme, M. Sassetti, and D. Ferraro, Comparing different operating regimes of a Dicke quantum battery, \href{https://doi.org/10.1142/s0219749924500242}{\textcolor{blue}{Int. J. Quantum Inf. \textbf{22}, 2450024 (2024)}}.
\bibitem{dou2022} F. Q. Dou, Y. Q. Lu, Y. J. Wang, and J. A. Sun, Extended Dicke quantum battery with interatomic interactions and driving field, \href{https://doi.org/10.1103/physrevb.105.115405}{\textcolor{blue}{Phys. Rev. B \textbf{105}, 115405 (2022)}}.
\bibitem{li2025d} L. Li, S. Zhao, Y. H. Shi, K. Xu, H. Fan, D. Zheng, and Z. Xiang, Experimental extraction of coherent ergotropy and its energetic cost in a superconducting qubit, \href{https://doi.org/10.1103/ptr1-59tv}{\textcolor{blue}{Phys. Rev. Research \textbf{7}, 043236 (2025)}}.
\bibitem{shrimali2024} D. Shrimali, B. Panda, and A. K. Pati, Stronger speed limit for observables: Tighter bound for the capacity of entanglement, the modular Hamiltonian, and the charging of a quantum battery, \href{https://doi.org/10.1103/physreva.110.022425}{\textcolor{blue}{Phys. Rev. A \textbf{110}, 022425 (2024)}}.
\bibitem{andolina2019b} G. M. Andolina, M. Keck, A. Mari, V. Giovannetti, and M. Polini, Quantum versus classical many-body batteries, \href{https://doi.org/10.1103/PhysRevB.99.205437}{\textcolor{blue}{Phys. Rev. B \textbf{99}, 205437 (2019)}}.
\bibitem{pirmoradian2019} F. Pirmoradian and K. Mølmer, Aging of a quantum battery, \href{https://doi.org/10.1103/PhysRevA.100.043833}{\textcolor{blue}{Phys. Rev. A \textbf{100}, 043833 (2019)}}.
\bibitem{song2025} W. L. Song, J. L. Wang, B. Zhou, W. L. Yang, and J. H. An, Self-Discharging Mitigated Quantum Battery, \href{https://doi.org/10.1103/d9k1-75d4}{\textcolor{blue}{Phys. Rev. Lett. \textbf{135}, 020405 (2025)}}.
\bibitem{xu2024} K. Xu, H. G. Li, H. J. Zhu, and W. M. Liu, Inhibiting the self-discharging process of quantum batteries in non-Markovian noises, \href{https://doi.org/10.1103/physreve.109.054132}{\textcolor{blue}{Phys. Rev. E \textbf{109}, 054132 (2024)}}.
\bibitem{chen2025a} Y. Chen, J. Tan, J. Lu, and X. Hao, Enhanced stabilization performances of an open quantum battery in a photonic band-gap environment, \href{https://doi.org/10.1088/1572-9494/ada37b}{\textcolor{blue}{Commun. Theor. Phys. \textbf{77}, 065107 (2025)}}.
\bibitem{zhang2025c} J. T. Zhang, C. G. Liu, and Q. Ai, Suppressing Degradation in Quantum Batteries by Electromagnetically-Induced Transparency, \href{https://doi.org/10.1002/andp.202500278}{\textcolor{blue}{Ann. Phys. (Berlin) \textbf{537}, e00278 (2025)}}.
\bibitem{wang2025h} L. Wang, S. Q. Liu, F. L. Wu, H. Fan, N. N. Li, and S. Y. Liu, Global and local performance of a quantum battery under correlated noise channels, \href{https://doi.org/10.1103/stc3-xkp5}{\textcolor{blue}{Phys. Rev. A (2025)}}.
\bibitem{razzoli2025} L. Razzoli, G. Gemme, I. Khomchenko, M. Sassetti, H. Ouerdane, D. Ferraro, and G. Benenti, Cyclic solid-state quantum battery: thermodynamic characterization and quantum hardware simulation, \href{https://doi.org/10.1088/2058-9565/ad9ed4}{\textcolor{blue}{Quantum Sci. Technol. \textbf{10}, 015064 (2025)}}.
\bibitem{medina2025} I. Medina, O. Culhane, F. C. Binder, G. T. Landi, and J. Goold, Anomalous Discharging of Quantum Batteries: The Ergotropic Mpemba Effect, \href{https://doi.org/10.1103/PhysRevLett.134.220402}{\textcolor{blue}{Phys. Rev. Lett. \textbf{134}, 220402 (2025)}}.
\bibitem{zhang2019} Y. Y. Zhang, T. R. Yang, L. Fu, and X. Wang, Powerful harmonic charging in a quantum battery, \href{https://doi.org/10.1103/physreve.99.052106}{\textcolor{blue}{Phys. Rev. E \textbf{99}, 052106 (2019)}}.
\bibitem{chen2020} J. Chen, L. Zhan, L. Shao, X. Zhang, Y. Zhang, and X. Wang, Charging Quantum Batteries with a General Harmonic Driving Field, \href{https://doi.org/10.1002/andp.201900487}{\textcolor{blue}{Ann. Phys. (Berlin) \textbf{532}, 1900487 (2020)}}.
\bibitem{downing2023} C. A. Downing and M. S. Ukhtary, A quantum battery with quadratic driving, \href{https://doi.org/10.1038/s42005-023-01439-y}{\textcolor{blue}{Commun. Phys. \textbf{6}, 322 (2023)}}.
\bibitem{downing2024b} C. A. Downing and M. S. Ukhtary, Hyperbolic enhancement of a quantum battery, \href{https://doi.org/10.1103/PhysRevA.109.052206}{\textcolor{blue}{Phys. Rev. A \textbf{109}, 052206 (2024)}}.
\bibitem{yang2026} F. M. Yang, J. H. An, and F. Q. Dou, Quantum battery optimized by parametric amplification, \href{https://doi.org/10.1103/263v-vp3b}{\textcolor{blue}{Phys. Rev. A \textbf{114}, 042616 (2026)}}.
\bibitem{dou2020} F. Q. Dou, Y. J. Wang, and J. A. Sun, Closed-loop three-level charged quantum battery, \href{https://doi.org/10.1209/0295-5075/131/43001}{\textcolor{blue}{EPL \textbf{131}, 43001 (2020)}}.
\bibitem{dou2021} F. Q. Dou, Y. J. Wang, and J. A. Sun, Highly efficient charging and discharging of three-level quantum batteries through shortcuts to adiabaticity, \href{https://doi.org/10.1007/s11467-021-1130-5}{\textcolor{blue}{Front. Phys. \textbf{17}, 31503 (2022)}}.
\bibitem{bai2020} S. Y. Bai and J. H. An, Floquet engineering to reactivate a dissipative quantum battery, \href{https://doi.org/10.1103/physreva.102.060201}{\textcolor{blue}{Phys. Rev. A \textbf{102}, 060201 (2020)}}.
\bibitem{mondal2022} S. Mondal and S. Bhattacharjee, Periodically driven many-body quantum battery, \href{https://doi.org/10.1103/physreve.105.044125}{\textcolor{blue}{Phys. Rev. E \textbf{105}, 044125 (2022)}}.
\bibitem{evangelakos2024} V. Evangelakos, E. Paspalakis, and D. Stefanatos, Fast charging of an Ising-spin-pair quantum battery using optimal control, \href{https://doi.org/10.1103/physreva.110.052601}{\textcolor{blue}{Phys. Rev. A \textbf{110}, 052601 (2024)}}.
\bibitem{abah2022} O. Abah, G. D. Chiara, M. Paternostro, and R. Puebla, Harnessing nonadiabatic excitations promoted by a quantum critical point: Quantum battery and spin squeezing, \href{https://doi.org/10.1103/physrevresearch.4.l022017}{\textcolor{blue}{Phys. Rev. Research \textbf{4}, L022017 (2022)}}.
\bibitem{grazi2025} R. Grazi, D. Ferraro, and N. T. Ziani, Universal Features of Non-Analytical Energy Storage in Quantum Critical Quantum Batteries, \href{https://doi.org/10.3390/en18236116}{\textcolor{blue}{Energies \textbf{18}, 6116 (2025)}}.
\bibitem{crescente2020a} A. Crescente, M. Carrega, M. Sassetti, and D. Ferraro, Ultrafast charging in a two-photon Dicke quantum battery, \href{https://doi.org/10.1103/physrevb.102.245407}{\textcolor{blue}{Phys. Rev. B \textbf{102}, 245407 (2020)}}.
\bibitem{yang2024} D. L. Yang, F. M. Yang, and F. Q. Dou, Three-level Dicke quantum battery, \href{https://doi.org/10.1103/physrevb.109.235432}{\textcolor{blue}{Phys. Rev. B \textbf{109}, 235432 (2024)}}.
\bibitem{huang2023} B. Y. Huang, Z. He, and Y. Chen, Charging performance of quantum batteries based on intensity-dependent Dicke model, \href{https://doi.org/10.7498/aps.72.20230578}{\textcolor{blue}{Acta Phys. Sin. \textbf{72}, 180301 (2023)}}.
\bibitem{zahia2025} A. A. Zahia, M. Y. Abd-Rabbou, E. M. Khalil, and S. Al-Awfi, Optimizing quantum battery performance via multi-photon transitions: energy, power, work extraction, and stability, \href{https://doi.org/10.1080/16583655.2025.2565052}{\textcolor{blue}{J. Taibah Univ. Sci. \textbf{19}, 2565052 (2025)}}.
\bibitem{yang2024b} F. M. Yang and F. Q. Dou, Resonator-qutrit quantum battery, \href{https://doi.org/10.1103/physreva.109.062432}{\textcolor{blue}{Phys. Rev. A \textbf{109}, 062432 (2024)}}.
\bibitem{zhang2024} X. L. Zhang, X. K. Song, and D. Wang, Quantum Battery in the Heisenberg Spin Chain Models with Dzyaloshinskii-Moriya Interaction, \href{https://doi.org/10.1002/qute.202400114}{\textcolor{blue}{Adv. Quantum Technol. \textbf{7}, 2400114 (2024)}}.
\bibitem{mojaveri2024a} B. Mojaveri, R. Jafarzadeh Bahrbeig, and M. A. Fasihi, Extracting ergotropy from nonequilibrium steady states of an XXZ spin-chain quantum battery, \href{https://doi.org/10.1103/physreva.109.042619}{\textcolor{blue}{Phys. Rev. A \textbf{109}, 042619 (2024)}}.
\bibitem{dou2022a} F. Q. Dou, H. Zhou, and J. A. Sun, Cavity Heisenberg-spin-chain quantum battery, \href{https://doi.org/10.1103/physreva.106.032212}{\textcolor{blue}{Phys. Rev. A \textbf{106}, 032212 (2022)}}.
\bibitem{zhang2025} X. Zhang, W. Zhang, and B. Liu, Efficient Charging of the Quantum Battery Based on the Driven Heisenberg J1-J2 Model, \href{https://doi.org/10.1002/qute.202400683}{\textcolor{blue}{Adv. Quantum Technol. \textbf{8}, 2400683 (2025)}}.
\bibitem{arjmandi2023} M. B. Arjmandi, H. Mohammadi, A. Saguia, M. S. Sarandy, and A. C. Santos, Localization effects in disordered quantum batteries, \href{https://doi.org/10.1103/physreve.108.064106}{\textcolor{blue}{Phys. Rev. E \textbf{108}, 064106 (2023)}}.
\bibitem{grazi2024} R. Grazi, D. S. Shaikh, M. Sassetti, N. T. Ziani, and D. Ferraro, Controlling Energy Storage Crossing Quantum Phase Transitions in an Integrable Spin Quantum Battery, \href{https://doi.org/10.1103/physrevlett.133.197001}{\textcolor{blue}{Phys. Rev. Lett. \textbf{133}, 197001 (2024)}}.
\bibitem{rosa2020} D. Rosa, D. Rossini, G. M. Andolina, M. Polini, and M. Carrega, Ultra-stable charging of fast-scrambling SYK quantum batteries, \href{https://doi.org/10.1007/jhep11(2020)067}{\textcolor{blue}{J. High Energy Phys. \textbf{2020}, 67 (2020)}}.
\bibitem{grazi2025a} R. Grazi, F. Cavaliere, M. Sassetti, D. Ferraro, and N. T. Ziani, Charging free fermion quantum batteries, \href{https://doi.org/10.1016/j.chaos.2025.116383}{\textcolor{blue}{Chaos Solitons Fractals \textbf{196}, 116383 (2025)}}.
\bibitem{wang2024} L. Wang, S. Q. Liu, F. L. Wu, H. Fan, and S. Y. Liu, Cavity-optomechanical quantum battery, \href{https://doi.org/10.1103/physreva.110.062204}{\textcolor{blue}{Phys. Rev. A \textbf{110}, 062204 (2024)}}.
\bibitem{qi2021} S. F. Qi and J. Jing, Magnon-mediated quantum battery under systematic errors, \href{https://doi.org/10.1103/physreva.104.032606}{\textcolor{blue}{Phys. Rev. A \textbf{104}, 032606 (2021)}}.
\bibitem{gangwar2024} K. Gangwar and A. Pathak, Coherently Driven Quantum Harmonic Oscillator Battery, \href{https://doi.org/10.1002/qute.202400069}{\textcolor{blue}{Adv. Quantum Technol. \textbf{7}, 2400069 (2024)}}.
\bibitem{konar2024a} T. K. Konar, A. Patra, R. Gupta, S. Ghosh, and A. Sen(De), Multimode advantage in continuous-variable quantum batteries, \href{https://doi.org/10.1103/physreva.110.022226}{\textcolor{blue}{Phys. Rev. A \textbf{110}, 022226 (2024)}}.
\bibitem{shaghaghi2022} V. Shaghaghi, V. Singh, G. Benenti, and D. Rosa, Micromasers as quantum batteries, \href{https://doi.org/10.1088/2058-9565/ac8829}{\textcolor{blue}{Quantum Sci. Technol. \textbf{7}, 04LT01 (2022)}}.
\bibitem{ueki2022} Y. Ueki, S. Kamimura, Y. Matsuzaki, K. Yoshida, and Y. Tokura, Quantum Battery Based on Superabsorption, \href{https://doi.org/10.7566/jpsj.91.124002}{\textcolor{blue}{J. Phys. Soc. Jpn. \textbf{91}, 124002 (2022)}}.
\bibitem{li2025a} J. Li and N. Wu, Collective charging of an organic quantum battery, \href{https://doi.org/10.1103/physreve.111.044118}{\textcolor{blue}{Phys. Rev. E \textbf{111}, 044118 (2025)}}.
\bibitem{tibben2025} D. J. Tibben, E. D. Gaspera, J. V. Embden, P. Reineck, J. Q. Quach, F. Campaioli, and D. E. Gómez, Extending the Self-Discharge Time of Dicke Quantum Batteries Using Molecular Triplets, \href{https://doi.org/10.1103/bhyh-53np}{\textcolor{blue}{PRX Energy \textbf{4}, 023012 (2025)}}.
\bibitem{yang2024a} H. Y. Yang, H. L. Shi, Q. K. Wan, K. Zhang, X. H. Wang, and W. L. Yang, Optimal energy storage in the Tavis-Cummings quantum battery, \href{https://doi.org/10.1103/physreva.109.012204}{\textcolor{blue}{Phys. Rev. A \textbf{109}, 012204 (2024)}}.
\bibitem{centrone2023} F. Centrone, L. Mancino, and M. Paternostro, Charging batteries with quantum squeezing, \href{https://doi.org/10.1103/physreva.108.052213}{\textcolor{blue}{Phys. Rev. A \textbf{108}, 052213 (2023)}}.
\bibitem{rinaldi2025} D. Rinaldi, R. Filip, D. Gerace, and G. Guarnieri, Reliable quantum advantage in quantum battery charging, \href{https://doi.org/10.1103/6kwv-z6fx}{\textcolor{blue}{Phys. Rev. A \textbf{112}, 012205 (2025)}}.
\bibitem{shi2022} H. L. Shi, S. Ding, Q. K. Wan, X. H. Wang, and W. L. Yang, Entanglement, Coherence, and Extractable Work in Quantum Batteries, \href{https://doi.org/10.1103/physrevlett.129.130602}{\textcolor{blue}{Phys. Rev. Lett. \textbf{129}, 130602 (2022)}}.
\bibitem{massa2025} N. Massa, F. Cavaliere, and D. Ferraro, The Collisional Charging of a Transmon Quantum Battery, \href{https://doi.org/10.3390/batteries11070240}{\textcolor{blue}{Batteries \textbf{11}, 240 (2025)}}.
\bibitem{zhang2025d} C. Y. Zhang and J. Jing, Dissipative qutrit-mediated stable charging, \href{https://doi.org/10.1103/v7pq-ffxz}{\textcolor{blue}{Phys. Rev. A \textbf{112}, 032206 (2025)}}.
\bibitem{kamin2020} F. H. Kamin, F. T. Tabesh, S. Salimi, F. Kheirandish, and A. C. Santos, Non-Markovian effects on charging and self-discharging process of quantum batteries, \href{https://doi.org/10.1088/1367-2630/ab9ee2}{\textcolor{blue}{New J. Phys. \textbf{22}, 083007 (2020)}}.
\bibitem{bhanja2024} G. Bhanja, D. Tiwari, and S. Banerjee, Impact of non-Markovian quantum Brownian motion on quantum batteries, \href{https://doi.org/10.1103/physreva.109.012224}{\textcolor{blue}{Phys. Rev. A \textbf{109}, 012224 (2024)}}.
\bibitem{xu2021} K. Xu, H. J. Zhu, G. F. Zhang, and W. M. Liu, Enhancing the performance of an open quantum battery via environment engineering, \href{https://doi.org/10.1103/physreve.104.064143}{\textcolor{blue}{Phys. Rev. E \textbf{104}, 064143 (2021)}}.
\bibitem{xu2022} K. Xu, H. G. Li, Z. G. Li, H. J. Zhu, G. F. Zhang, and W. M. Liu, Charging performance of quantum batteries in a double-layer environment, \href{https://doi.org/10.1103/physreva.106.012425}{\textcolor{blue}{Phys. Rev. A \textbf{106}, 012425 (2022)}}.
\bibitem{xu2022a} K. Xu, J. J. Chen, H. G. Li, H. Zhu, H. J. Zhu, and W. M. Liu, Enhanced Charging in Common Environments Compared to Independent Environments for Two-Level Systems, \href{https://doi.org/10.1002/andp.202200446}{\textcolor{blue}{Ann. Phys. (Berlin) \textbf{535}, 2200446 (2023)}}.
\bibitem{liu2024} S. Q. Liu, L. Wang, H. Fan, F. L. Wu, and S. Y. Liu, Better performance of quantum batteries in different environments compared to closed batteries, \href{https://doi.org/10.1103/physreva.109.042411}{\textcolor{blue}{Phys. Rev. A \textbf{109}, 042411 (2024)}}.
\bibitem{wang2025c} Z. K. Wang, K. Xu, W. B. Yan, Z. X. Man, Y. J. Zhang, and Y. J. Xia, Stable energy transfer of noninteracting quantum charger-battery via photonic band gap, \href{https://doi.org/10.1103/physreve.111.024125}{\textcolor{blue}{Phys. Rev. E \textbf{111}, 024125 (2025)}}.
\bibitem{han2025} Y. X. Han, Z. Pan, and H. R. Li, Subwavelength quantum battery based on an atomic ring array coupled with an incoherently driven atom, \href{https://doi.org/10.1103/physreva.111.032221}{\textcolor{blue}{Phys. Rev. A \textbf{111}, 032221 (2025)}}.
\bibitem{yao2022} Y. Yao and X. Q. Shao, Optimal charging of open spin-chain quantum batteries via homodyne-based feedback control, \href{https://doi.org/10.1103/physreve.106.014138}{\textcolor{blue}{Phys. Rev. E \textbf{106}, 014138 (2022)}}.
\bibitem{du2025} J. Du, Y. Guo, and B. Li, Nonequilibrium quantum battery based on quantum measurements, \href{https://doi.org/10.1103/physrevresearch.7.013151}{\textcolor{blue}{Phys. Rev. Research \textbf{7}, 013151 (2025)}}.
\bibitem{carrega2020} M. Carrega, A. Crescente, D. Ferraro, and M. Sassetti, Dissipative dynamics of an open quantum battery, \href{https://doi.org/10.1088/1367-2630/abaa01}{\textcolor{blue}{New J. Phys. \textbf{22}, 083085 (2020)}}.
\bibitem{crescente2024} A. Crescente, D. Ferraro, and M. Sassetti, Boosting energy transfer between quantum devices through spectrum engineering in the dissipative ultrastrong coupling regime, \href{https://doi.org/10.1103/physrevresearch.6.023092}{\textcolor{blue}{Phys. Rev. Research \textbf{6}, 023092 (2024)}}.
\bibitem{tiwari2023} D. Tiwari and S. Banerjee, Impact of non-Markovian evolution on characterizations of quantum thermodynamics, \href{https://doi.org/10.3389/frqst.2023.1207552}{\textcolor{blue}{Front. Quantum Sci. Technol. \textbf{2}, 1207552 (2023)}}.
\bibitem{liu2025} S. Q. Liu, L. Wang, H. Fan, F. L. Wu, and S. Y. Liu, Charging Quantum Batteries with Noise, \href{https://doi.org/10.1002/qute.202500504}{\textcolor{blue}{Adv. Quantum Technol. \textbf{8}, e00504 (2025)}}.
\bibitem{ghosh2021} S. Ghosh, T. Chanda, S. Mal, and A. Sen(De), Fast charging of a quantum battery assisted by noise, \href{https://doi.org/10.1103/physreva.104.032207}{\textcolor{blue}{Phys. Rev. A \textbf{104}, 032207 (2021)}}.
\bibitem{shastri2025} R. Shastri, C. Jiang, G. H. Xu, B. P. Venkatesh, and G. Watanabe, Dephasing enabled fast charging of quantum batteries, \href{https://doi.org/10.1038/s41534-025-00959-5}{\textcolor{blue}{npj Quantum Inf. \textbf{11}, 9 (2025)}}.
\bibitem{khan2025} N. A. Khan, X. Zhang, C. Huang, Y. Liu, and D. He, Collective enhancement in nonreciprocal multimode quantum batteries, \href{https://doi.org/10.1103/67wh-1fxv}{\textcolor{blue}{Phys. Rev. B \textbf{112}, 104318 (2025)}}.
\bibitem{zafar2026} M. Z. Zafar and M. Irfan, Loss-Induced Nonreciprocal Quantum Battery, \href{https://doi.org/10.1002/qute.202500845}{\textcolor{blue}{Adv. Quantum Technol. \textbf{9}, e00845 (2026)}}.
\bibitem{lin2026} Q. Y. Lin, G. Z. Ye, C. Li, W. J. Su, and H. Z. Wu, Enhanced charging power in nonreciprocal quantum battery by reservoir engineering, \href{https://doi.org/10.1088/1402-4896/ae31bc}{\textcolor{blue}{Phys. Scr. \textbf{101}, 025104 (2026)}}.
\bibitem{khan2026} N. A. Khan and D. He, Quantum Batteries: A Nonreciprocal Thermal Edge, \href{https://doi.org/10.1103/ndlt-qszr}{\textcolor{blue}{PRX Energy \textbf{5}, 023003 (2026)}}.
\bibitem{ahmadi2026} B. Ahmadi, A. H. A. Malavazi, J. Splettstoesser, P. Horodecki, and L. Du, Charging Quantum Batteries with Chiral Squeezing, \href{https://doi.org/10.1103/zg87-t4y5}{\textcolor{blue}{Phys. Rev. Lett. \textbf{137}, 180404 (2026)}}.
\bibitem{ezawa2026} M. Ezawa, Higher-order topological quantum battery, \href{https://doi.org/10.48550/arXiv.2611.07401}{\textcolor{blue}{arXiv:2611.07401 (2026)}}.
\bibitem{cavazzoni2026} S. Cavazzoni, G. Ragazzi, P. Bordone, and M. G. A. Paris, Quantum Walks as a Tool to Design Robust Quantum Batteries: The Role of Topology and Chirality, \href{https://doi.org/10.1002/qute.202500897}{\textcolor{blue}{Adv. Quantum Technol. \textbf{9}, e00897 (2026)}}.
\bibitem{yang2025a} F. M. Yang and F. Q. Dou, Wireless energy transfer in a non-Hermitian quantum battery, \href{https://doi.org/10.1103/8xsm-5mb6}{\textcolor{blue}{Phys. Rev. A \textbf{112}, 042205 (2025)}}.
\bibitem{liu2019} J. Liu, D. Segal, and G. Hanna, Loss-Free Excitonic Quantum Battery, \href{https://doi.org/10.1021/acs.jpcc.9b06373}{\textcolor{blue}{J. Phys. Chem. C \textbf{123}, 18303-18314 (2019)}}.
\bibitem{khodadad2025a} Z. Khodadad, M. Mahdian, and G. Hanna, Dark Excitonic State Preparation in a Symmetry-Protected Open Quantum Battery, \href{https://doi.org/10.1002/qute.202500211}{\textcolor{blue}{Adv. Quantum Technol. \textbf{8}, e00211 (2025)}}.
\bibitem{fasser2024} M. Fasser, L. Ostermann, H. Ritsch, and C. Hotter, Subradiance and superradiant long-range excitation transport among quantum emitter ensembles in a waveguide, \href{https://doi.org/10.1364/opticaq.531434}{\textcolor{blue}{Optica Quantum \textbf{2}, 397 (2024)}}.
\bibitem{qu2023} D. Qu, X. Zhan, H. Lin, and P. Xue, Experimental optimization of charging quantum batteries through a catalyst system, \href{https://doi.org/10.1103/physrevb.108.l180301}{\textcolor{blue}{Phys. Rev. B \textbf{108}, L180301 (2023)}}.
\bibitem{chaki2025} P. Chaki, A. Bhattacharyya, K. Sen, and U. Sen, Auxiliary-assisted energy distillation from quantum batteries, \href{https://doi.org/10.1103/cyrc-ms34}{\textcolor{blue}{Phys. Rev. A \textbf{112}, 052446 (2025)}}.
\bibitem{sathe2025} P. Sathe and F. Caravelli, Universally charging protocols for quantum batteries: A no-go theorem, \href{https://doi.org/10.1209/0295-5075/add17f}{\textcolor{blue}{EPL \textbf{150}, 48001 (2025)}}.
\bibitem{purkait2026} C. Purkait, B. P. Venkatesh, and G. Watanabe, Asymptotic freedom in the dephased charging of quantum batteries, \href{https://doi.org/10.1088/1751-8121/ae340b}{\textcolor{blue}{J. Phys. A: Math. Theor. \textbf{59}, 025301 (2026)}}.
\bibitem{ghosh2025} D. Ghosh, T. K. Konar, G. Francica, A. K. Pal, and A. Sen De, Quantum advantage unlocked: Charging quantum batteries with K-regular graph stabilizers, \href{https://doi.org/10.48550/arXiv.2512.22908}{\textcolor{blue}{arXiv:2512.22908 (2025)}}.
\bibitem{wang2026diode} Z. J. Wang, J. Gao, S. B. Zheng, J. Chen, and W. Xiong, Quantum Battery Diode, \href{https://doi.org/10.48550/arXiv.2611.41009}{\textcolor{blue}{arXiv:2611.41009 (2026)}}.
\bibitem{yan2026giant} K. X. Yan, Y. Liu, Y. Xiao, J. H. Lin, J. Song, Y. H. Chen, F. Nori, and Y. Xia, Giant-Atom Quantum Batteries: Lossless Energy Transfer via Interference Engineering, \href{https://doi.org/10.1103/43n6-rnj3}{\textcolor{blue}{Phys. Rev. Lett. \textbf{136}, 180401 (2026)}}.
\bibitem{liu2026squeeze} B. B. Liu, D. Y. Wang, J. Tang, G. Chen, H. Jing, S. L. Su, and F. Nori, Enhancing Nonreciprocity through Squeezing-Induced Symmetry Breaking, \href{https://doi.org/10.1103/kh36-7z76}{\textcolor{blue}{Phys. Rev. Lett. \textbf{136}, 253602 (2026)}}.
\bibitem{elghaayda2026} S. Elghaayda and M. Mansour, Dimeric perylene-bisimide organic molecules: application as a quantum battery, \href{https://doi.org/10.1088/1361-648x/ae3bc5}{\textcolor{blue}{J. Phys.: Condens. Matter \textbf{38}, 055302 (2026)}}.
\bibitem{zheng2022} R. H. Zheng, W. Ning, Z. B. Yang, Y. Xia, and S. B. Zheng, Demonstration of dynamical control of three-level open systems with a superconducting qutrit, \href{https://doi.org/10.1088/1367-2630/ac788f}{\textcolor{blue}{New J. Phys. \textbf{24}, 063031 (2022)}}.
\bibitem{gemme2024a} G. Gemme, M. Grossi, S. Vallecorsa, M. Sassetti, and D. Ferraro, Qutrit quantum battery: Comparing different charging protocols, \href{https://doi.org/10.1103/physrevresearch.6.023091}{\textcolor{blue}{Phys. Rev. Research \textbf{6}, 023091 (2024)}}.
\bibitem{hu2026} C. K. Hu, C. Liu, J. Zhao, L. Zhong, Y. Zhou, M. Liu, H. Yuan, Y. Lin, Y. Xu, G. Hu, G. Xie, Z. Liu, R. Zhou, Y. Ri, W. Zhang, R. Deng, A. Saguia, X. Linpeng, M. S. Sarandy, and S. Liu, Quantum Charging Advantage in Superconducting Solid-State Batteries, \href{https://doi.org/10.1103/sp5l-c6m8}{\textcolor{blue}{Phys. Rev. Lett. \textbf{136}, 060401 (2026)}}.
\bibitem{li2025e} L. Li, S. L. Zhao, Y. H. Shi, B. J. Chen, X. Ruan, G. H. Liang, W. P. Yuan, J. C. Song, C. L. Deng, Y. Liu, T. M. Li, and Z. H. Liu, Stable and efficient charging of superconducting capacitively shunted flux quantum batteries, \href{https://doi.org/10.1103/y3qx-cs3r}{\textcolor{blue}{Phys. Rev. Applied \textbf{24}, 054033 (2025)}}.
\bibitem{elyasi2025} S. N. Elyasi, M. A. C. Rossi, and M. G. Genoni, Experimental simulation of daemonic work extraction in open quantum batteries on a digital quantum computer, \href{https://doi.org/10.1088/2058-9565/adae2d}{\textcolor{blue}{Quantum Sci. Technol. \textbf{10}, 025017 (2025)}}.
\bibitem{medina2024} I. Medina, A. Drinko, G. I. Correr, P. C. Azado, and D. O. Soares-Pinto, Variational-quantum-eigensolver-inspired optimization for spin-chain work extraction, \href{https://doi.org/10.1103/physreva.110.012443}{\textcolor{blue}{Phys. Rev. A \textbf{110}, 012443 (2024)}}.
\bibitem{cruz2022} C. Cruz, M. F. Anka, M. S. Reis, R. Bachelard, and A. C. Santos, Quantum battery based on quantum discord at room temperature, \href{https://doi.org/10.1088/2058-9565/ac57f3}{\textcolor{blue}{Quantum Sci. Technol. \textbf{7}, 025020 (2022)}}.
\bibitem{ni2025} M. Ni, R. L. Ma, Z. Z. Kong, N. Chu, W. Z. Liao, S. K. Zhu, C. Wang, G. Luo, D. Liu, G. Cao, G. L. Wang, H. O. Li, and G. P. Guo, Correcting on-chip distortion of control pulses with silicon spin qubits, \href{https://doi.org/10.1088/1674-1056/ad8db1}{\textcolor{blue}{Chin. Phys. B \textbf{34}, 010308 (2025)}}.
\bibitem{maillettedebuywenniger2023} I. Maillette de Buy Wenniger, S. E. Thomas, M. Maffei, S. C. Wein, M. Pont, N. Belabas, S. Prasad, A. Harouri, A. Lemaître, I. Sagnes, N. Somaschi, A. Auffèves, and P. Senellart, Experimental Analysis of Energy Transfers between a Quantum Emitter and Light Fields, \href{https://doi.org/10.1103/PhysRevLett.131.260401}{\textcolor{blue}{Phys. Rev. Lett. \textbf{131}, 260401 (2023)}}.
\bibitem{lai2024} P. R. Lai, J. D. Lin, Y. T. Huang, H. C. Jan, and Y. N. Chen, Quick charging of a quantum battery with superposed trajectories, \href{https://doi.org/10.1103/physrevresearch.6.023136}{\textcolor{blue}{Phys. Rev. Research \textbf{6}, 023136 (2024)}}.
\bibitem{kurman2026} Y. Kurman, K. Hymas, A. Fedorov, W. J. Munro, and J. Quach, Powering Quantum Computation with Quantum Batteries, \href{https://doi.org/10.1103/l39v-jwwz}{\textcolor{blue}{Phys. Rev. X \textbf{16}, 011016 (2026)}}.
\bibitem{wang2025} Y. Wang, H. Wu, and Q. Zhao, Metastability-induced solid-state quantum batteries for powering microwave quantum electronics, \href{https://doi.org/10.1103/73rk-6cp6}{\textcolor{blue}{Phys. Rev. A \textbf{112}, L030201 (2025)}}.
\bibitem{metzler2023} F. Metzler, J. I. Sandoval, and N. Galvanetto, The emergence of quantum energy science, \href{https://doi.org/10.1088/2515-7655/acfbb8}{\textcolor{blue}{J. Phys. Energy \textbf{5}, 041001 (2023)}}.
\bibitem{wang2025a} Z. Wang, H. Yu, and J. Wang, Driven-Dissipative Quantum Battery with Non-equilibrium Reservoirs, \href{https://doi.org/10.1021/acs.jpclett.5c02934}{\textcolor{blue}{J. Phys. Chem. Lett. \textbf{16}, 12018-12025 (2025)}}.
\bibitem{song2024} M. L. Song, X. K. Song, L. Ye, and D. Wang, Evaluating extractable work of quantum batteries via entropic uncertainty relations, \href{https://doi.org/10.1103/physreve.109.064103}{\textcolor{blue}{Phys. Rev. E \textbf{109}, 064103 (2024)}}.
\bibitem{ali2024} A. Ali, S. Al-Kuwari, M. I. Hussain, T. Byrnes, M. T. Rahim, J. Q. Quach, M. Ghominejad, and S. Haddadi, Ergotropy and capacity optimization in Heisenberg spin-chain quantum batteries, \href{https://doi.org/10.1103/physreva.110.052404}{\textcolor{blue}{Phys. Rev. A \textbf{110}, 052404 (2024)}}.
\bibitem{song2026} M. L. Song, Z. Cao, X. K. Song, L. Ye, and D. Wang, Quantum steering as a probe of energy transfer in quantum batteries, \href{https://doi.org/10.1103/rkyk-14dj}{\textcolor{blue}{Phys. Rev. A \textbf{113}, 022209 (2026)}}.
\bibitem{zhang2025a} D. Zhang, S. Ma, Y. Yu, G. Jin, and A. Chen, Entanglement and Steering in Quantum Batteries, \href{https://doi.org/10.1002/qute.202500243}{\textcolor{blue}{Adv. Quantum Technol. \textbf{8}, e2500243 (2025)}}.
\bibitem{hammam2022} K. Hammam, H. Leitch, Y. Hassouni, and G. D. Chiara, Exploiting coherence for quantum thermodynamic advantage, \href{https://doi.org/10.1088/1367-2630/aca49b}{\textcolor{blue}{New J. Phys. \textbf{24}, 113053 (2022)}}.
\bibitem{chen2025} Y. Chen, W. W. Zhang, T. X. Ren, and X. Hao, Quantum work extraction of a moving battery as a witness to Unruh thermality in high-dimensional spacetimes, \href{https://doi.org/10.1103/physrevd.111.065028}{\textcolor{blue}{Phys. Rev. D \textbf{111}, 065028 (2025)}}.
\bibitem{tian2025} Z. Tian, X. Liu, J. Wang, and J. Jing, Dissipative dynamics of an open quantum battery in the BTZ spacetime, \href{https://doi.org/10.1007/jhep04(2025)188}{\textcolor{blue}{J. High Energ. Phys. \textbf{2025}, 188 (2025)}}.
\bibitem{liu2025b} Z. Liu, Y. Li, Z. Tian, and J. Wang, Scrambling-Enhanced Quantum Battery Charging in Black Hole Analogues, \href{https://doi.org/10.1002/advs.202520281}{\textcolor{blue}{Adv. Sci. \textbf{13}, e20281 (2026)}}.
\bibitem{li2025} Y. F. Li, S. R. He, P. H. Ouyang, X. N. Feng, and L. F. Wei, Switchable coherent quantum batteries with large ergotropy, \href{https://doi.org/10.1103/jpcs-998q}{\textcolor{blue}{Phys. Rev. A \textbf{112}, 022217 (2025)}}.
\bibitem{mohan2026} B. Mohan, T. Pandit, M. Lewenstein, and M. N. Bera, Fundamental Limitations on the Reliabilities of Power and Work in Quantum Batteries, \href{https://doi.org/10.1103/fnv6-yqmk}{\textcolor{blue}{PRX Quantum \textbf{7}, 033057 (2026)}}.
\bibitem{hymas2026} K. Hymas, J. B. Muir, D. Tibben, J. van Embden, T. Hirai, C. J. Dunn, D. E. Gómez, J. A. Hutchison, T. A. Smith, and J. Q. Quach, Superextensive electrical power from a quantum battery, \href{https://doi.org/10.1038/s41377-026-02240-6}{\textcolor{blue}{Light Sci. Appl. \textbf{15}, 168 (2026)}}.
\bibitem{liu2021} J. X. Liu, H. L. Shi, Y. H. Shi, X. H. Wang, and W. L. Yang, Entanglement and work extraction in the central-spin quantum battery, \href{https://doi.org/10.1103/physrevb.104.245418}{\textcolor{blue}{Phys. Rev. B \textbf{104}, 245418 (2021)}}.
\bibitem{canzio2025} A. Canzio, V. Cavina, M. Polini, and V. Giovannetti, Single-atom dissipation and dephasing in Dicke and Tavis-Cummings quantum batteries, \href{https://doi.org/10.1103/physreva.111.022222}{\textcolor{blue}{Phys. Rev. A \textbf{111}, 022222 (2025)}}.

\end{thebibliography}
\end{document}